%% file: main.tex
\documentclass{article}

\usepackage{microtype}
\usepackage{graphicx}
\usepackage{subcaption}
\usepackage{booktabs}
\usepackage{hyperref}

\usepackage[preprint]{icml2026}

\usepackage{amsmath}
\usepackage{amssymb}
\usepackage{mathtools}
\usepackage{amsthm}
\usepackage[capitalize,noabbrev]{cleveref}
\usepackage{multirow}
\usepackage{xcolor}
\usepackage{float}
\usepackage{xspace}

\theoremstyle{plain}
\newtheorem{theorem}{Theorem}[section]
\newtheorem{proposition}[theorem]{Proposition}
\newtheorem{lemma}[theorem]{Lemma}
\theoremstyle{definition}

\theoremstyle{remark}

\input{macros}

\icmltitlerunning{Half a Bit per Parameter}

\begin{document}

\twocolumn[
  \icmltitle{Half a Bit per Parameter: How Much Optimizer State\\
    Does Training Need to Survive a Failed GPU?}

  \icmlsetsymbol{equal}{*}
  \begin{icmlauthorlist}
    \icmlauthor{Ziyang Lin}{uiuc}
    \icmlauthor{Zixuan Sun}{uiuc}
  \end{icmlauthorlist}
  \icmlaffiliation{uiuc}{University of Illinois at Urbana-Champaign}
  \icmlcorrespondingauthor{Ziyang Lin}{ziyang10@illinois.edu}
  \icmlkeywords{Fault tolerance, Optimizer state, Large-scale training, ICML}

  \vskip 0.3in
]

\printAffiliationsAndNotice{}

\input{sections/00_abstract}
\input{sections/01_intro}
\input{sections/02_setup}
\input{sections/03_measure}
\input{sections/04_mechanism}
\input{sections/05_method}
\input{sections/06_evaluation}
\input{sections/07_related}
\input{sections/08_conclusion}

\section*{Impact Statement}
This paper presents work whose goal is to advance the field of machine learning by making
large-scale training more robust to hardware failures. Cheaper fault tolerance reduces the
compute, energy and cost wasted on recomputation after failures. We do not foresee
specific negative societal consequences beyond those of large-scale model training in
general.

\bibliography{references}
\bibliographystyle{icml2026}

\newpage
\appendix
\onecolumn
\input{sections/appendix}

\end{document}

%% file: macros.tex
\newcommand{\bitpp}{\,bit/param}
\newcommand{\stlag}{\textnormal{short-term lag}}
\newcommand{\valgap}{\textnormal{validation gap}}
\newcommand{\sys}{HalfBit\xspace}
\newcommand{\ptearly}{early pre-training}
\newcommand{\ptlarge}{large-batch pre-training}
\newcommand{\finetune}{fine-tuning}
\newcommand{\Ptearly}{Early pre-training}
\newcommand{\Ptlarge}{Large-batch pre-training}
\newcommand{\Finetune}{Fine-tuning}

\definecolor{findingbg}{RGB}{236,241,247}
\newcounter{finding}
\newcommand{\findingplain}[1]{\par\addvspace{3pt}\noindent\textbf{#1}\par\addvspace{3pt}}

\newcommand{\finding}[1]{\findingplain{#1}}

%% file: sections/00_abstract.tex
\begin{abstract}
Large-scale training now fails every few hours, and most failures take out a single GPU or
host. In the configuration common at scale, the weights are replicated, but the optimizer state
exists only once, split across GPUs with no second copy, so each failure destroys a shard of
it. Existing recovery rolls back to a checkpoint, keeps a full extra copy
of the state, or gives up training progress. In this paper, we ask how much of the optimizer
state training actually needs to survive a failure. We measure the lag, the number of steps
training falls behind a run without the failure. Against the redundant bits kept per
parameter, the lag shows a sharp knee between 0.05 and 0.5 bits. We trace the knee to the
direction and the scale that the lost state supplies to each update. Keeping one sum of the
second moment per row and per column, plus a 4-bit momentum for the hottest 10\% of rows,
recovers nearly all of the damage. A per-row model built on this view predicted, before the
runs, how much keeping the momentum of different rows helps, and the same view carries over
to Muon and Adafactor. We present \sys{}, which keeps only these statistics on a
GPU of another host, at 0.46 bits per parameter or 1/209 of a full copy, and rebuilds the lost
shard after a failure. \sys{} keeps each failure to 2 to 3 steps of lag without rollback,
against 100 steps of rollback on average for checkpointing every 200 steps. It adds an
estimated 0.04\% to 0.16\% per-step overhead for an 8B model on H100 GPUs and no CPU memory.

\end{abstract}

%% file: sections/01_intro.tex
\section{Introduction}\label{sec:intro}

Hardware failures have become a first-order cost of large-scale training. Llama~3 was
trained on up to 16,384 H100 GPUs and saw 419 unexpected interruptions in 54 days, about one
every three hours~\citep{grattafiori2024llama3}, and at 100K GPUs the fault-tolerant training
system FT-HSDP projects a failure every 18 minutes~\citep{salpekar2026fthsdp}. Most of these failures are local, since 72\% to
83\% of interruptions involve a single GPU or
host~\citep{grattafiori2024llama3,salpekar2026fthsdp,c42025}. In the configuration common at
scale, every replica, a full copy of the model held by a group of GPUs, keeps the bf16
weights, but the optimizer state exists only once, split across GPUs with no second
copy~\citep{rajbhandari2020zero,megatron_distopt}, so every local failure destroys one shard of
it.

\begin{figure}[t]
\centering
\includegraphics[width=\columnwidth]{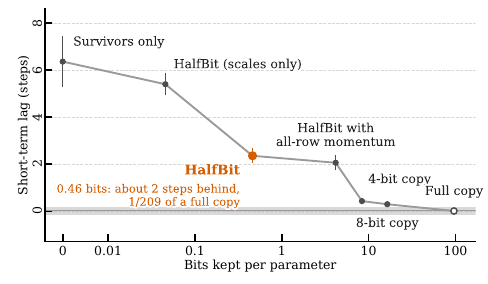}
\vspace{-20.3pt}
\caption{Short-term lag after losing the embedding shard in early pre-training (step 200,
flat-buffer sharding), against the bits kept per parameter. Mean and 95\% $t$ interval over 6
seeds; gray band: no-failure reference noise.}
\label{fig:bitcurve}
\end{figure}

Unfortunately, existing recovery trades memory for lost training.
Checkpointing rolls back 100 steps per failure when saving every 200 steps. A full extra copy
of the state avoids the rollback but costs 2.3$\times$ the per-GPU state memory with 4 replica
groups, because each group keeps its own copy~\citep{pytorch2025torchft,salpekar2026fthsdp}, or
a full fp32 copy of the optimizer state (12 bytes, or 96 bits, per parameter) in another host's
CPU memory~\citep{wang2023gemini,xie2026phoenix}. In our early pre-training measurements, reset
rules keep no state but fall 3.42 to 14.27 steps
behind~\citep{blagoev2025checkfree,huang2025spam}, and published low-bit optimizers used as a
copy lose about one step but still store 8 to 29 bits per parameter.

However, how much of the optimizer state training actually needs to survive a failure
remains largely unexplored, because existing approaches keep all of it, a compressed copy of
all of it, or none of it. We pose the question in two units that a system can act on, the
\emph{redundant bits per parameter} it stores and sends every step and the \emph{lag}, which
counts how many steps training trails a run without the failure and is the same unit as
checkpoint rollback.

Our answer is that very little suffices, for a simple reason. An adaptive optimizer gives
every update a direction and a scale, which Adam computes as the ratio of its momentum to the
square root of its second moment (\cref{eq:adam}). A failure hurts training through the
direction and the scale that the lost state supplies. It therefore suffices to keep the scale
of each row (one sum of the second moment per row), the column shape of matrices lost whole
(one sum per column) and the direction of the hottest rows (their momentum in 4 bits).
Together these recover nearly all of the damage in under half a bit per parameter. \Cref{fig:bitcurve} shows the consequence in early
pre-training, where the lag falls steeply up to 0.46 bits per parameter and about twenty times
more bits buy back only one or two steps.

We reach this answer in four steps. First, measuring the lag against the bits kept reveals a
sharp knee, at which fine-tuning shows no damage from 0.046 bits per parameter on and early
pre-training needs 0.46. Second, the knee comes from three ways in which a recovered state
distorts the update. Third, a per-row model built on this view predicted, before the runs, how
much keeping the momentum of different rows helps, with none of its eight variants
contradicting the prediction. Fourth, the same view carries over to Muon and Adafactor, where
105 of 119 numerical predictions frozen before the runs hold.

Building on these findings, we present \sys{}, a fault-tolerant training layer that keeps
only these statistics of each optimizer shard on a GPU of another host, refreshed every step at 0.46
bits per parameter, or 1/209 of a full fp32 copy. After a failure, it rebuilds the lost shard
from these statistics and from the bf16 weights that every GPU already holds, so training
continues without rollback. On Qwen3 models up to 4B parameters, \sys{} keeps a failure to 2
to 3 steps of lag at an estimated 0.04\% to 0.16\% per-step overhead for an 8B model on H100
GPUs and no CPU memory.
Through 20 failures in 20,000 steps under per-matrix sharding, \sys{} needs no extra training,
whereas checkpointing every 200 steps recomputes 7.9\% of the run on the same schedule. Part of each failure's lag
is recovered as training continues, so the end-to-end gap stays within the noise between two
reruns.

\paragraph{Contributions.} Overall, we make the following contributions:
{\setlength{\leftmargini}{1.1em}\setlength{\parskip}{0pt}
\begin{itemize}\setlength{\itemsep}{1pt}\setlength{\parsep}{0pt}\setlength{\topsep}{2pt}
\item We measure how many redundant bits of optimizer state training needs to
recover from a GPU failure, across training phases, sharding layouts and prior methods.
\item We explain the damage through the direction and the scale of each update and show that
a per-row model predicts it before the runs, for AdamW, Muon and Adafactor.
\item We design and implement \sys{}, which recovers a GPU or host failure without rollback at
a small, fixed lag and negligible per-step cost.
\end{itemize}}

%% file: sections/02_setup.tex
\makeatletter
\providecommand{\raggedcells}{\let\ri@apbr\@arrayparboxrestore\def\@arrayparboxrestore{\ri@apbr\raggedright\let\\\tabularnewline}}
\makeatother
\section{Background and Motivation}\label{sec:setup}

\subsection{How Large Models Are Trained and What a GPU Holds}\label{sec:setup-state}

\textbf{An adaptive optimizer keeps a direction and a scale for every parameter.} Training with the Adam
optimizer~\citep{loshchilov2019decoupled} keeps two kinds of state for every parameter. The
bf16 weights are what the forward and backward passes use. The \emph{optimizer state} is three
fp32 numbers that only the update step reads, namely a master copy of the weight $\theta$ and two
running averages $m$ and $v$, which Adam combines into each update,
\begin{equation}
  \Delta\theta=-\eta\,\frac{\overbrace{m}^{\text{direction}}}{\underbrace{\sqrt{v}}_{\text{per-element scale}}+\epsilon}.\label{eq:adam}
\end{equation}
The momentum $m$ is a running average of gradients and sets the direction. The second moment $v$
is a running average of squared gradients, and dividing by $\sqrt{v}$ gives every element a
similar step size. Other adaptive optimizers split their state the same way. Muon keeps only a
momentum and normalizes it~\citep{jordan2024muon}, and Adafactor keeps only row and column
factors of the second moment~\citep{shazeer2018adafactor}. A failure thus loses part of a
direction, part of a scale or both, and this paper asks how wrong estimates of them distort each
update and how few bits prevent that.

\textbf{At scale, the optimizer state has a single copy.} Large models are trained with \emph{data parallelism}, in which several replicas of the
model each process a different part of every batch, and each replica is itself split across
a \emph{replica group} of GPUs by pipeline, tensor or expert parallelism. A configuration common at scale adds ZeRO-1-style
optimizer sharding~\citep{rajbhandari2020zero}, which Megatron-LM calls the distributed
optimizer~\citep{megatron_distopt}. Every replica keeps the full bf16 weights, while the
optimizer state is cut into disjoint pieces, or \emph{shards}, one per data-parallel GPU, with
no second copy. DeepSeek-V3, Kimi K2, Nemotron-4 340B, Falcon-180B and BLOOM were trained this
way~\citep{deepseekai2024v3,kimiteam2025k2,nvidia2024nemotron4,almazrouei2023falcon,bigscience2022bloom},
although some models, such as OPT-175B, shard the weights as well~\citep{zhang2022opt}.

\begin{figure}[t]
\centering
\includegraphics[width=\columnwidth]{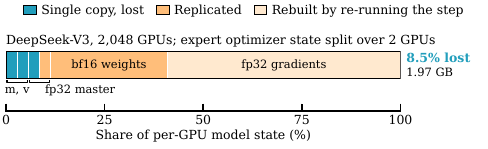}
\vspace{-18.0pt}
\caption{Per-GPU model state of DeepSeek-V3 (bf16 weights, fp32 gradients and master weights,
bf16 $m$ and $v$), averaged over pipeline stages and computed for the parallel layout in its
Section 3.2~\citep{deepseekai2024v3}, including DualPipe's two parameter copies; colors mark
whether other GPUs hold a copy.}
\label{fig:mem}
\end{figure}

\textbf{A failed GPU loses only its slice of the optimizer state.} \Cref{fig:mem} shows what one
GPU holds in DeepSeek-V3's layout. Every GPU holds weights that other GPUs also hold, plus
gradients that the next step recomputes. Its slice of the optimizer state exists nowhere else. In DeepSeek-V3 that slice is
about 2\,GB, or 8.5\% of the GPU's model state, because each expert's optimizer state is split
over only two GPUs. A failure destroys exactly that slice.

\begin{figure}[t]
\centering
\includegraphics[width=\columnwidth]{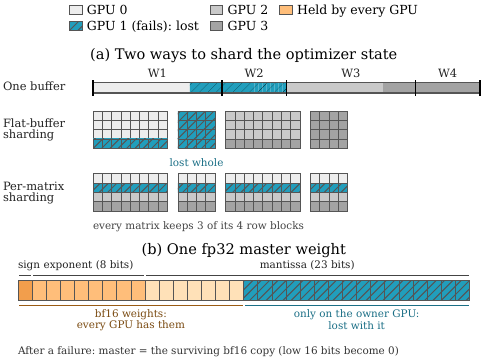}
\vspace{-16.4pt}
\caption{What a failed GPU loses. (a) Flat-buffer and per-matrix sharding of four matrices
over four GPUs, one of which fails. (b) The 32 bits of one fp32 master weight.}
\label{fig:lost}
\end{figure}

\textbf{How the state is cut decides what a failure leaves behind.}\label{sec:setup-splits}
\Cref{fig:lost}(a) shows the two ways to cut the optimizer state. The distributed optimizer
stores all parameters in one contiguous buffer and cuts it into equal
ranges~\citep{megatron_distopt}, which we call \emph{flat-buffer sharding}, so a failed GPU
loses some weight matrices entirely. For Qwen3-0.6B~\citep{qwen3} on 4 or 8 GPUs, such
matrices hold 46\% to 73\% of the lost parameters. FSDP2-style \emph{per-matrix sharding}
gives every GPU an equal share of the rows of each matrix, so the other rows of every matrix
survive. The master weights are almost free to recover, because their high 16 bits equal the
bf16 weights that every GPU holds and only the low 16 bits are lost, as panel (b) shows.

\subsection{What Fails and Which Layer Handles It}\label{sec:setup-faults}

\begin{table}[t]
\caption{Unexpected interruptions by scope, in percent, and the layer that protects against
each. FT-HSDP: 678 interruptions on about 32K GPUs; Llama~3: 419 on up to 16K; C4: 40 on 4,096,
reported only as local or not. Silent data corruption and unknown causes are omitted.}
\label{tab:faults}
\vspace{-1.7pt}
\centering
\footnotesize
\setlength{\tabcolsep}{4pt}
\begin{tabular}{@{}lrrrl@{}}
\toprule
Scope & FT-HSDP & Llama~3 & C4 & Layer \\
\midrule
Single GPU & 31.6 & 62.5 & \multirow{2}{*}{82.5} & \multirow{2}{*}{local} \\
Whole host & 40.6 & 12.6 & & \\
\addlinespace[2pt]
Network & 5.3 & 8.4 & \multirow{2}{*}{17.5} & \multirow{2}{*}{job-wide} \\
Job-wide software & 16.1 & 15.0 & & \\
\bottomrule
\end{tabular}
\vskip -0.1in
\end{table}

A \emph{host} is one server, usually with 8 GPUs that share its CPUs, memory and network cards,
so a host failure takes all of its GPUs down together. \Cref{tab:faults} sorts the unexpected
interruptions of three large training clusters by how much of the job they take down. A single
GPU or a whole host causes about three quarters of them, 72.1\% and 75.2\% in two Meta
clusters~\citep{salpekar2026fthsdp,grattafiori2024llama3} and 82.5\% in Alibaba's
C4~\citep{c42025}. Two protection layers follow from this split.
{\setlength{\leftmargini}{1.1em}\setlength{\parskip}{0pt}
\begin{itemize}\setlength{\itemsep}{1pt}\setlength{\parsep}{0pt}\setlength{\topsep}{2pt}
\item \textbf{Job-wide layer.} Software bugs and network faults stop the whole job, and only
checkpoints on remote storage recover them. Once the local layer absorbs the rest, the optimal
checkpoint interval grows by 1.89 to 2.01$\times$.
\item \textbf{Local layer.} A failed GPU or host needs redundancy on another host and a runtime
that keeps the surviving GPUs training. Single GPUs belong here too, because operators remove the
whole host even when one GPU fails~\citep{salpekar2026fthsdp,wan2025byterobust}. This layer
covers about three quarters of interruptions, and it is where our work sits.
\end{itemize}}

\subsection{How Existing Systems Recover}\label{sec:setup-prior}\label{sec:setup-cost}

\begin{figure*}[t]
\centering
\includegraphics[width=\textwidth]{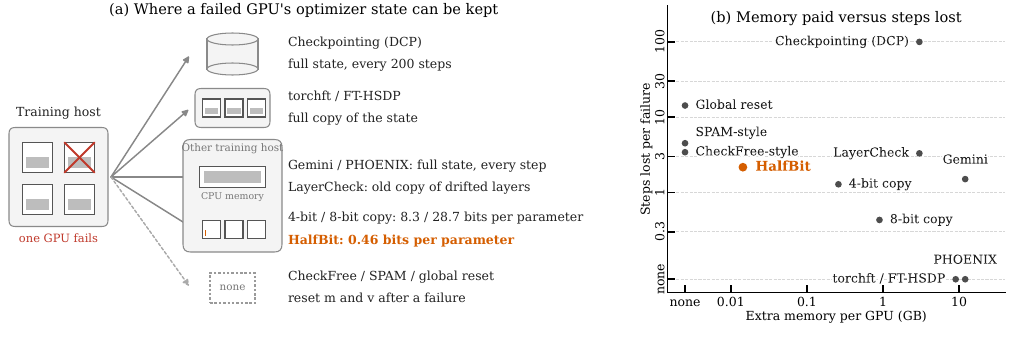}
\vspace{-22.0pt}
\caption{Prior recovery methods. (a) Where each method keeps the optimizer state of a failed
GPU, and how much of it: remote storage, another replica group, another host's CPU memory or
GPU, or nothing. (b) Extra memory per GPU against training steps lost per failure (8B
parameters, 4 replica groups of 8 H100 GPUs, early pre-training). The 4-bit and 8-bit copies
are estimated from their bits per parameter; Gemini and LayerCheck show representative values.
Memory counts each method's stored copy or backup.}
\label{fig:prior}
\end{figure*}

Existing systems differ in what they keep and where, as \cref{fig:prior}(a) shows. Their
per-step cost is near zero, so they differ in memory and in what one failure costs.

\textbf{Checkpoints on remote storage.} Asynchronous checkpointing such as PyTorch
DCP~\citep{pytorch2024dcp} saves the full state every few hundred steps and stages it in about
3\,GB of CPU memory per GPU. Each failure rolls training back to the last save, 100 steps on
average when saving every 200 steps. Faster or smaller
checkpoints~\citep{checkfreq2021,bytecheckpoint2025,datastates2024,checknrun2022,li2024excp,peng2025bitsnap,guarded2026}
cheapen the save but not the rollback.

\textbf{A full replica in another group.} torchft and FT-HSDP~\citep{pytorch2025torchft,salpekar2026fthsdp}
keep a complete copy of the optimizer state in every replica group. A failure loses no steps,
but each GPU holds 2.3$\times$ the state memory of a single-copy layout.

\textbf{A full copy in another host's CPU memory.} Gemini and PHOENIX~\citep{wang2023gemini,xie2026phoenix}
copy the state into another machine's CPU memory every step, and REFT and
ECCheck~\citep{wang2023reft,qi2025eccheck} erasure-code it across hosts. Recovery is exact or
replays one or two steps, but a full copy keeps each GPU's state, 12 bytes per parameter, in two
versions on two hosts, about 12\,GB of CPU memory per GPU for an 8B model on 32 GPUs.

\textbf{An older copy of some layers.} LayerCheck~\citep{sun2026layercheck}, like SCAR, CPR and
MoC-System~\citep{qiao2019scar,cpr2021,moc2025}, restores part of the state from an earlier time.
In our measurements, state that is 8 steps old leaves training 1.2 steps behind, and state that
is 50 steps old 3.3 steps.

\textbf{Nothing, with a reset rule.} CheckFree~\citep{blagoev2025checkfree},
SPAM~\citep{huang2025spam} and related studies~\citep{ibrahim2024continual,topollai2026reset,resume2026bench}
restart the lost optimizer state from zero and keep no state. When early pre-training loses
its embedding shard, these rules fall 3.42 to 14.27 steps behind.

\textbf{A low-bit copy.} Optimizers that keep $m$ and $v$ in 4 or 8
bits~\citep{li2023memory,dettmers2022blockwise} can serve as a compressed copy. They lag only
1.28 and 0.43 steps, but they store 8.3 and 28.7 bits per parameter.

Panel (b) of the same figure places these families by the extra memory they need per GPU and the steps
they lose per failure, and it shows a trade-off in which fewer lost steps cost more memory.
Reset rules pay no memory and lose the most. Low-bit copies lose about one or two steps fewer than
\sys{} but need 18 to 62 times its memory, and exact methods lose nothing but need gigabytes per GPU.
This leads to the question of how far down the memory axis one can go while losing only a
couple of steps per failure.

%% file: sections/03_measure.tex
\providecommand{\msci}[3]{\ensuremath{#1\,[#2, #3]}}
\providecommand{\mspm}[2]{\ensuremath{#1 \pm #2}}
\providecommand{\msknat}{\ensuremath{{\times}10^{-3}}\,nat}

\section{How Many Bits Does Training Need?}\label{sec:measure}

We first measure the phenomenon in one setting and then check how far it reaches. This
section asks a single question, namely how far training falls behind after a failure as a
function of the bits kept per parameter.

\subsection{Measuring Damage in Steps}\label{sec:measure-method}\label{sec:setup-damage}\label{sec:setup-bits}\label{sec:setup-exp}

\textbf{Lag.} We drop one shard's optimizer state at the failure step and resume from that
snapshot several times for 200 steps. Four \emph{no-failure references} recover the state
exactly, except that each lost master weight is perturbed by one unit in its last place, so that
two references differ only by run-to-run noise. Each recovery rule then rebuilds the state its
own way. The \emph{short-term lag} is
\begin{equation}
  \text{lag}=\operatorname*{median}_{t\le100}\frac{L_{\text{rec}}(t)-\bar L_{\text{ref}}(t)}{s},
\end{equation}
where $L_{\text{rec}}$ and $\bar L_{\text{ref}}$ are the training losses of the recovery run and
the mean reference $t$ steps after the failure and $s$ is the references' loss decrease per step.
Fine-tuning reports the numerator in $10^{-3}$\,nat instead, because its loss falls too slowly
per step for a stable conversion. A lag of $k$ steps costs about $k$ extra steps of training,
the same unit as checkpoint rollback, which loses on average 100 steps per failure when saving
every 200 steps. The \emph{validation gap} is the validation-loss
difference 200 steps after the failure, converted to steps in pre-training. We report it only
as a description and do not rank recoveries by it, because its \emph{reference noise}, the
spread among references, is $\pm3.87$ steps in early pre-training.

\textbf{Redundant bits per parameter} count the stored payload (Qwen3-0.6B, 4 GPUs), and each
point on the curve is one fixed recipe. \emph{Survivors only} (0 bits), \sys's fallback,
rebuilds from what the surviving GPUs hold, with $v$ set to the column mean of the surviving
rows, or to 0 for wholly lost matrices, and $m$ set to 0. \emph{\sys{} (scales only)} (0.046
bits) keeps one fp32 scale of $v$ per row and per column and the $v$ of 1-D parameters
(such as normalization weights). \sys{} (0.46 bits) adds 4-bit momentum for the 10\% of rows with
the largest row scale, the \emph{hottest rows}, \emph{\sys{}
with all-row momentum} (4.17 bits) covers all rows, the \emph{4-bit and 8-bit copies} (8.4 and
16.4 bits) quantize all of $m$ and $v$, and the \emph{full copy} (96 bits) is exact. Under
per-matrix sharding \sys{} keeps 0.44 bits.

\begin{table}[t]
\caption{Training settings. Early pre-training uses 6 runs per cell; large-batch pre-training
and fine-tuning use one or two runs per failure step.}
\label{tab:settings}
\vspace{-0.6pt}
\centering
\footnotesize
\raggedcells
\setlength{\tabcolsep}{3pt}
\begin{tabular}{@{}p{0.2\columnwidth}p{0.36\columnwidth}p{0.15\columnwidth}p{0.21\columnwidth}@{}}
\toprule
Phase & Model, data, tokens per step & Failure step & Sharding \\
\midrule
Early pre-training & Qwen3-0.6B from scratch, OpenWebText~\citep{openwebtext}, 8,192 & 200 & flat-buffer \\
Large-batch pre-training & same, FineWeb-Edu~\citep{finewebedu}, 524,288 & 300 to 4,600 & per-matrix \\
Fine-tuning & pretrained Qwen3-0.6B, Alpaca-cleaned~\citep{alpaca}, 8,192 & 330, 1,417, 2,520 & flat-buffer \\
\bottomrule
\end{tabular}
\vskip -0.12in
\end{table}

\textbf{Settings.} \Cref{tab:settings} lists the three phases. Early pre-training fails 40\%
into warm-up, and we call fine-tuning steps 330, 1,417 and 2,520 early, middle and late
fine-tuning. Our default configuration mirrors the common large-cluster layout, with
replicated bf16 weights and flat-buffer sharding of the optimizer state. Under flat-buffer
sharding we lose the \emph{embedding shard}, the GPU holding most embedding rows, or a
\emph{middle-layer shard}, which holds whole weight matrices, and under per-matrix sharding we
lose the \emph{hottest shard}, the GPU whose rows include the most frequent tokens and so the
largest second moments. Per-matrix results come from separate run sets with their own
references, so \sys's lag ranges from 1.80 to 2.11 steps across them. Unless otherwise noted, results are early pre-training losing
the embedding shard, as means with 95\% $t$ intervals. Quality results use a \emph{simulated
failure in a single process} (loss masks over 4 logical shards), and system measurements use
real GPUs. Recipe definitions and the full results are in \cref{app:setup,app:measure}.

\subsection{A Fraction of a Bit Recovers Most of the Damage}\label{sec:measure-obs}\label{sec:measure-flat}

The opening figure shows the lag of each recipe in the default setting. With survivors only,
training falls \msci{6.36}{5.31}{7.41} steps behind. Keeping one scale of $v$ per row and per
column (0.046 bits) removes about a sixth of that, and adding 4-bit momentum for the hottest
10\% of rows (0.46 bits) brings the lag to \msci{2.35}{2.06}{2.64} steps, a further
\msci{3.05}{2.73}{3.36} steps. The middle-layer shard barely matters in this phase, since every
recipe stays within 0.8 steps of the reference except the global reset at 14.3.

\subsection{Beyond Half a Bit, More Bits Buy Little}

The curve flattens right after the knee. All-row momentum (4.17 bits) and our 8-bit copy (16.4
bits) come from a separate run set, in which they lag 2.05 and 0.29 steps and \sys{} lags 2.16.
Against that \sys, all-row momentum lags only 0.11 steps less ($[-0.46, +0.25]$) and the 8-bit
copy \msci{1.87}{1.65}{2.09} less. Our 4-bit copy (8.4 bits), in the same runs as the 2.35 above,
lags 0.42 steps, \msci{1.93}{1.67}{2.18} less than \sys. About twenty times more bits thus buy
back one or two steps. These block-quantized copies differ from the published
4-bit optimizer of \citet{li2023memory} (8.3 bits) and the bitsandbytes 8-bit
optimizer~\citep{dettmers2022blockwise} (28.7 bits), which use their own block sizes and
normalization and keep some tensors at higher precision.

\finding{Lag against redundancy has a sharp knee between 0.05 and 0.5 bits per parameter, and
beyond it twenty times more bits buy back only one or two steps.}

\subsection{The Knee Holds Across Phases, Layouts and Scale}\label{sec:measure-scale}

\begin{figure}[t]
\centering
\includegraphics[width=\columnwidth]{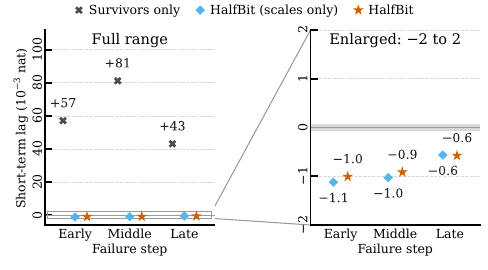}
\vspace{-20.7pt}
\caption{Short-term lag ($10^{-3}$\,nat) after losing a middle-layer shard in fine-tuning
(seed 1, flat-buffer sharding) at steps 330, 1,417 and 2,520, one run per point; the right
panel enlarges the band from $-2$ to 2. 0 is the no-failure reference.}
\label{fig:ftbars}
\end{figure}

\textbf{Fine-tuning needs only the scales.} \Cref{fig:ftbars} shows that losing a middle-layer
shard with nothing stored hurts fine-tuning badly, by $+57$ to $+81$\msknat{} early and in
the middle of training, while the validation gap is still $+28.6$ and $+23.1$\msknat{} after
200 steps.
From 0.046 bits on there is no damage beyond reference noise, and the worst single snapshot's
validation gap is $+0.8$\msknat. Losing momentum does not hurt late in training, so the hot-row momentum neither
helps nor hurts here.

\begin{table}[t]
\caption{Short-term lag (steps) after losing the hottest shard in large-batch pre-training
(per-matrix sharding) at six failure steps; negative values lie below the reference. The shard
reset is CheckFree-style, in the variant
selected in early pre-training and, at step 1,500, also with a 50-step warm-up; -- not run. One
seed per step, two at step 300 (one for the shard reset); reference noise 0.23 steps.}
\label{tab:largebatch}
\vspace{0.0pt}
\centering
\scriptsize
\setlength{\tabcolsep}{2.6pt}
\begin{tabular}{@{}lrrrrrr@{}}
\toprule
Failure & Survivors & Row scales & & 4-bit & Shard & Reset with \\
step & only & only & \sys & copy & reset & warm-up \\
\midrule
300 & 1.57 & 4.36 & 1.78 & 0.25 & 1.41 & -- \\
700 & 3.26 & 3.62 & 3.03 & 0.77 & 16.07 & -- \\
1,500 & 2.11 & 0.64 & $-0.49$ & $-0.17$ & 26.56 & 8.3 \\
2,500 & 1.35 & $-1.44$ & $-1.42$ & $-0.34$ & 31.05 & -- \\
4,000 & 0.63 & $-1.51$ & $-1.11$ & $-0.08$ & 24.27 & -- \\
4,600 & $-0.40$ & $-2.09$ & $-1.31$ & 0.31 & 23.68 & -- \\
\bottomrule
\end{tabular}
\vskip -0.1in
\end{table}

\textbf{Large-batch pre-training follows the same curve until the learning-rate peak.}
\Cref{tab:largebatch} shows that at step 300 row scales alone lag 4.36 steps and \sys{} 1.78, the
same ordering as early pre-training. At step 700, the peak, every low-bit recipe lags about 3
steps. From step 1,500 on, every recipe that stores anything stays within 0.64 steps, while the
shard reset trails by 8 to 31 steps, depending on its warm-up.

\textbf{What survives decides what the survivors-only fallback costs.} Under per-matrix
sharding, the surviving rows supply the column shape of $v$, and survivors only lags 2.34 steps against 2.11
for \sys{} ($-0.23$ $[-0.52, +0.06]$, 12 runs). Under flat-buffer sharding, where whole
matrices vanish, it lags 6.36 steps. Under per-matrix sharding \sys{} also stays
within $0.71\times10^{-3}$\,nat of the reference at eight fine-tuning snapshots.

\textbf{The curve holds up to 4B parameters.} Under the same evaluation protocol (peak learning
rate set per model), \sys{} lags \msci{2.33}{2.18}{2.48} steps at 0.6B and
\msci{2.75}{2.04}{3.47} at 1.7B and \msci{3.03}{2.28}{3.78} at 4B, hot-row momentum removes 2.89,
3.16 and 2.95 steps, and \sys{} shows no damage in fine-tuning at any size.

\subsection{Two Tempting Yardsticks Mislead}\label{sec:measure-eval}\label{sec:measure-prior}

\textbf{Reconstruction accuracy does not rank recovery.} Survivors only reconstructs the lost
$v$ far less accurately than row scales, yet it lags \msci{2.51}{2.26}{2.76} steps less when
early pre-training loses its hottest shard under per-matrix sharding. Error in $v$ can
lengthen or shorten the step, and the two directions do not cost the same, as the next
section explains.

\textbf{Ending below the reference is not recovery.} In fine-tuning, every reset
rule~\citep{blagoev2025checkfree,huang2025spam} ends below the no-failure reference. A control
that keeps the state intact and applies only the reset's warm-up schedule reproduces this within
$1.3\times10^{-3}$\,nat at every snapshot, while \sys{} stays within $0.2\times10^{-3}$\,nat of
the reference. Reset rules thus help fine-tuning only because their warm-up shrinks the step.
In pre-training the same rules lag 1.27 to 12.12 steps more than \sys{}, so we judge recovery
by continued training and use the short-term lag as the primary readout.

\finding{The knee holds in fine-tuning, in large-batch pre-training and up to 4B parameters,
and only the lag in continued training, not reconstruction error or a final loss below the reference,
tells how well a state was recovered.}

%% file: sections/04_mechanism.tex
\providecommand{\shareA}{\operatorname{share}_A}
\providecommand{\msci}[3]{\ensuremath{#1\,[#2, #3]}}

\section{Why the Knee: Each Recovery Error Distorts the Update}\label{sec:mechanism}

A recovered state harms training only by changing the direction or the scale of later updates,
which for Adam means distorting the ratio in \cref{eq:adam}. Three distortions explain the
knee. A per-row scale of $v$ that is wrong in either direction changes the step size, matrices
lost whole lose the column shape of $v$, and a lost $m$ matters early in pre-training for hot
rows. The scales fix the first two (0 to 0.046 bits) and the hot-row momentum fixes the third
(0.046 to 0.46 bits). A fourth subsection explains why the curve stays flat after the knee. \Cref{app:mechanism} gives
the proofs and the results in further settings.

\subsection{A Wrong Per-Row Scale of the Second Moment Distorts the Step}\label{sec:mech-dir}

In Adam's update, a recovered $v$ that is too small enlarges the step and one that is too
large shrinks it, and which of the two hurts depends on the training phase.
Survivors only, which sets a lost row of $v$ to the column mean of the surviving rows, errs in
both directions, because $v$ spans orders of magnitude across rows. The \emph{hot rows} with
large $v$ (frequent tokens and hot neurons) are underestimated, and cold rows are
overestimated. At the early pre-training failure step,
survivors only enlarges steps in the hottest embedding decile by about $11\times$ and
overestimates the coldest decile by a median of 3.8 orders of magnitude, whereas one scale per
row keeps every decile at $1.04$ to $1.11\times$. Underestimated hot rows cause the damage in
fine-tuning, also on OLMo~2 and Qwen3.5. Overestimated cold rows cause it early in
pre-training, where losing the coldest shard, the GPU whose rows have the smallest second
moments, costs $+6.0\pm0.4$ steps with survivors only and $+0.7\pm0.2$ with a row scale
(per-matrix sharding, 16 runs). Because the error is row-level,
one number per row, $R_i=\sum_jv_{ij}$, removes it.

\textbf{Why fixing $v$ helps even though larger steps help early.} Early in pre-training a row's
steps are slightly too small, so moderately enlarged steps help, as \cref{sec:model} shows. The
survivors-only rebuild, however, errs both ways at once. It enlarges the steps of hot rows,
which partly offsets their lost momentum, and it freezes cold rows by overestimating their $v$
by orders of magnitude. On the hottest shard under per-matrix sharding the first effect
dominates, so in one run set survivors only lags 2.34 steps against 4.85 for row scales alone
and 2.11 for \sys{}, which restores the momentum too. On the coldest shard the second effect dominates, $+6.0$ steps
against $+0.7$ with row scales, and under flat-buffer sharding survivors only lags 6.36 steps
against 2.35 for \sys. Row scales thus remove the row-level error in both directions, and the
hot-row momentum then recovers what the enlarged steps were hiding.

\subsection{Whole Lost Matrices Need a Column Shape}\label{sec:mech-rowcol}

Row scales fix the size of $v$ in each row, and within a matrix $v$ is well approximated by a
row factor times a column factor, the form Adafactor uses for its own
state~\citep{shazeer2018adafactor}. Under per-matrix sharding the surviving rows hold the column
factor, so \sys{} needs no column scales there. Under flat-buffer sharding whole matrices
vanish, so a column scale $C_j=\sum_iv_{ij}$ per matrix is needed, and the recovered
$\hat v_{ij}=R_iC_j/\sum_{j'}C_{j'}$ keeps every row total. When fine-tuning loses a
middle-layer shard (layers 9 to 18), the column scale alone removes the damage, and the $v$ of
1-D parameters alone changes nothing. The same loss barely hurts early pre-training, because
after $v$ restarts from zero Adam's first steps reach about $2.75\eta$ at $\beta_2=0.999$ in
fine-tuning and about $0.45\eta$ at $\beta_2=0.95$ in early pre-training. The restart thus
enlarges steps several-fold for hundreds of steps in fine-tuning, but only about twofold for
tens of steps early in pre-training, where moderately larger steps help.

\subsection{Direction Matters Early, and Only in Hot Rows}\label{sec:mech-mom}

With $v$ fixed by row scales, the numerator $m$ decides the rest of the lag early in
pre-training. A separate run set of momentum variants on the hottest shard (per-matrix
sharding, 12 runs) isolates it. There, row scales alone lag $4.75\pm0.34$ steps; the true momentum brings this to
$1.59\pm0.19$, 4-bit momentum for all rows to $1.64\pm0.19$, and 4-bit momentum for only the
10\% of rows with the largest row scale to $1.80\pm0.20$, which recovers 93\% of the momentum
damage. The same holds in large-batch pre-training, on OLMo~2 and under flat-buffer sharding.
The effect is transient, invisible in the validation gap and absent in fine-tuning, so 4-bit
momentum for the 10\% hottest rows, chosen by row scale, suffices.

\subsection{What Remains Is the Shape of the Second Moment Within Rows}\label{sec:mech-bits}

After row scales, column scales and hot-row momentum, early pre-training still lags about two
steps, and a 2$\times$2 intervention under flat-buffer sharding (6 seeds) locates it. Storing the
exact $v$ instead of its row and column factors removes \msci{1.62}{1.39}{1.84} steps, whereas
storing momentum for all rows instead of the hottest 10\% removes only
\msci{0.10}{-0.14}{0.33}. The factored $v$ thus accounts for 95\% of the gap between all-row
momentum and the 8-bit copy. The tested full-moment copies, at 8.4 and 16.4 bits per
parameter, recover another one to two steps; the factorial attributes most of the residual lag
to the factored second moment.

\finding{The knee comes from three distortions of the update, namely a wrong per-row scale of
$v$, the lost column shape of whole matrices and the lost direction of hot rows, and the
plateau after it is the within-row shape of $v$.}

\section{A Per-Row Model Predicts the Damage Before the Runs}\label{sec:model}\label{sec:mech-model}\label{sec:mech-prereg}

The three distortions explain runs we had already done. This section turns them into a model
and tests it on runs designed after the model was written down.

\subsection{The Model}

\textbf{A recovery rescales each row's update.} After a recovery, a lost row's update is the
failure-free one times a multiplier $\psi_i(n)$ that starts away from one and decays back to one
as $m$ and $v$ refill. Zeroed momentum starts it at $1-\beta_1=0.1$ and lets it rise as
$1-\beta_1^n$, and a $v$ that is $\rho$ times too large starts it near $1/\sqrt{\rho}$.

\textbf{Progress against cost.} At every step, row $i$ lowers the loss by $a_i\psi_i$, its
first-order progress along its own update direction, and raises it by $b_i\psi_i^2$, the
second-order cost of gradient noise and curvature. Their ratio $\kappa_i=b_i/a_i$ says whether
the row's steps are too small or too large, and the multiplier that helps most is
$1/(2\kappa_i)$. Summed over the steps after a failure, the extra loss is
\begin{equation}
  \Delta L=\textstyle\sum_ia_i\big[T_1(\psi_i)-\kappa_iT_2(\psi_i)\big],
\end{equation}
where $T_1=\sum_n(1-\psi_i(n))$ counts the progress lost and $T_2=\sum_n(1-\psi_i(n)^2)$ the
cost saved by the smaller steps. Zeroed momentum gives $T_1=9$ and $T_2\approx13.7$, so it hurts
only when the lost progress outweighs the saved cost, which happens when
$\kappa_i<(1+\beta_1)/(2+\beta_1)=0.655$.

\textbf{Fitting.} Four interventions on the hottest shard in early pre-training (zeroing $m$
alone, and multiplying $v$ by 4, by 16 or by 1/4 with $m$ exact) fit $\kappa=0.334$. Steps
are then slightly too small, and the model predicts about 2.9 steps for zeroed momentum against
3.14 measured. Later in training, losing momentum no longer hurts, which is why fine-tuning
needs only 0.046 bits.

\begin{figure}[t]
\centering
\includegraphics[width=\columnwidth]{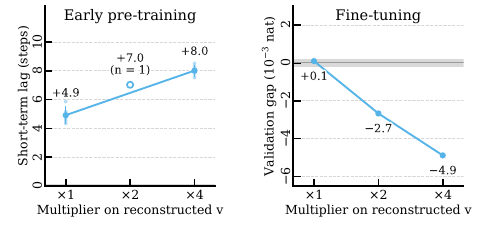}
\vspace{-20.0pt}
\caption{Row scales only, with the reconstructed $v$ multiplied by 1, 2 or 4, after losing the
hottest shard (per-matrix sharding). Left, short-term lag in early pre-training (step 200), 6
seeds (dots) with mean and 95\% $t$ interval; $\times2$ one seed. Right, validation gap in
fine-tuning (step 1,417), one run.}
\label{fig:vscale}
\end{figure}

\textbf{The phase decides whether a recovery error helps or hurts.}\label{sec:mech-stage} Each
intervention changes sign at its own $\kappa$ threshold, and \cref{fig:vscale} shows one such
intervention, enlarging the recovered $v$. Early pre-training lies below all of
them, so enlarging steps helps and shrinking them hurts, and multiplying the recovered $v$ by
4 adds \msci{3.09}{2.63}{3.56} steps of lag (6 seeds). In fine-tuning, shrinking the step
improves validation ($v\times4$ gives $-4.89\times10^{-3}$\,nat at step 1,417), and in
large-batch pre-training the sign flips between steps 700 and 1,500. No fixed over- or
underestimate of $v$ suits every phase, so a recovery should reconstruct faithfully with one recipe.

\subsection{Prediction 1: Momentum Energy Sets the Hot-Row Curve}

Because the damage adds up over rows, storing momentum for rows $S$ recovers the share of
momentum energy that $S$ holds, where a row's energy $A_i=\sum_jm_{ij}^2/\sqrt{v_{ij}}$ is its
momentum times the step it drives in the update. With
$\shareA(S)=\sum_{i\in S}A_i/\sum_iA_i$, the model gives
\begin{equation}
  h(S)=h(\emptyset)-\big[h(\emptyset)-h(\text{all})\big]\,\shareA(S).\label{eq:mech-share}
\end{equation}
Here $h(S)$ is the short-term lag when the momentum of rows $S$ is stored. Both $R_i$ and $A_i$
follow token frequency, so the top 10\% of embedding rows by row scale hold 0.864 of the
energy, and a random 10\% hold only 0.105.

\begin{table}[t]
\caption{Hot-row ablation in early pre-training (per-matrix sharding, 12 runs).
Frozen is the band committed before the runs; measured is the short-term lag in steps, mean
and 95\% $t$ interval; share is the part of the momentum damage recovered. Anchors were
measured beforehand.}
\label{tab:mech-frac}
\vspace{-1.7pt}
\centering
\scriptsize
\setlength{\tabcolsep}{3pt}
\begin{tabular}{@{}lrrr@{}}
\toprule
Momentum rows & Frozen & Measured & Share \\
\midrule
none & anchor & 4.85 [4.47, 5.23] & 0\% \\
hottest 1\% & 2.51 to 3.83 & 3.52 [3.29, 3.76] & 42\% \\
hottest 3\% & 2.12 to 3.08 & 2.74 [2.49, 3.00] & 66\% \\
hottest 10\% & 1.80 (anchor) & 1.92 [1.67, 2.17] & 92\% \\
hottest 30\% & 1.67 to 1.70 & 1.84 [1.59, 2.08] & 95\% \\
all & 1.64 (anchor) & 1.66 [1.41, 1.92] & 100\% \\
random 10\% & 4.43 to 4.44 & 4.50 [4.27, 4.73] & 11\% \\
coldest 10\% & 4.75 & 4.83 [4.57, 5.09] & about 0\% \\
\bottomrule
\end{tabular}
\vskip -0.1in
\end{table}

\begin{figure}[t]
\centering
\includegraphics[width=\columnwidth]{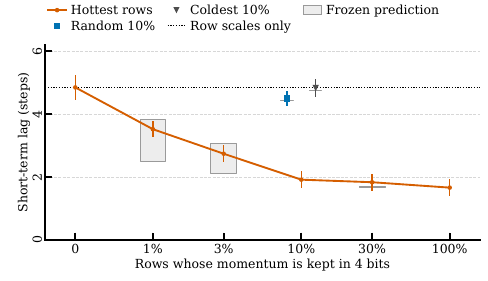}
\vspace{-19.3pt}
\caption{Short-term lag after losing the hottest shard (early pre-training, step 200, per-matrix sharding) against the fraction of rows whose momentum is kept at 4 bits. Mean and 95\% $t$ interval over 12 runs; boxes are the predictions frozen before the runs.}
\label{fig:hotfrac}
\end{figure}

\textbf{A prediction frozen before the runs holds.} We committed the predictions of
\cref{eq:mech-share} for every hot-row fraction, and for random and coldest rows at the same
budget, to version control before any of the 12 runs started. A variant is \emph{excluded} if
its 95\% interval misses the predicted band, and \emph{accurate} if the 90\% interval of its
paired prediction error lies within $\pm0.3$ steps; for no hot rows, which must reproduce the
row-scale-only anchor, this error is $-0.00$ [$-0.18$, 0.18]. As \cref{tab:mech-frac} and \cref{fig:hotfrac} show, no
variant is excluded, the variants with no hot rows and with random rows are accurate, both
anchors reproduce, and the lag falls monotonically with the fraction. Random rows lag
\msci{2.58}{2.34}{2.82} steps more than hot rows at the same budget (\msci{2.55}{2.06}{3.05} at
1.7B, \cref{app:mech-prereg17}) and recover about 11\%,
close to their energy share, and the coldest rows equal storing none. The recovery comes from
choosing rows by row scale, and the choice is free because row scales are already kept.

\subsection{Prediction 2: The Same Split Protects Muon and Adafactor}\label{sec:optx}\label{sec:eval-optx}

\begin{table*}[t]
\caption{One failure under three optimizers (flat-buffer sharding). Pre-training: short-term
lag in steps (6 runs); fine-tuning: largest validation gap over three failure steps
($10^{-3}$\,nat, one run each). AdamW and Adafactor lose the embedding shard in pre-training and
a middle-layer shard in fine-tuning; Muon rows name their shard and share the whole-model
budget of 0.426 bits.}
\label{tab:optx-main}
\vspace{0.0pt}
\centering
\footnotesize
\raggedcells
\setlength{\tabcolsep}{3pt}
\begin{tabular}{@{}p{2.4cm}p{2.1cm}p{3.0cm}rrrrr@{}}
\toprule
& & & Bits per & \multicolumn{2}{c}{Pre-training lag} & \multicolumn{2}{c}{Fine-tuning gap} \\
\cmidrule(lr){5-6}\cmidrule(l){7-8}
Optimizer & State it keeps & What \sys{} keeps & parameter & survivors only & \sys & survivors only & \sys \\
\midrule
AdamW & momentum and second moment & row and column scales of $v$, 1-D $v$, 4-bit momentum of the hottest 10\% of rows & 0.46 & 6.36 & 2.35 & 28.6 & 0.79 \\
Muon, matrices (middle-layer shard) & momentum only & hot rows chosen by momentum row norm, with a 1-bit-per-row mask & 0.426 & 0.1 & 0.1 & 0.45 & 0.12 \\
Muon, embedding with AdamW (embedding shard) & momentum and second moment & as for AdamW & 0.426 & 2.49 & 0.86 & 6.78 & 0.52 \\
Adafactor & row and column factors of $v$ & the factors themselves, an exact copy & 0.046 & 11.64 & 0.64 & 0.26 & $-0.11$ \\
\bottomrule
\end{tabular}
\vskip -0.1in
\end{table*}

The direction-and-scale view predicts what other adaptive optimizers need, and
\cref{tab:optx-main} tests it on two that split their state differently from Adam.
Muon~\citep{jordan2024muon} keeps only a momentum for its matrices and normalizes it, so it has
no $v$ to get wrong. Losing Muon's matrices barely hurts, by at most 0.2 steps in pre-training
and at most $0.45\times10^{-3}$\,nat in fine-tuning, against $28.6\times10^{-3}$ for AdamW in
the same cell. Its embedding is still managed by AdamW, and there \sys{} cuts the lag from
\msci{2.49}{2.17}{2.80} to 0.86 steps. Adafactor~\citep{shazeer2018adafactor} keeps only row
and column factors of $v$, so the 0.046-bit scales of \sys{} are an exact copy of its state.
They cut the embedding lag from \msci{11.64}{10.33}{12.94} to \msci{0.64}{0.60}{0.67} steps, and
in fine-tuning every Adafactor recipe keeps the validation gap within about
$1\times10^{-3}$\,nat.

\textbf{Most frozen predictions hold, and one marks the boundary.} We froze 119 numerical bands
and 44 falsifiable statements for these two optimizers before running them. Of these, 105 bands
and 40 statements hold, including every statement for Muon. The one consequential miss is
Adafactor's embedding, whose rows have no momentum buffer and lose more than the energy argument
predicts under survivors only, 11.64 steps against a predicted 3 at most. The argument
thus transfers to AdamW and Muon but not fully to an embedding that keeps no momentum.

\subsection{Where the Model Fails}

The model gets the location of the damage right but not every magnitude. When survivors only
underestimates $v$ many-fold in fine-tuning, its quadratic term overestimates the loss by one to
two orders of magnitude, because it has no saturation term. Its time course is early in the
first 10 steps and low over steps 21 to 70, by up to 1.7 steps, since it has no term for lagging
rows catching up by themselves.

\finding{A per-row model predicted the hot-row curve before the runs, with none of eight
variants excluded, and the direction-and-scale view carries over to Muon and Adafactor, where
105 of 119 frozen bands hold.}

%% file: sections/05_method.tex
\section{\sys{} Design}\label{sec:method}

\sys{} starts from what the surviving GPUs already hold and adds only what they cannot supply.
It is a fault-tolerant training layer that keeps this extra redundancy for each optimizer
shard on another host and, after a failure, rebuilds the current state of the lost shard so
that training continues without rollback. Its encoder decides what to add, its placement keeps
the redundancy alive when a host fails, and its pipeline refreshes it every step at negligible
cost.

\subsection{Encoder: A Ladder from 0 to 0.46 Bits}\label{sec:method-recipe}

\begin{table}[t]
\caption{\sys's redundancy from 0 to 0.46 bits per parameter. Each rung adds to the one above;
lag is the short-term lag in early pre-training after losing the embedding shard (flat-buffer
sharding, 6 seeds).}
\label{tab:ladder}
\vspace{-0.4pt}
\centering
\footnotesize
\raggedcells
\setlength{\tabcolsep}{2pt}
\begin{tabular}{@{}p{1.35cm}rp{1.6cm}p{1.3cm}p{1.6cm}r@{}}
\toprule
& & & & & Lag \\
Rung & Bits & Adds & Protects & Enough for & (steps) \\
\midrule
Survivors only & 0 & nothing & none & none & 6.36 \\
Scales only & 0.046 & row and column scales of $v$, 1-D $v$ & scale & fine-tuning & 5.40 \\
\sys & 0.46 & 4-bit momentum of the hottest 10\% of rows & direction & early pre-training & 2.35 \\
\bottomrule
\end{tabular}
\vskip -0.1in
\end{table}

\sys{} reads its recipe off the findings above, and \cref{tab:ladder} builds it up as a ladder
in which every rung is justified by one finding and costed in bits. A natural alternative
compresses all of $m$ and $v$, as low-bit optimizers do~\citep{li2023memory,dettmers2022blockwise},
but the published 4-bit optimizer stores 18$\times$ more bits than \sys{} and lags only 0.88
steps less. This is the paired difference within one separate run set, in which the 4-bit
optimizer lags 1.28 steps and \sys{} 2.16.

\textbf{Rung 0: what the survivors supply (0 bits).} The high 16 bits of every master weight live
in the bf16 copy that every GPU holds, so the master weights lose only their low 16 bits. Under
per-matrix sharding the surviving rows of each matrix give the column shape of $v$, and nothing
gives back the lost $m$. Survivors only sets each lost row of $v$ to the column mean of
the surviving rows, a 1-D parameter to the mean of its surviving elements, and a matrix lost whole
to zero, and it zeroes $m$, leaving the step counter and the learning rate unchanged; unlike
reset rules, it adds no warm-up. This
rebuild misestimates the scale of each row, has no surviving rows for matrices lost whole, and
loses the direction of the hot rows.

\textbf{Rung 1: row and column scales (0.046 bits).} Row scales $R_i$ (0.0266 bits per parameter)
remove the row-level error in the scale $\sqrt{v}$, column scales $C_j$ (0.0154) restore the
column shape of matrices lost whole, and the $v$ of 1-D parameters (0.0035) is kept as is. The
decoder rebuilds $\hat v_{ij}=R_iC_j/\sum_{j'}C_{j'}$, and this rung is enough for fine-tuning.
Under per-matrix sharding the surviving rows already carry the column shape, so \sys{} drops the
column scales and the 1-D $v$ (0.44 bits in total), and dropping them changes nothing
($+0.00\pm0.07$ SE steps).

\begin{figure}[t]
\centering
\includegraphics[width=\columnwidth]{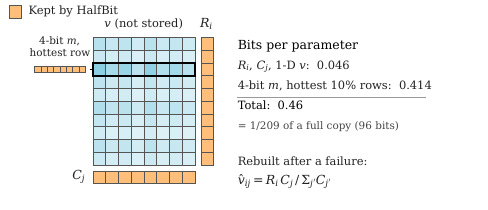}
\vspace{-25.0pt}
\caption{What \sys{} keeps for one weight matrix: row scales $R_i$, column scales $C_j$ and
4-bit momentum of the hottest 10\% of rows, with bits per parameter for Qwen3-0.6B and the
rebuilt second moment.}
\label{fig:keep}
\end{figure}

\textbf{Rung 2: hot-row momentum (0.41 bits, 0.46 in total).} 4-bit momentum for the 10\% hottest
rows of each matrix by the current $R_i$, in symmetric blocks of 256 elements, restores the
direction where early pre-training needs it. \Cref{fig:keep} shows this rung for one matrix.
The three rungs cost 0.4600 bits per parameter, or 1/209 of a full fp32 copy (Qwen3-0.6B; 0.439
at 1.7B and 0.432 at 4B), and the momentum takes 90\% of the budget. For an optimizer without a second moment,
such as Muon, the encoder picks hot rows by momentum row norm instead.

\textbf{One rebuild, whatever survives.} The rebuild is one function that uses whatever
redundancy is present and falls back to survivors only for anything missing. Running
with scales only, or losing a shard together with the GPU that holds its backup, takes the
same path with less input. In early pre-training under per-matrix sharding (6 runs), we lose
the hottest shard together with the GPU holding its backup, so two of the four shards are gone.
Training then lags 3.92 [3.16, 4.67] steps, $+0.61$ [0.12, 1.10] more than the same two-shard
loss with the backup intact (3.31 steps). Nothing is tuned: the same recipe and the same
rebuild serve every phase and both sharding layouts, and the column scales are dropped where
the surviving rows already carry them.

\subsection{Placement: Survive the Loss of a Host}\label{sec:method-placement}

\sys{} requires a fault-tolerant runtime that keeps the surviving GPUs training and rebuilds
the communicator, the set of processes that exchange data in collective operations, without the
failed GPU, as torchft does~\citep{pytorch2025torchft}. A
neighboring GPU would fail together with its host, so each GPU instead sends its redundancy
every step to its backup holder, the next GPU past its own host on a ring fixed in advance, so
a single GPU and a whole host share one recovery path. When a backup holder is lost together
with the shard it protects, that shard falls back to survivors only. Unlike hybrid
sharding~\citep{fsdp,pytorch2025torchft}, which keeps a full optimizer copy in every replica
group, \sys{} adds no optimizer replica. The optimizer state is still sharded once across all
GPUs, the backup of each shard is held by a GPU in another replica group on another host, and
the groups decide only where backups live.

\subsection{Pipeline: Refresh Every Step at Negligible Cost}\label{sec:method-overhead}\label{sec:method-recovery}\label{sec:method-takeover}

Every step, each GPU \emph{encodes} its shard, computing the row and column scales and coding
the hot-row momentum, and sends the result, its \emph{stream}, to its backup holder. A
straightforward implementation launches thousands of small kernels per step and sorts every
matrix on the CPU, whereas \sys{} reads $v$ once in a Triton~\citep{tillet2019triton} kernel,
fuses the statistics into the AdamW kernel, codes the hot-row momentum in a single kernel, and
overlaps all exchanges with the next forward pass.

After a failure, the runtime rebuilds the communicator and the backup holder supplies the lost
shard's latest complete stream. The surviving GPUs supply the row sums they computed when they
encoded that step, so the decoder picks exactly the encoder's hot rows. By default a
replacement GPU receives the rebuilt shard and continues training; with in-place takeover, the
backup holder instead \emph{takes over} the lost shard, updating it in place of the failed GPU
while other groups keep training, until the replacement arrives. \sys{} then
\emph{re-encodes}, sending fresh streams to the new backup holders so that every shard is
protected again. A failure during a transfer falls back to the scales of the previous complete
step, without momentum if that step's momentum codes are gone, so the lost shard's state is at
most one step older than the rest and its scales, hot rows and momentum codes always come from
one step. A lost shard whose backup holder has no complete
stream falls back to survivors only. In CPU cross-checks, the simulation used for the quality
results and the native multi-GPU implementation reconstruct the same moments bit for bit (72
configurations), and the native implementation's single-process emulator and real multi-GPU
path agree bit for bit. \Cref{app:system} gives the bit account, the group placement and the recovery and
takeover steps in full.

%% file: sections/06_evaluation.tex
\providecommand{\msci}[3]{\ensuremath{#1\,[#2, #3]}}

\section{Evaluation}\label{sec:eval}

The findings so far concern quality after one failure. This section asks whether \sys{} holds
up as a system, in memory and time, across many failures and when its own redundancy is lost.

\subsection{Setup}\label{sec:eval-setup}

Quality results follow the measurement protocol above, and system measurements run on four RTX
A5000 GPUs. We project per-step cost to 8B parameters on 4 replica groups of 8 H100 GPUs by
timing \sys's kernels at that per-GPU shape and scaling between the bandwidth ratio and no
speedup. The baselines are the six recovery families from the background section.

\textbf{Repeated failures.} One run per recovery rule goes to the end under a synthetic
schedule of about one failure per 1,000 steps, mixing single-GPU and whole-host failures as in
FT-HSDP. Early pre-training sees 20 failures in 20,000 steps and fine-tuning sees 4 in its 3
epochs, with two no-failure references to bound the noise of rerunning. The lag $t-s$ compares
the step $t$ at which a run reaches a validation loss with the step $s$ at which the references
first reach it.

\subsection{\sys{} Needs the Least Memory Among Methods That Lose Few Steps}\label{sec:eval-e2e}\label{sec:eval-prior}\label{sec:eval-cost}

\sys{} loses 2 to 3 steps per failure with the optimizer state stored once, a 14\,MB stored
backup per GPU and no CPU memory. The published 4-bit and 8-bit optimizers, used as copies,
lose one or two steps less but need 18 to 62 times its memory,
while reset rules lose more steps and exact methods need gigabytes. \Cref{tab:cost-main} lists
every method's costs.

\subsection{Per-Step Time and Memory Are Negligible}\label{sec:eval-overhead}

Our 4-GPU testbed trains Qwen3-0.6B with the fine-tuning recipe, its optimizer state split
per matrix, at about 2.7 seconds per step, and switches \sys{} on and off in alternating
windows within one process.

\textbf{Step time.} On this testbed, the full 0.46-bit recipe adds about 0.10\% to the median
step time, with a 95\% within-run pair-bootstrap interval of 0.03\% to 0.24\% from a single
run. The recipe that \sys{} uses under per-matrix sharding, without column scales, adds 0.05\%.
The cost is this small because the statistics are fused into the AdamW kernel, which runs as
fast as plain AdamW (6.37 vs.\ 6.38\,ms), so only hot-row selection and momentum coding add
kernel time, 1.14\,ms per step on one GPU. Under flat-buffer sharding, a microbenchmark of the
whole optimizer step on the four GPUs finds that \sys{} adds 2.7\,ms to that step for
Qwen3-0.6B and 5.7\,ms for Qwen3-1.7B, read at the slowest GPU, or about 0.1\% of the 0.6B
step. This is time added to the whole multi-GPU step, whereas the 1.14\,ms counts only the
added kernels on one GPU. At the 8B per-GPU shape we estimate 0.04\% to 0.16\% of an H100
step.
\Cref{app:overhead} breaks these costs down.

\textbf{Memory.} At 8B parameters across 32 GPUs, \sys{} stores a 14\,MB backup per GPU, the
payload of 0.46 bits per parameter. The published low-bit optimizers used as copies store 18 to
62 times more, and exact copies store gigabytes. On our four-GPU testbed, \sys{} adds 10.8\,MiB
per GPU at the training peak, essentially the backup itself.

\textbf{Restoring the state takes a fraction of a step.} We inject the loss of a shard's state
into the running job, so the processes stay up. Rebuilding the lost state then takes a median
of 158\,ms over five recoveries, and the first resumed step takes about 47\,ms longer, about
6\% of one step for the rebuild, or 8\% with the first step. These times exclude failure
detection, process or communicator restart, and the discarded work of the failed step.

\subsection{Repeated Failures Cost No Extra Training}\label{sec:eval-multi}

\begin{figure*}[t]
\centering
\includegraphics[width=\textwidth]{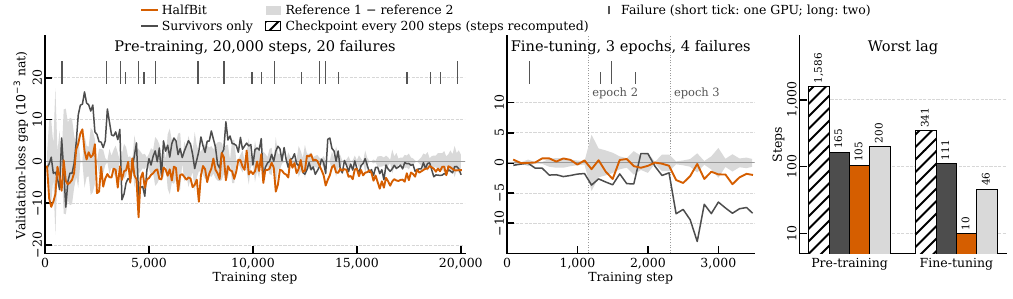}
\vspace{-21.7pt}
\caption{Repeated failures over a whole run with \sys{} or its survivors-only fallback (per-matrix
sharding, one seed each). Left: validation-loss gap to the mean of two no-failure references
($10^{-3}$\,nat); the band is the difference between the two references; ticks mark failures.
Right: worst lag in steps, and steps recomputed with a checkpoint every 200 steps (log axis).}
\label{fig:repeated}
\end{figure*}

\begin{table}[t]
\caption{100 single-GPU failures in 20,000 steps of early pre-training (the same schedule for
every recipe, per-matrix sharding, one run per recipe): lag at the end of the run, or steps
recomputed with checkpointing, and validation gap at step 20,000 against the no-failure
reference. Ahead: the run ends ahead of the reference.}
\label{tab:stress-main}
\vspace{-1.7pt}
\centering
\footnotesize
\setlength{\tabcolsep}{6pt}
\begin{tabular}{@{}lrr@{}}
\toprule
& Lag at end & Validation \\
Recovery & (steps) & gap (nat) \\
\midrule
CheckFree-style reset & $+3{,}728$ & $+0.061$ \\
SPAM-style reset & $+3{,}985$ & $+0.067$ \\
Checkpoint every 200 / 50 steps & 9,067 / 2,467 & -- \\
Survivors only & ahead & $-0.0017$ \\
\sys & ahead & $-0.0022$ \\
\bottomrule
\end{tabular}
\vskip -0.1in
\end{table}

All 96 recoveries complete without divergence (\cref{fig:repeated}). In early pre-training, the
worst lag of \sys{} is $+105$ steps, below the worst lags of the two references against each
other ($+200$ and $+141$), and it ends no worse than either reference; in fine-tuning, its worst
lag is $+10$ steps. Each failure costs only 2 to 3 steps, and part of that lag is
recovered as training continues, so over 20 failures the end-to-end gap stays inside the noise
between two reruns of the same run, and recoveries do not make gradient spikes more frequent.
The survivors-only fallback also ends below the references, so the long run separates \sys{} from
checkpointing and resets, not from survivors only. On the same schedules, checkpointing every 200 steps
recomputes 1,586 steps (7.9\%) in early pre-training and 341 (9.8\%) in fine-tuning. In early
pre-training the CheckFree-style and SPAM-style resets fall up to about 1,700 steps behind in
mid-run, and their final validation gaps correspond to about 340 and 1,200 steps of training at
the local slope.

\textbf{With 100 failures, reset rules fall thousands of steps behind.} Under a harsher schedule
of 100 single-GPU failures in 20,000 steps, reset rules end about 3,700 to 4,000 steps behind,
while \sys{} ends level with the reference (\cref{tab:stress-main}).

\subsection{Under the Megatron Layout, the Extra Bits Pay Off for Single-GPU Failures}\label{sec:eval-megatron}

We repeat the default setting with Megatron's own distributed-optimizer layout over 4 GPUs
(early pre-training at step 200, 6 seeds). Our default layout cuts one buffer of all
parameters into four contiguous quarters, whereas Megatron first groups the parameters into
buckets for gradient reduction and cuts each bucket into four ranges, so every GPU's shard
spreads over the whole depth of the model. Averaged over which of the four GPUs fails, \sys{}
lags \msci{0.92}{0.67}{1.16} steps, against \msci{3.47}{3.01}{3.93} for its survivors-only rung
and 0.30 for our 4-bit copy. On the embedding-heavy position \sys{} lags 2.09 steps under the
Megatron layout and 2.50 under our default layout. The 2.50 comes from runs with the same seeds
as the default setting's 2.35 but run separately, with references shared with the Megatron
runs, so the real layout leaves the conclusion unchanged. When a whole host fails and takes two
of the four shards, half of the optimizer state, the survivors-only rung lags about as much as
the full 0.46 bits, 3.89 against 3.61 steps. Its validation gap after 200 steps is lower,
$-2.19$ against $+3.32$ steps, which can reflect a change in step size and by itself does not
show better recovery. Restarting the second moment of wholly lost
matrices enlarges the early steps, and early in pre-training larger steps help. In fine-tuning,
the scales keep training at the reference even under whole-host loss. The extra bits thus pay
off when a single GPU is lost and in fine-tuning, and when half of the state is gone early in
pre-training, the survivors-only rung is enough.

\subsection{Goodput Stays Close to Exact Recovery}\label{sec:eval-goodput}

\emph{Goodput} is the fraction of GPU time that advances training. We estimate it with a model
of 16,384 GPUs that draws failures at a fixed rate per GPU, re-optimizes each method's
checkpoint interval and uses the recovery and restart times listed in \cref{app:goodput}. With
stop-all recovery, which pauses every replica group until the failed one is back, \sys{} reaches
96.41\% to 96.53\%, up to 0.47 points above asynchronous checkpointing and within 0.39 of
Gemini at its self-reported zero overhead. When backup holders take over a failed group's shard
while other groups train, \sys{} reaches 97.58\% to 97.70\% against 97.77\% to 97.92\% for
torchft. At the same 8 replica groups, torchft keeps 2.9$\times$ the per-GPU model-state memory,
because every group holds its own full optimizer copy. On 4 GPUs arranged as 2 groups of 2,
this takeover rebuilds the lost state, including its statistics, decoding and re-encoding, in
0.20 to 0.26\,s while the other group keeps training; the values at 16,384 GPUs remain model
projections.

%% file: sections/07_related.tex
\section{Related Work}\label{sec:related}\label{sec:related-work}

\textbf{Compressing optimizer state.} Adafactor~\citep{shazeer2018adafactor}, Adam-mini~\citep{adammini2024}
and SlimAdam~\citep{slimadam2025} factorize or share $v$, low-bit
optimizers~\citep{dettmers2022blockwise,li2023memory} quantize the state, and
AdaPM~\citep{zhang2025adapm} and SkewAdam~\citep{skewadam2026} keep momentum for part of the
parameters. These designs change the optimizer for the whole run, whereas \sys{} keeps full
fp32 Adam and copies out only the part that decides the damage. SPAM reports that random
selection beats magnitude-based selection, whereas choosing rows by row scale beats random
choice in our setting.

\textbf{Fault-tolerant runtimes.} torchft~\citep{pytorch2025torchft} and FT-HSDP~\citep{salpekar2026fthsdp}
keep surviving replicas training and rebuild communicators, GEM~\citep{wu2027gem} and
Leto~\citep{kim2026leto} target narrower failure models, and Bamboo~\citep{bamboo2023} keeps
redundancy for the neighboring pipeline stage. PHOENIX~\citep{xie2026phoenix} poses our problem
and answers it with a full copy of the optimizer shard. Leto makes bitwise exactness a design
goal, and FT-HSDP already accepts a recovery trajectory that differs from the failure-free one.
\sys{} relies on such a runtime, measures this deviation and keeps it to 2 to 3 steps.

\textbf{Elastic training.} Oobleck, ReCycle, FlashRecovery and
MeCeFO~\citep{oobleck2023,recycle2024,flashrecovery2025,mecefo2025} reconfigure parallelism
after a failure, which is orthogonal to protecting the optimizer state.

%% file: sections/08_conclusion.tex
\section{Discussion and Conclusion}\label{sec:conclusion}

\textbf{The direction-and-scale view is a test for any lossy recovery.} Stale copies,
compressed checkpoints and reset rules all hand the optimizer a different direction or scale
for some rows. Asking which rows they get wrong, and in which direction, predicts their cost
better than reconstruction error does. A final loss below the no-failure reference can reflect
a favorable change in update size and does not by itself demonstrate faithful state recovery.

While large-scale training fails every few hours, today's recovery rolls back, replicates the
whole optimizer state, or discards it. We find that training needs far less. A failure hurts
training through the direction and the scale that the lost optimizer state supplies to each
update, and keeping one sum of the second moment per row and per column and a 4-bit momentum
for the hottest rows recovers nearly all of the damage in under half a bit per parameter.
\sys{} keeps only these parts on a GPU of another host and holds each failure to 2 to 3 steps of lag without
rollback, at 1/209 of a full copy and negligible per-step cost.

%% file: sections/appendix.tex
\input{sections/appendix_setup}
\input{sections/appendix_measure}
\input{sections/appendix_mechanism}

\input{sections/appendix_system}

%% file: sections/appendix_setup.tex
\makeatletter
\providecommand{\raggedcells}{\let\ri@apbr\@arrayparboxrestore\def\@arrayparboxrestore{\ri@apbr\raggedright\let\\\tabularnewline}}
\makeatother
\section{Setup details}\label{app:setup}

\subsection{Recipes, failure scopes and settings}\label{app:setup-conv}

\begin{table}[H]
\caption{Fixed recipes on the bit curve, in bits per parameter (Qwen3-0.6B, 4 shards).}
\label{tab:setup-recipes}
\vspace{0.0pt}
\centering
\footnotesize
\raggedcells
\setlength{\tabcolsep}{3pt}
\begin{tabular}{@{}p{2.0cm}p{9.5cm}p{4.8cm}@{}}
\toprule
Bits & Recipe & Variant of; role \\
\midrule
0 & Survivors only: $v \leftarrow$ column mean of surviving rows (under flat-buffer sharding, whole
lost matrices $v \leftarrow 0$), $m \leftarrow 0$, master $\leftarrow$ bf16 on surviving
GPUs & --; the method's survivors-only end under per-matrix sharding; heavy damage under flat-buffer sharding \\
0.027 & Row scales $R$ only (one fp32 per row) & per-matrix variants; mechanism probe \\
0.046 & \sys{} (scales only): $R$ + column scales $C$ + 1-D $v$, $m \leftarrow 0$ & \sys;
enough for fine-tuning \\
0.441 & \textbf{\sys{} under per-matrix sharding}: $R$ + 4-bit momentum of the top 10\% rows by $R$ in each matrix
and of 1-D parameters & \sys; per-matrix cells, large-batch pre-training, repeated failures \\
\textbf{0.460} & \textbf{\sys}: $R$ + $C$ + 1-D $v$ + 4-bit momentum of the top 10\%
hot rows and of 1-D parameters & \sys; \textbf{default} \\
4.15 / 4.17 & \sys{} / \sys{} with all-row momentum & \sys{} / \sys; upper
end for momentum \\
8.4 / 16.4 & 4-bit / 8-bit copies: all of $m$, $v$ block-quantized to 4 / 8 bits & --; reference \\
96 & Full fp32 master + $m$ + $v$ & --; exact recovery = no-failure reference \\
\bottomrule
\end{tabular}
\end{table}

The scope column of \cref{tab:faults} assigns each root cause in the source tables to one scope, as listed below; C4 reports only whether a crash was confined to specific nodes or devices~\citep{c42025}.

\begin{table}[H]
\caption{Failure domains and how we handle them. Shares from Meta FT-HSDP Table~1 (678
unexpected interruptions) and Llama~3 Table~5 (419).}
\label{tab:setup-faults}
\vspace{-0.7pt}
\centering
\footnotesize
\raggedcells
\setlength{\tabcolsep}{4pt}
\begin{tabular}{@{}p{4.2cm}p{2.3cm}p{1.9cm}p{2.4cm}p{5.1cm}@{}}
\toprule
Failure domain & Meta FT-HSDP ($\approx$32K GPUs) & Llama~3 (16K GPUs) & What is lost &
How we handle it \\
\midrule
\textbf{Whole host (default model)}: PCIe devices, host maintenance, kernel faults, system
reboots, SSDs, etc. & 40.6\% (46.0\% including silent data corruption traced to hosts) &
12.6\% & State of all GPUs on the host & Redundancy is held by a backup holder on \textbf{another
host}; each shard is rebuilt as usual \\
Single GPU: HBM, compute units, overheating, etc. & 31.6\% & 64.0\% (62.5\% excluding
silent data corruption) & One shard & Same path; in practice the whole machine is usually
removed, so we count it as a host \\
Multiple hosts: switches / cables (one ToR takes down tens to hundreds of
hosts~\citep{hpn2024}, Sec.~2.3; 32 hosts in one event~\citep{minder2025}, Sec.~6.6) &
5.3\% & 8.4\% & State of several hosts & Shards whose backup holders survive recover as usual;
shards whose backup holders are also lost fall back to the survivors-only rule \\
Whole-job crash: software bugs, NCCL watchdog & 16.1\% & 15.0\% & All processes &
Infrequent on-disk checkpoints \\
\bottomrule
\end{tabular}
\end{table}

\begin{table}[H]
\caption{Training settings.}
\label{tab:setup-settings}
\centering
\scriptsize
\raggedcells
\setlength{\tabcolsep}{4pt}
\begin{tabular}{@{}p{2.0cm}p{2.2cm}p{1.9cm}p{1.2cm}p{3.7cm}p{2.5cm}p{1.9cm}@{}}
\toprule
Setting & Model & Data & Tokens per step & Optimizer and schedule & Failure step & Main
use \\
\midrule
\textbf{\Ptearly} small-batch pre-training from scratch & Qwen3-0.6B architecture, random
initialization & Open\-Web\-Text & 8,192 & AdamW (0.9, 0.95), weight decay 0.1 (2-D parameters
only), lr $3\times10^{-4}$, 500-step warm-up then cosine to $0.1\times$, 20,000 steps in
total & 200 (40\% into warm-up); seeds 13 to 24 and others, 4 to 16 runs per cell & Main
early-pre-training cells \\
\textbf{\Ptlarge} large-batch pre-training from scratch & Same & FineWeb-Edu sample-10BT &
524,288 & AdamW (0.9, 0.95), weight decay 0.1 (following GPT-3~\citep{gpt3} 350M), lr
$3\times10^{-4}$, 700-step warm-up, cosine to 10\%, 5,000 steps (2.62B tokens) & 300 / 700
/ 1,500 / 2,500 / 4,000 / 4,600, 1 run each & Phase: early $\to$ peak $\to$ mid/late \\
\textbf{\Finetune} fine-tuning & Pretrained Qwen3-0.6B & Alpaca-cleaned (2.2\% held out for
validation) & 8 $\times$ 1024 & Hugging Face Trainer defaults: AdamW (0.9, 0.999), weight
decay 0, lr $5\times10^{-5}$, linear decay, no warm-up, 3 epochs, 3,478 steps & Seed 1:
many snapshots from step 53 to 2,920, 1 run each; seed 2: 6 snapshots & Main fine-tuning cells \\
Cross-architecture & OLMo~2 1B (early pre-training, 4 runs; fine-tuning steps 575/1,726);
Qwen3.5-0.8B (with linear-attention layers; fine-tuning steps 601/1,802) & As in the
corresponding setting & & & & \hspace{0pt}Generalization of the per-matrix variants \\
Scale & Qwen3-1.7B and 4B: Early pre-training at step 200, flat-buffer sharding, lose the embedding shard, 6 runs (lr $2\times10^{-4}$ and $1.6\times10^{-4}$);
\Finetune{} steps 1,417/2,520 (1.7B) and 330/1,417/2,520 (4B), flat-buffer sharding, lose a middle-layer shard & Same & & & & \hspace{0pt}Generalization of \sys{} \\
Other optimizers & Muon (matrices with Muon; embeddings and 1-D parameters with AdamW) and
Adafactor (factored second moment, no momentum): Early pre-training at step 200, 6 runs; \Finetune{}, 3
snapshots; flat-buffer sharding & Same & & & & \hspace{0pt}Transfer to other optimizers \\
\bottomrule
\end{tabular}
\end{table}

\clearpage
\section{Extended related work and discussion}\label{app:related-full}

This appendix gives the cost comparison (\cref{tab:cost-main}), the extended related
work, a discussion, and the full numbers behind other optimizers, scales and architectures.

\begin{table}[H]
\caption{Cost of each recovery method in normal operation and for one failure.}
\label{tab:cost-main}\label{tab:cost}
\centering
\scriptsize
\raggedcells
\setlength{\tabcolsep}{3pt}
\begin{tabular}{@{}p{2.0cm}p{2.9cm}rrrrp{1.7cm}p{1.5cm}@{}}
\toprule
& & Per-step & GPU memory & Host memory & Training lost & & Recovery \\
Method & Keeps, and where & time (\%) & per GPU (GB) & per GPU (GB) & per failure (steps) & Recovers to & time \\
\midrule
Checkpointing, DCP async & full state on remote storage, every 200 steps & 0.20 & 7.0 & 3 & 100 & last checkpoint & not reported \\
ECCheck & erasure-coded checkpoint in other hosts' memory, every 200 steps & 0.015 & 7.0 & 8.3 & 100 & last checkpoint & not reported \\
BitSnap & quantized checkpoint, every 200 steps & 0.11 & 7.0 & 2.3 & 100 & last checkpoint & not reported \\
ExCP & pruned checkpoint, every 1,000 steps & 0.003 & 7.0 & 3.4 & 500 & last checkpoint & not reported \\
FT-HSDP & optimizer state in every replica group & 0 & 16.0 & 0 & 0 & exact state & 3\,min \\
torchft & optimizer state in every replica group & not reported & 16.0 & 0 & 0 & exact state & not reported \\
Gemini & full state in other hosts' memory, every step & 0 & 7.1 & 12 & 1 to 2 & exact state & 7 to 12\,min \\
PHOENIX & optimizer shard in a neighbor's host memory, every step & $-0.38$ to 1.15 & 7.0 & 12 & 0 & exact state & under 40\,s \\
REFT & host-memory snapshot with parity & 1 to 3 & 7.0 & 9 & 0 & exact state & 0.84\,s \\
Stale state, 8 steps old & layers whose drift crosses a threshold, on remote storage & 0.06 to 0.10 & 7.0 & 3 & 1.2 & stale state & 5 to 10\,s \\
Stale state, 50 steps old & layers whose drift crosses a threshold, on remote storage & 0.06 to 0.10 & 7.0 & 3 & 3.3 & stale state & 5 to 10\,s \\
CheckFree-style reset & nothing & about 0 & 7.0 & 0 & 3.42 & reset $m$, $v$ & 30\,s \\
SPAM-style reset & nothing & about 0 & 7.0 & 0 & 4.50 & reset $m$, $v$ & not reported \\
Global reset & nothing & about 0 & 7.0 & 0 & 14.27 & reset $m$, $v$ & not reported \\
4-bit optimizer copy & $m$, $v$ at 8.3 bits per parameter & not reported & not reported & not reported & 1.28 & approximate state & not reported \\
8-bit optimizer copy & $m$, $v$ at 28.7 bits per parameter & not reported & not reported & not reported & 0.43 & approximate state & not reported \\
\sys{} & 0.46 bits per parameter on another host's GPU, every step & 0.04 to 0.16 & 7.01 & 0 & 2.16 & approximate current state & 158\,ms \\
\bottomrule
\end{tabular}
\par\vspace{3pt}{\footnotesize\raggedright Normal-operation costs assume 8B parameters on 4 replica groups of 8 H100 GPUs. Training lost is measured for early pre-training losing the embedding shard, except for stale state, which is measured under per-matrix sharding with 3 runs; the reset and copy rows come from one run set with 6 runs, in which \sys{} lags 2.16 steps. Per-step time is as each paper reports it. Where a paper reports only the time per checkpoint, we convert it to one checkpoint every 200 steps (DCP, BitSnap and LayerCheck), and FT-HSDP, Gemini and CheckFree claim no per-step overhead. Memory that a paper does not report follows from its published mechanism, and ECCheck's per-step time is also derived from its mechanism. The per-step time and memory of \sys{} are our estimates; it adds a 14\,MB stored backup per GPU to the 7.0\,GB. Memory counts each method's stored copy or backup. The recovery time of \sys{} is the median restoration of the lost state in a live process on the 4-GPU testbed, without failure detection or restart. Checkpointing rolls training back, Gemini replays steps, and FT-HSDP also pauses for about 3 minutes and again for about 100 seconds when the failed replica rejoins. Gemini's recovery time ranges from software to hardware failures, and REFT reports only the loading time. Not reported means that the source gives no value.\par}
\end{table}

\subsection{Extended related work}\label{app:related-extra}

\textbf{Exact recovery: full copies or codes.}
Gemini~\citep{wang2023gemini} checkpoints model state into other machines' host memory every
step. PHOENIX~\citep{xie2026phoenix} takes parameters from another rank with the same
coordinates, copies the optimizer shard in full into a neighbor's host memory every step,
and hot-swaps spare machines. torchft~\citep{pytorch2025torchft} and FT-HSDP~\citep{salpekar2026fthsdp} use
data-parallel replica groups as the unit of fault tolerance: a failed group copies weights
and optimizer state back from a healthy replica while the other groups continue.
REFT~\citep{wang2023reft} snapshots parameters into host memory with XOR parity, and the peer
recomputes optimizer state from gradients. ECCheck~\citep{qi2025eccheck} erasure-codes
checkpoints into host memory across nodes. Two recent works use less redundancy but assume
different failure models. GEM~\citep{wu2027gem} erasure-codes parameters and optimizer
state with wide stripes inside each GPU's own memory (redundancy about 2.3\% of the
protected bytes, about 0.5\% per step); since a stripe lives on one GPU, it cannot recover
a lost GPU, and its authors state that GPU failures still need checkpoints.
 Leto~\citep{kim2026leto} handles only failures in which the
process dies but the GPU remains usable, keeps parity in host memory on the same machine,
and makes bitwise equality with the failure-free run a design goal. This class recovers bit
for bit, at the price of a full copy, of moving the full state into host memory every step,
or of keeping redundancy in the same failure domain as the data. PHOENIX poses the same
problem and copies the optimizer shard in full, whereas we store
0.46 bits.

\subsection{Discussion}\label{app:discussion}\label{sec:discussion}

\textbf{Relation to replica methods (HSDP / torchft).} Training that already uses HSDP,
where optimizer state is replicated across groups, saves nothing with our method; our
setting is a single copy of the optimizer state. If the optimizer state is sharded globally
across groups with one copy and our redundancy lets backup holders take over a failed GPU's shard
in place (the group mechanism), then with the same number of groups per-GPU model-state
memory (weights + gradients + master + $m$ + $v$) is 37\% to 66\% lower than torchft
(50\% to 87\% for optimizer state only), and goodput is within 0.33\,pp (16,384 GPUs:
in-place takeover 97.58 to 97.70\%, torchft 97.77\% / 97.92\% with racks placed across groups
/ a dedicated failure domain per group; gap 0.07 to 0.33\,pp). The group mechanism and the in-place
takeover, verified bit for bit on CPU, are described in \cref{app:group,app:takeover}.

\textbf{Is lossy recovery acceptable?} Leto makes bitwise exactness a design goal, arguing
that small perturbations can silently move training to a different optimum that is hard to
diagnose (Leto Sec.~3.1). Our answer is to measure the perturbation: 2 to 3 steps per
failure. With 20 repeated failures (\sys, 1 run), our largest lag in the catch-up
reading is $+105$ steps (at step 8,500), inside the noise band of the two failure-free
reruns compared with each other (largest lags $+200$ / $+141$ steps), and the end point is
no worse than failure-free. FT-HSDP also accepts trajectory deviation during recovery at
100K GPUs.

\textbf{Architecture.} On OLMo~2 1B and Qwen3.5-0.8B (with linear-attention layers), row
scales likewise bring the damage of losing the hot shard in fine-tuning back near the
no-failure reference, and in OLMo early pre-training hot-row momentum likewise recovers most of the damage. These cells use per-matrix variants without column scales.

%% file: sections/appendix_measure.tex
\providecommand{\msci}[3]{\ensuremath{#1\,[#2, #3]}}
\providecommand{\mspm}[2]{\ensuremath{#1 \pm #2}}
\providecommand{\msknat}{\ensuremath{{\times}10^{-3}}\,nat}

\section{Measurement details}
\label{app:measure}

\subsection{Phases, sharding layouts and readings}
\label{app:measure-setup}

\textbf{Readings and references.} At each snapshot, 4 no-failure references (exact recovery with only a $\pm1$\,ulp perturbation) and the recovery runs resume from the same state and continue for 200 steps. The short-term lag covers the stretch right after recovery; the validation gap covers what is left after 200 steps. The reference noise is each reference's deviation from the mean of the other 3.

\textbf{Prior-method variants.} Each prior method first selects, on separate runs, the variant most favorable to it by validation gap (random-GPU mean), and then uses that variant everywhere; our recipes are not selected (\cref{tab:selection}). Large-batch pre-training ran only the CheckFree-style shard reset, with the early pre-training variant; step 1,500 also carries a 50-step warm-up variant.

\begin{table}[H]
\centering
\caption{Variants selected for each prior method.}
\label{tab:selection}
\vspace{-0.6pt}
\small
\begin{tabular}{@{}p{3.0cm}p{7.6cm}p{5.0cm}@{}}
\toprule
 & \ptearly{} & \finetune{} \\
\midrule
CheckFree-style shard reset & learning rate $\times1.2$, no warm-up & learning rate $\times1.0$, 500-step warm-up \\
SPAM-style reset & Per-matrix sharding: no warm-up, exact master weights (in paired runs on seeds 1 to 4 it is 5.27 steps less behind than a 50-step warm-up, and also better on the selection statistic: $-0.0028$ vs.\ $+0.0102$ nat). Flat-buffer sharding: no warm-up (first after re-selection with additional short warm-ups) & 500-step warm-up, applied to all elements \\ %
global reset & no warm-up & 150-step warm-up \\
4-bit optimizer copy & authors' default & same \\
8-bit optimizer copy & block 256, embedding state 32 bits & block 256, embedding also quantized \\
\bottomrule
\end{tabular}
\end{table}

\subsection{Default setting: plotted points, segment differences and full results}
\label{app:measure-flat}

\begin{figure}[H]
\centering
\includegraphics[width=\textwidth]{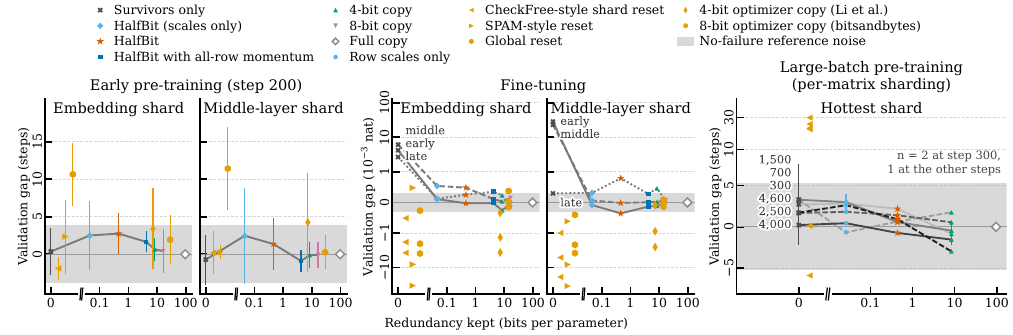}
\vspace{-17.0pt}
\caption{Validation gap 200 steps after losing one shard against bits per parameter kept. Early pre-training (step 200, 6 seeds, mean and 95\% $t$ interval) and fine-tuning (seed 1, three failure steps, symmetric-log axis) use flat-buffer sharding; large-batch pre-training uses per-matrix sharding. Band: reference noise.}
\label{fig:bitcurve-dval}
\end{figure}

\begin{table}[H]
\centering
\caption{Default setting: early pre-training at step 200, flat-buffer sharding, seeds 13 to 18, $n=6$, steps, mean [95\% $t$]; positive = behind. (a) Points of the bit curve, each from one run set (column ``set''; each against its own 4 references, not pooled).}
\label{tab:flat}
\vspace{-0.5pt}
\scriptsize
\setlength{\tabcolsep}{2pt}
\begin{tabular}{@{}rp{3.0cm}ccccc@{}}
\toprule
\multicolumn{7}{@{}l}{\textit{(a) Bit curve}} \\
bits & recipe & emb.\ lag & emb.\ gap & mid.\ lag & mid.\ gap & set \\
\midrule
0 & survivors only & \msci{+6.36}{5.31}{7.41} & \msci{+0.36}{-2.83}{+3.54} & \msci{+0.11}{-0.42}{+0.63} & \msci{-0.72}{-4.04}{+2.60} & 1 \\ %
0.046 & \sys{} (scales only) & \msci{+5.07}{4.71}{5.43} & \msci{+1.83}{0.12}{3.54} & \msci{+0.70}{-0.45}{+1.85} & \msci{-0.40}{-1.96}{+1.16} & 2 \\ %
\textbf{0.46} & \textbf{\sys{}} & \msci{\mathbf{+2.35}}{2.06}{2.64} & \msci{\mathbf{+2.75}}{0.04}{5.47} & \msci{\mathbf{+0.36}}{0.06}{0.66} & \msci{\mathbf{+1.36}}{-2.13}{+4.85} & 1 \\ %
4.17 & \sys{} with all-row momentum & \msci{+2.05}{1.76}{2.34} & \msci{+1.65}{0.25}{3.06} & \msci{+0.25}{0.07}{0.43} & \msci{-0.89}{-2.31}{+0.52} & 3 \\ %
8.4 & 4-bit copy & \msci{+0.42}{0.31}{0.53} & \msci{+0.65}{-0.87}{+2.17} & \msci{+0.06}{-0.12}{+0.23} & \msci{-0.12}{-1.88}{+1.65} & 1 \\ %
16.4 & 8-bit copy & \msci{+0.29}{0.17}{0.40} & \msci{+0.42}{-2.53}{+3.37} & \msci{+0.29}{-0.10}{+0.68} & \msci{-0.10}{-1.88}{+1.69} & 3 \\ %
0.441 & no column scales & \msci{+2.18}{1.85}{2.52} & \msci{+2.14}{0.63}{3.66} & \msci{+0.60}{0.28}{0.91} & \msci{-0.19}{-1.95}{+1.58} & 1 \\ %
\midrule
\multicolumn{7}{@{}l}{\textit{(b) Prior methods, run set 5}} \\
bits & method & emb.\ lag & emb.\ gap & mid.\ lag & emb.\ lag $-$ \sys & emb.\ gap $-$ \sys \\
\midrule
0.46 & \sys{} (anchor) & \msci{+2.16}{1.88}{2.44} & \msci{+2.48}{-0.34}{+5.30} & \msci{+0.54}{0.28}{0.80} & -- & -- \\
0 & CheckFree-style shard reset & \msci{+3.42}{3.17}{3.68} & \msci{-1.89}{-3.44}{-0.35} & \msci{+0.80}{0.15}{1.45} & \msci{+1.27}{0.91}{1.63} & \msci{-4.38}{-7.85}{-0.90} \\
0 & SPAM-style reset (no warm-up) & \msci{+4.50}{4.11}{4.89} & \msci{+2.35}{-2.59}{+7.28} & \msci{-0.04}{-0.40}{+0.32} & \msci{+2.34}{1.82}{2.86} & \msci{-0.13}{-6.64}{+6.37} \\
0 & global reset & \msci{+14.27}{11.53}{17.02} & \msci{+10.65}{6.42}{14.89} & \msci{+14.26}{11.58}{16.94} & \msci{+12.12}{9.21}{15.02} & \msci{+8.17}{2.32}{14.02} \\
8.30 & 4-bit optimizer copy & \msci{+1.28}{1.07}{1.48} & \msci{+3.39}{-2.01}{+8.78} & \msci{+0.26}{0.01}{0.51} & \msci{-0.88}{-1.04}{-0.72} & \msci{+0.90}{-3.89}{+5.70} \\
28.72 & 8-bit optimizer copy & \msci{+0.43}{0.30}{0.56} & \msci{+1.96}{-1.35}{+5.27} & \msci{+0.16}{-0.03}{0.36} & \msci{-1.73}{-2.01}{-1.44} & \msci{-0.53}{-4.46}{+3.41} \\
\bottomrule
\end{tabular}
\par\vspace{3pt}{\footnotesize\raggedright (b) Prior methods in run set 5 (4 references plus an \sys{} anchor, gradient checkpointing off); the last two columns are paired differences to the anchor. Emb.: embedding shard; mid.: middle-layer shard; lag: short-term lag; gap: validation gap.\par}
\end{table}

\Cref{fig:bitcurve} plots the 0.046-bit point as \msci{5.40}{4.95}{5.84} steps rather than run set 2's own 5.07 in \cref{tab:flat}, because it is bridged from run set 1's \sys{} anchor (2.35) plus run set 2's paired difference between \sys{} (scales only) and \sys{} (\msci{+3.05}{2.73}{3.36}). All-row momentum and the 8-bit copy are plotted at run set 3's own values (2.05 and 0.29), as planned before the runs; the main text quotes their paired differences to run set 3's own \sys{} runs (2.16 steps), so the 8-bit copy lags \msci{1.87}{1.65}{2.09} steps less than \sys{} there, against 1.93 for the 4-bit copy in run set 1.

\begin{table}[H]
\centering
\caption{Paired differences along the bit axis (early pre-training at step 200, flat-buffer sharding, $n=6$, steps, [95\% $t$]). The segment from 0 to 0.046 bits has no paired comparison.}
\label{tab:segments}
\scriptsize
\setlength{\tabcolsep}{2.5pt}
\begin{tabular}{@{}lcccc@{}}
\toprule
segment (difference) & emb.\ lag & emb.\ gap & mid.\ lag & set \\
\midrule
0$\to$0.46 (\sys{} $-$ survivors only) & \msci{-4.01}{-4.88}{-3.14} & \msci{+2.40}{-0.99}{+5.78} & \msci{+0.25}{-0.13}{+0.63} & 1 \\
0.046$\to$0.46 (\sys{} $-$ no momentum) & \msci{-3.05}{-3.36}{-2.73} & \msci{+0.25}{-2.50}{+2.99} & \msci{-0.42}{-1.51}{+0.68} & 2 \\
0.46$\to$4.17 (all rows $-$ \sys) & \msci{-0.11}{-0.46}{+0.25} & \msci{-1.47}{-6.42}{+3.47} & \msci{-0.18}{-0.42}{+0.06} & 3 \\
4.17$\to$16.4 (8-bit copy $-$ all rows) & \msci{-1.77}{-2.10}{-1.43} & \msci{-1.24}{-4.70}{+2.22} & \msci{+0.04}{-0.18}{+0.26} & 3 \\
0.46$\to$8.4 (4-bit copy $-$ \sys) & \msci{-1.93}{-2.18}{-1.67} & \msci{-2.10}{-4.01}{-0.20} & \msci{-0.30}{-0.47}{-0.13} & 1 \\
adding column scales and 1-D $v$ (difference) & \msci{+0.16}{-0.01}{+0.34} & \msci{+0.61}{-2.65}{+3.88} & \msci{-0.24}{-0.40}{-0.09} & 1 \\
\bottomrule
\end{tabular}
\end{table}

\begin{table}[H]
\centering
\caption{Fine-tuning, seed 1, flat-buffer sharding, early / middle / late fine-tuning (one run each), $10^{-3}$ nat. The last column gives the run set for the three snapshots.}
\label{tab:finetune-flat}
\scriptsize
\setlength{\tabcolsep}{2.5pt}
\begin{tabular}{@{}llccccl@{}}
\toprule
bits & recipe & mid.\ gap & mid.\ lag & emb.\ gap & emb.\ lag & set \\
\midrule
0 & survivors only & $+28.62/{+23.07}/{+0.30}$ & $+57.1/{+81.2}/{+43.2}$ & $+4.20/{+6.13}/{+2.68}$ & $+8.28/{+11.78}/{+4.56}$ & 7/6/7 \\
0.046 & \sys{} (scales only) & $-0.08/{+0.18}/{+0.31}$ & $-1.12/{-1.10}/{-0.57}$ & $+0.11/{+0.37}/{+0.12}$ & $-0.34/{-0.17}/{-0.12}$ & 7 \\
\textbf{0.46} & \textbf{\sys{}} & $\mathbf{-0.36/{-0.02}/{+0.79}}$ & $\mathbf{-1.01/{-0.92}/{-0.58}}$ & $\mathbf{-0.03/{+0.48}/{+0.25}}$ & $\mathbf{+0.06/{+0.08}/{-0.07}}$ & 7/6/7 \\
4.17 & with all-row momentum & $-0.13/{+0.01}/{+0.28}$ & $-0.07/{-0.08}/{-0.22}$ & $-0.02/{+0.11}/{+0.35}$ & $+0.19/{+0.20}/{+0.03}$ & 8 \\
8.4 & 4-bit copy & $-0.11/{+0.02}/{+0.46}$ & $-0.39/{-0.21}/{-0.26}$ & $-0.26/{+0.04}/{+0.23}$ & $-0.20/{-0.09}/{-0.15}$ & 7/6/7 \\
16.4 & 8-bit copy & $-0.03/{+0.07}/{+0.07}$ & $-0.15/{-0.16}/{-0.22}$ & $-0.04/{+0.15}/{-0.16}$ & $-0.10/{-0.14}/{-0.06}$ & 8 \\
0.441 & no column scales & $-0.81/{+1.54}/{+0.91}$ & $+3.31/{+4.36}/{+2.19}$ & $+0.94/{+0.86}/{+0.56}$ & $+0.95/{+0.79}/{+0.20}$ & 7$^\dagger$ \\
\bottomrule
\end{tabular}

\smallskip
\raggedright\footnotesize $^\dagger$Middle fine-tuning, embedding shard, is from run set 6.
\end{table}

\subsection{Per-matrix sharding and the three phases}
\label{app:measure-row}

\begin{figure}[H]
\centering
\includegraphics[width=\textwidth]{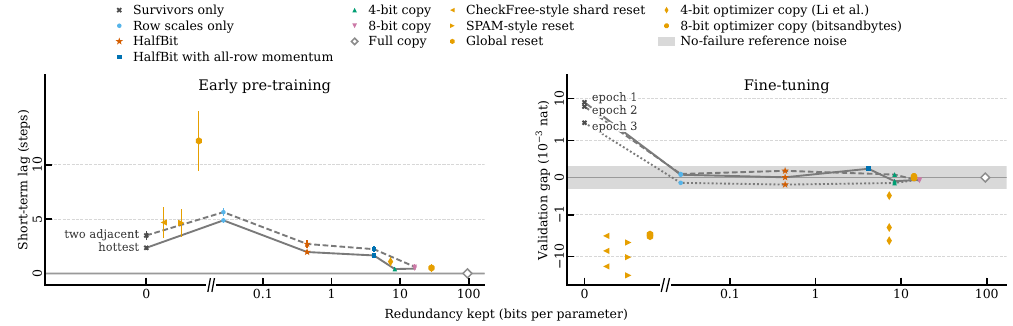}
\vspace{-16.6pt}
\caption{Per-matrix sharding. Left, short-term lag in early pre-training (step 200) after losing the hottest shard or the two hottest shards, mean and 95\% $t$ interval over runs. Right, fine-tuning validation gap by the epoch of the failure (seeds 1 to 3). Band: reference noise.}
\label{fig:rowcurve}
\end{figure}

\begin{table}[H]
\centering
\caption{Per-matrix sharding, early pre-training at step 200. (a) Losing the hottest shard, short-term lag / validation gap in steps, two batches with the same seeds on different GPUs (not pooled). (b) Losing the two hottest shards. (c) Expectation over a random failed GPU.}
\label{tab:row-early}
\vspace{-1.9pt}
\small
\setlength{\tabcolsep}{4pt}
\begin{tabular}{@{}lp{3.6cm}p{4.2cm}p{5.4cm}@{}}
\toprule
\multicolumn{4}{@{}l}{\textit{(a) Losing the hottest shard (lag / gap)}} \\
bits & recipe & A100 batch, seeds 13 to 24 ($n=12$, $\pm$ half-width) & H100 batch, seeds 13 to 24 ($n=12$, [95\% $t$]) \\
\midrule
0 & survivors only & -- & \msci{+2.34}{2.08}{2.60} / \msci{+0.02}{-2.05}{+2.10} \\
0.027 & row scales only & \mspm{+4.75}{0.34} / \mspm{+1.84}{2.06} & \msci{+4.85}{4.52}{5.19} / \msci{+3.65}{1.40}{5.91} \\
0.441 & \sys{} & \mspm{+1.80}{0.20} / \mspm{+2.53}{1.40} & -- \\
0.46 & \sys{} & -- & \msci{+2.11}{1.87}{2.34} / \msci{+1.92}{0.40}{3.44} \\
4.15 & \sys{} with all-row momentum & \mspm{+1.64}{0.19} / \mspm{+0.65}{1.53} & -- \\
16.4 & 8-bit copy & \mspm{+0.43}{0.19} / \mspm{-0.69}{1.31} & -- \\
\bottomrule
\end{tabular}

\smallskip
\raggedright
4-bit copy exists only in another batch of 8 runs (A100 batch seeds 17 to 24): \msci{+0.32}{0.11}{0.53} / \msci{+0.01}{-1.53}{+1.55}.

\textit{(b) Losing the two hottest shards} (A100 batch, seeds 13 to 24, $n=12$, one run set, $\pm$ 95\% $t$ half-width; short-term lag / validation gap): survivors only \mspm{+3.50}{0.44} / \mspm{-1.49}{2.06}; row scales only \mspm{+5.64}{0.36} / \mspm{+2.21}{1.73}; \sys{} \mspm{+2.71}{0.33} / \mspm{+1.30}{1.29}; \sys{} with all-row momentum \mspm{+2.23}{0.27} / \mspm{+2.21}{1.26}; 8-bit copy \mspm{+0.60}{0.23} / \mspm{-0.21}{1.39}.

\textit{(c) Expectation over a random failed GPU} (short-term lag, steps; three batches kept separate, survivors only and row scales only paired within each batch): H100 batch seeds 1 to 4, survivors only \msci{+3.55}{2.88}{4.23} $\to$ row scales only \msci{+1.59}{1.05}{2.12}; A100 batch seeds 5 to 8, \msci{+4.12}{3.62}{4.61} $\to$ \msci{+1.94}{1.40}{2.47}; A100 batch seeds 17 to 24, \msci{+3.71}{3.35}{4.08} $\to$ \msci{+1.69}{1.43}{1.95}. The 16 runs of the three batches pooled: $+3.77\to+1.72$.
\end{table}

\begin{table}[H]
\centering
\caption{Fine-tuning, per-matrix sharding, validation gap in $10^{-3}$ nat.}
\label{tab:row-finetune}
\scriptsize
\setlength{\tabcolsep}{3.5pt}
\begin{tabular}{@{}p{2.8cm}p{2.7cm}p{2.7cm}p{2.7cm}ccc@{}}
\toprule
cell & survivors only & 0.027 row scales only & 0.441 \sys{} & 4.15 & 4-bit copy & 8-bit copy \\
\midrule
Seed 1, all recipes, steps 2,320/2,720, random-GPU expectation$^a$ & $+0.62/{+0.18}$ (hot shard $+4.64/{+0.91}$) & $-0.72/{-0.15}$ & $-0.70/{-0.23}$ & -- & $-0.13/{+0.03}$ & $-0.03/{-0.06}$ \\ %
Seed 1, core set (steps 330, 885, 1,417, 1,926, 2,520, 2,920), random-GPU expectation & -- & $+0.17/{+0.13}/{+0.13}/$\newline${+0.11}/{+0.23}/{-0.15}$ & $+0.03/{+0.15}/{+0.14}/$\newline${+0.13}/{+0.01}/{-0.14}$ & -- & -- & -- \\ %
Seed 1, step 1,417, two hottest shards$^b$ & $+10.52$ & $+0.39$ & $+0.49$ & $+0.71$ & -- & $+0.01$ \\ %
Seed 2, all recipes, six snapshots (steps 145 to 2,739), random-GPU expectation$^c$ & $+0.14\ldots+2.70$ (hot shard up to $+10.3$) & $-0.16\ldots+0.30$ & $-0.11\ldots+0.20$ & -- & -- & $-0.10\ldots+0.11$ \\ %
Seed 1, losing the hottest of 8 shards, six snapshots & $+0.61\ldots+7.51$ & $-0.25\ldots+0.46$ & $-0.26\ldots+0.14$ & -- & $-0.26\ldots+0.32$ & -- \\ %
\bottomrule
\end{tabular}

\smallskip
\raggedright\footnotesize
$^a$Survivors only and \sys{} come from two run sets, each with 4 references; reference noise at step 2,320 $[-0.16, +0.17]$.
$^b$Reference noise $[-0.10, +0.22]$.
$^c$First reading.
\end{table}

(3) \emph{Fine-tuning: 0.027 bits already removes the damage.} On the six snapshots of the seed-1 core set, the random-GPU expectation of row scales alone is $-0.15$ to $+0.23$\msknat{}, adding hot-row momentum (\sys{}) gives $-0.14$ to $+0.15$, and the difference between the two is $-0.22$ to $+0.02$; survivors only at steps 2,320/2,720 gives $+0.62/{+0.18}$, hot shard $+4.64/{+0.91}$. With the two hottest shards lost together, survivors only is $+10.52$ and \sys{} $+0.49$ (a 95\% reduction; 8-bit copy $+0.01$). The seed-2 first reading shows the same pattern. Seed 3 has only two snapshots and is not in the table. \sys{} itself, rerun under per-matrix sharding on eight seed-1 snapshots with each of the 4 shards lost once, gives a random-GPU expectation of $+0.16$/$+0.27$/$+0.14$/$+0.07$ at steps 330/885/1,417/1,926 and $-0.71$/$-0.02$/$+0.02$/$+0.10$ at steps 2,320/2,520/2,720/2,920\msknat{}, against a reference noise of about $\pm0.18$ for the first four snapshots and $\pm0.26$ for the last four. The low reading at step 2,320 is shared by the row-scale family at that snapshot (\sys{} $-0.70$, row scales alone $-0.72$), while the 4-bit and 8-bit copies read $-0.13$ and $-0.03$ and survivors only $+0.62$.

\subsection{Prior methods: remaining settings}
\label{app:measure-prior}

\begin{table}[H]
\centering
\caption{Prior methods, \finetune{} seed 1, flat-buffer sharding (one set of runs; steps 330/1,417/2,520, one run each; 4 paired references plus a \sys{} anchor; gradient checkpointing off); $\valgap$, $10^{-3}$ nat.}
\label{tab:prior-finetune}
\vspace{-0.3pt}
\small
\begin{tabular}{@{}llcc@{}}
\toprule
method & bits & drop the embedding shard & drop a middle-layer shard \\
\midrule
\sys{} (anchor) & 0.46 & $+0.19/{+0.26}/{-0.45}$ & $-0.23/{+0.52}/{+0.06}$ \\
CheckFree-style shard reset ($\times1.0$, warm-up 500) & 0 & $-3.71/{-1.81}/{-0.51}$ & $-18.7/{-5.07}/{-0.99}$ \\
SPAM-style reset (500-step warm-up, all elements) & 0 & $-33.2/{-8.07}/{+0.48}$ & $-34.1/{-8.11}/{-0.61}$ \\
global reset (warm-up 150) & 0 & $-3.89/{-2.02}/{-0.27}$ & $-3.78/{-2.18}/{-0.40}$ \\
4-bit optimizer copy (Li et al.) & 8.30 & $-3.63/{-1.33}/{-0.34}$ & $-2.52/{-0.94}/{-0.09}$ \\
8-bit optimizer copy (bitsandbytes) & 16.26 & $-0.15/{+0.03}/{+0.38}$ & $-0.14/{+0.09}/{-0.04}$ \\
\bottomrule
\end{tabular}
\end{table}

\subsection{Controls for evaluation}
\label{app:measure-eval}

\begin{table}[H]
\centering
\caption{Warm-up-only control (\finetune{} seed 1, per-matrix sharding, drop the hottest shard, 4 paired references, one run per snapshot; $10^{-3}$ nat).}
\label{tab:warmonly}
\small
\begin{tabular}{@{}p{6.2cm}cc@{}}
\toprule
recipe & gap: early/middle/late & lag: early/middle/late \\
\midrule
Zero-and-restart (SPAM-style reset, 500-step warm-up, all elements) & $-34.9/{-8.9}/{+1.12}$ & $-7.0/{-7.7}/{-2.4}$ \\
Same warm-up only ($m$, $v$ exact) & $-33.6/{-8.4}/{+1.65}$ & $-3.5/{-4.3}/{-1.6}$ \\
\sys{} & $+0.13/{-0.08}/{+0.18}$ & $-0.70/{-0.67}/{-0.35}$ \\
Reference noise & $\pm0.10/{\pm0.15}/{\pm0.37}$ & -- \\
\bottomrule
\end{tabular}
\end{table}

\subsection{Scale: Qwen3-0.6B, 1.7B and 4B under the same evaluation protocol}
\label{app:measure-scale}

\Cref{tab:scale} runs the three sizes under the same evaluation protocol: the same failure plan, no-failure references and perturbation seeds, flat-buffer sharding over 4 GPUs, the same lost shards (early pre-training at step 200, seeds 13 to 18, losing the embedding shard; \finetune{} seed 1 losing a middle-layer shard), global batch, validation and continuation settings and learning-rate schedule shape. The peak learning rate is set per model ($3\times10^{-4}$ at 0.6B, $2\times10^{-4}$ at 1.7B and $1.6\times10^{-4}$ at 4B in early pre-training), and execution details differ (micro-batch 8, 4 and 2, gradient checkpointing on, off and on, and the simulator keeps the emulated backups in GPU, host and host memory). The pattern holds from 0.6B to 4B: \sys{} lags 2.33, 2.75 and 3.03 steps, hot-row momentum (\sys{} (scales only) $-$ \sys) removes 2.89, 3.16 and 2.95 steps, and 8-bit copy is at 0.45, 0.38 and 0.16 steps. In fine-tuning with whole matrices lost, survivors only lags $+81.8$, $+58.3$ and $+74.8\times10^{-3}$\,nat at step 1,417, and row and column scales alone return training to the no-failure reference at all three sizes; at 1.7B step 2,520, survivors only ends below the no-failure reference after 200 steps ($\valgap$ $-6.9$). At 1.7B and 4B, the embedding shard swallows the whole embedding and the first layers (at 1.7B the 19 matrices of layers 0 to 2) with no surviving rows, so their survivors-only arms can only set $v\leftarrow0$ and are not comparable with 0.6B's.

\begin{table}[H]
\centering
\caption{Three sizes under one protocol, flat-buffer sharding, 4 paired references.}
\label{tab:scale}
\scriptsize
\setlength{\tabcolsep}{2.5pt}
\begin{tabular}{@{}p{2.6cm}ccccc@{}}
\toprule
\multicolumn{6}{@{}l}{\textit{(a) Early pre-training, losing the embedding shard}} \\
recipe & 0.6B lag & 1.7B lag & 1.7B gap & 4B lag & 4B gap \\
\midrule
survivors only & \msci{+6.03}{5.49}{6.57} & \msci{+10.41}{8.97}{11.85} & \msci{+5.76}{5.12}{6.41} & \msci{+11.46}{10.05}{12.86} & \msci{+6.23}{4.14}{8.31} \\
\sys{} (scales only) & \msci{+5.22}{4.85}{5.58} & \msci{+5.91}{5.15}{6.67} & \msci{+3.17}{0.41}{5.94} & \msci{+5.97}{5.25}{6.70} & \msci{+6.56}{3.92}{9.20} \\
\sys{} & \msci{+2.33}{2.18}{2.48} & \msci{+2.75}{2.04}{3.47} & \msci{+2.78}{1.64}{3.93} & \msci{+3.03}{2.28}{3.78} & \msci{+4.87}{1.71}{8.03} \\
8-bit copy & \msci{+0.45}{0.29}{0.61} & \msci{+0.38}{-0.01}{+0.78} & \msci{-0.84}{-2.49}{+0.82} & \msci{+0.16}{-0.38}{+0.70} & \msci{+0.38}{-2.77}{+3.54} \\
paired: no momentum $-$ \sys{} & \msci{+2.89}{2.58}{3.19} & \msci{+3.16}{2.75}{3.56} & \msci{+0.39}{-3.14}{+3.92} & \msci{+2.95}{2.13}{3.76} & \msci{+1.68}{-1.10}{+4.46} \\
paired: \sys{} $-$ 8-bit copy & -- & \msci{+2.37}{2.01}{2.73} & \msci{+3.62}{2.57}{4.67} & \msci{+2.87}{2.46}{3.27} & \msci{+4.49}{1.50}{7.49} \\
\midrule
\multicolumn{6}{@{}l}{\textit{(b) Fine-tuning, losing the middle-layer shard, short-term lag unless noted}} \\
recipe & 0.6B early/mid./late & 1.7B mid./late & 1.7B gap mid./late & 4B early/mid./late & 4B gap early/mid./late \\
\midrule
survivors only & $+57.4/{+81.8}/{+43.5}$ & $+58.25/{+28.81}$ & $+17.43/{-6.91}$ & $+56.64/{+74.76}/{+31.09}$ & $+32.81/{+25.02}/{-0.85}$ \\
\sys{} (scales only) & $-1.08/{-1.15}/{-0.53}$ & $-0.92/{-0.46}$ & $-0.10/{-0.13}$ & $-1.22/{-1.18}/{-0.38}$ & $-0.31/{+1.00}/{-0.44}$ \\
\sys{} & $-1.09/{-1.05}/{-0.49}$ & $-0.78/{-0.43}$ & $-0.32/{+0.07}$ & $-1.22/{-1.21}/{-0.36}$ & $+0.84/{+0.07}/{-0.54}$ \\
8-bit copy & $-0.28/{-0.12}/{-0.25}$ & $-0.10/{-0.17}$ & $+0.04/{+0.19}$ & $-0.06/{-0.22}/{-0.10}$ & $+0.32/{+1.33}/{+0.30}$ \\
\bottomrule
\end{tabular}
\par\vspace{3pt}{\footnotesize\raggedright (a) early pre-training at step 200, drop the embedding shard, seeds 13 to 18, $n=6$, steps, [95\% $t$]; bits are 0 / 0.046 / 0.46 / 16.4 at 0.6B, 0 / 0.025 / 0.439 / 16.4 at 1.7B and 0 / 0.0192 / 0.4321 / 16.4 at 4B. (b) \finetune{} seed 1, drop a middle-layer shard, one run per snapshot, $10^{-3}$ nat.\par}
\end{table}

In (b), the 0.6B storing-nothing $\valgap$ is $+29.5/{+23.7}/{-0.02}$; at 1.7B, a middle-layer shard is layers 10 to 19 (60 whole matrices) and step 330 was not run; at 4B, it is layers 16 to 26 (69 whole matrices). The reference noise in validation gap is at most about $\pm0.37$/$\pm0.24$ at 1.7B and $\pm0.26$/$\pm2.90$/$\pm0.64$ at 4B.

%% file: sections/appendix_mechanism.tex
\providecommand{\shareA}{\operatorname{share}_A}
\providecommand{\ncol}{n_{\mathrm{col}}}

\section{Mechanism details and proofs}\label{app:mechanism}

This appendix expands \cref{sec:mechanism} with every table, setting and caveat behind the condensed main text, followed by the proofs.

\subsection{The direction of the $v$ error}\label{app:mech-dir}

\begin{table}[H]
\centering
\caption{Error of the $v$ estimate on the lost elements. \Ptearly{} seed 13, step-200 checkpoint (the state at which the step 200 recovery runs are taken); per-matrix sharding, 4 shards, lose the hottest shard.}
\label{tab:app-mech-sign}
\small
\begin{tabular}{@{}p{0.27\textwidth}p{0.09\textwidth}p{0.12\textwidth}p{0.1\textwidth}p{0.14\textwidth}p{0.14\textwidth}@{}}
\toprule
Estimate & Underest.\ fraction & $r$ median / 10\% q. & Step ampl.\ (all 2-D) & Embed.: hottest $\to$ coldest & gate/up: hottest $\to$ coldest \\
\midrule
Column mean (survivors only) & 0.354 & $+0.14$ / $-0.61$ & 0.091 & \textbf{1.041} $\to$ 0 & 0.279 $\to$ 0 \\
Row scale $\times$ surviving-row column shape (row scale only, per-matrix variants) & 0.464 & $+0.01$ / $-0.21$ & 0.032 & 0.040 $\to$ 0.031 & 0.029 $\to$ 0.041 \\
Same, $v\times2$ (conservative variant, not part of the method) & 0.046 & $+0.32$ / $+0.09$ & 0.0026 & 0.006 $\to$ 0.0005 & 0.002 $\to$ 0.004 \\
\bottomrule
\end{tabular}
\par\vspace{3pt}{\footnotesize\raggedright Per element $r=\log_{10}(\hat v/v)$; step amplification is the mean over elements of $\max(0,-r)/2$, i.e.\ the $\log_{10}$ of the amplification factor; deciles are ranked by the true row-mean $v$, decile 0 hottest. The \finetune{} step-3213 and the small-learning-rate diagnostic step-1000 checkpoints show the same direction.\par}
\end{table}

\paragraph{The consequence depends on the stage.}
In the first rows of \cref{tab:app-mech-vonly}, survivors only and row scale only both zero $m$; they differ only in how the lost rows' $v$ is estimated.

\begin{table}[H]
\centering
\caption{Lag when only the $v$ estimate changes. Values in parentheses for Qwen3.5 / OLMo are the hot shard alone.}
\label{tab:app-mech-vonly}
\small
\begin{tabular}{@{}p{0.26\textwidth}p{0.23\textwidth}p{0.17\textwidth}p{0.25\textwidth}@{}}
\toprule
Stage / cell & survivors only (column mean) & Row scale only & Recipe $\cdot$ sharding $\cdot$ readout $\cdot$ $n$ \\
\midrule
\Finetune{} seed 1, lose hot shard (1/8) & $+0.61$ / $+6.72$ / $+7.51$ / $+5.37$ / $+4.76$ / $+0.86$ & $-0.25$ \ldots\ $+0.46$ & per-matrix variants\ $\cdot$ per-matrix (8 shards) $\cdot$ $\valgap$ $10^{-3}$\,nat $\cdot$ 6 snapshots (step 53 / 607 / 1163 / 1672 / 2320 / 2720) \\
\Finetune{} seed 1, lose cold shard (1/8) & most recipes within $\pm0.7$ & same & same (reference noise 0.07 to 0.39) \\
Qwen3.5-0.8B fine-tuning steps 601/1,802, random-GPU expectation (hot shard) & $+4.47$ ($+17.36$) / $+3.86$ ($+13.84$) & $+0.14$ ($-0.07$) / $+0.20$ ($+0.32$) & per-matrix variants\ $\cdot$ per-matrix $\cdot$ $\valgap$ $10^{-3}$\,nat $\cdot$ 1 snapshot each \\
OLMo~2 1B fine-tuning steps 575/1,726, random-GPU expectation (hot shard) & $+1.69$ ($+6.85$) / $+1.67$ ($+5.85$) & $-0.02$ ($+0.03$) / $+0.10$ ($+0.28$) & per-matrix variants\ $\cdot$ per-matrix $\cdot$ $\valgap$ $10^{-3}$\,nat $\cdot$ 1 snapshot each \\
Early pre-training at step 200, lose coldest shard & \textbf{$+6.0\pm0.4$} / $+7.9\pm1.1$ & \textbf{$+0.7\pm0.2$} / $+0.3\pm0.8$ & per-matrix variants\ $\cdot$ per-matrix $\cdot$ $\stlag$ / $\valgap$ steps $\cdot$ $n{=}16$ \\
Early pre-training at step 200, one random GPU lost (random-GPU expectation) & $+3.8\pm0.2$ / $+2.9\pm0.8$ & $+1.7\pm0.2$ / $+1.1\pm0.7$ & same $\cdot$ $n{=}16$ \\
Early pre-training at step 200, lose hottest shard & $+2.09\pm0.22$ & $+4.62\pm0.27$ (paired difference $-2.53\pm0.29$) & same $\cdot$ $\stlag$ steps $\cdot$ $n{=}16$ (same group) \\
State intervention: Early pre-training at step 200, only $v\leftarrow$ column mean, $m$ and master exact & the hottest shard: \textbf{$-4.5$} (4 runs); the coldest shard: \textbf{$+5.1$} (12 runs) & --- & state intervention $\cdot$ row $\cdot$ $\stlag$ steps \\
\bottomrule
\end{tabular}
\end{table}

In both stages the error is \emph{row-level}: a whole row is biased in one direction (hot rows low; cold rows high by several orders of magnitude).
One number per row, the row total $R_i=\sum_jv_{ij}$ (fp32, 0.0266\bitpp), removes this layer of error entirely; what remains is the within-row shape error.

\subsection{Column scales}\label{app:mech-col}

\paragraph{Approximation and evidence.}
Recovery writes $\hat v_{ij}=R_i\,C_j/\sum_{j'}C_{j'}$, which keeps every row total $\sum_j\hat v_{ij}=R_i$ by construction.
Two pieces of evidence support $v\approx$ row factor $\times$ column factor.
First, with the row scale and the surviving rows' column shape, the 10\% quantile of the per-element error tightens from $-0.61$ to $-0.21$ orders of magnitude
(90\% of elements have step amplification at most $1.28\times$).
Second, under per-matrix sharding, the column shape taken from surviving rows and a separately stored whole-matrix column scale cannot be told apart in continued training (first column of \cref{tab:app-mech-col}).
The rank-one form leaves a within-row residual worth about 1.2 steps in early pre-training.

\begin{table}[H]
\centering
\caption{The role of column scales. Columns are cells, rows are recovery rules. (a) early pre-training at step 200, per-matrix, lose the hottest shard; $\stlag$ steps; 6 paired runs.}
\label{tab:app-mech-col}
\small
\begin{tabular}{@{}p{0.17\textwidth}p{0.18\textwidth}p{0.28\textwidth}p{0.11\textwidth}p{0.14\textwidth}@{}}
\toprule
Rule & (a) row the hottest shard & (b) \finetune{} flat a middle-layer shard & (c) flat a middle-layer shard & (d) flat the hottest shard \\
\midrule
survivors only & --- & $+28.6$ / $+23.1$ / $+0.3$ ($\stlag$ $+57$ / $+81$ / $+43$) & $+0.11\pm0.20$\,SE & $+6.36\pm0.41$\,SE \\
\sys{} without column scales & reference & $-0.8$ / $+1.5$ / $+0.9$ ($\stlag$ $+3.3$ / $+4.4$ / $+2.2$) & $+0.60\pm0.12$\,SE & $+2.18\pm0.13$\,SE \\
+ column scale only & --- & \textbf{$-0.3$ / $+0.3$ / $+0.2$} ($\stlag$ $-1.0$ / $-0.9$ / $-0.5$) & --- & --- \\
+ 1-D $v$ only & --- & $-0.6$ / $+1.6$ / $+1.1$ ($\stlag$ $+3.5$ / $+4.4$ / $+2.2$, same as without) & --- & --- \\
\sys{} & \sys{} $-$ without column scales $=$ \textbf{$+0.00\pm0.07$\,SE} (95\% t $[-0.19,+0.19]$) & $-0.4$ / $+0.1$ / $+0.8$ ($\stlag$ $-1.0$ / $-1.0$ / $-0.6$) & $+0.36\pm0.12$\,SE & $+2.35\pm0.11$\,SE \\
\sys{} (scales only) (0.046\bitpp) & --- & $-0.1$ / $+0.2$ / $+0.3$ ($\stlag$ $-1.1$ / $-1.1$ / $-0.6$) & $+0.70$ (one set of runs) & $+5.07\pm0.14$\,SE (one set of runs, paired \sys{} $+2.03$) \\
\bottomrule
\end{tabular}
\par\vspace{3pt}{\footnotesize\raggedright (b) \finetune{} seed 1, flat-buffer, lose the middle layers (layers 9 to 18: 66 matrices and 38 1-D tensors lost entirely), steps 330/1,417 / step 2,520; $\valgap$ ($\stlag$) in $10^{-3}$\,nat; 1 run per snapshot; no-failure reference leave-one-out $\pm0.2$ to $0.4$. (c) early pre-training at step 200, flat-buffer, lose a middle-layer shard; $\stlag$ steps; $n{=}6$. (d) early pre-training at step 200, flat-buffer, lose the embedding shard (only the last 6,416 vocabulary rows remain to give the column shape); $\stlag$ steps; $n{=}6$. \sys{} without column scales takes the column shape from surviving rows and falls back to uniform when a whole matrix is lost; full \sys{} uses its stored column scales for matrices lost whole.\par}
\end{table}

\textbf{In early pre-training, losing whole matrices hardly hurts}: survivors only costs only $+0.11$ steps and every method is within 0.7 steps. The same piece of state behaves oppositely in the two stages.
One explanation consistent with $\beta_2$ (not separated from data, schedule or state distribution):
when $m$ and $v$ of a whole matrix restart from 0, Adam's first-step $|m/\sqrt v|$ is of order $(1-\beta_1)/\sqrt{1-\beta_2}$, about 2.75 for \finetune{} ($\beta_2=0.999$, with bias correction) and about 0.45 for \ptearly{} ($\beta_2=0.95$);
afterwards it has the strict upper bound $(1-\beta_1)/\sqrt{(1-\beta_2)(1-\beta_1^2/\beta_2)}$, which is 7.27 at $\beta_2=0.999$ and 1.17 at $0.95$ (\cref{prop:app-mech-bound}).
When noise dominates, the RMS of this ratio is about 0.23.
So the same ``reset $v$'' means several-fold steps that take hundreds of steps to fade in fine-tuning, but only about twofold steps that fade within tens of steps in early pre-training.

\subsection{Hot-row momentum}\label{app:mech-ladder}

The exception where row scale only lags 4.75 steps when the hottest shard is lost in early \ptearly, is decomposed by a momentum ladder (\cref{tab:app-mech-ladder}):
$v$ is always recovered from the row scale, and only the amount of stored momentum changes.

\begin{table}[H]
\centering
\caption{Momentum ladder (early pre-training at step 200, per-matrix, per-matrix variants). Readouts $\stlag$ / $\valgap$ in steps, $n{=}12$ (seeds 13 to 24); the two-shard loss uses.
The single-shard survivors-only cell comes from a separate run set on the same seeds; all other cells come from one batch.}
\label{tab:app-mech-ladder}
\vspace{-0.6pt}
\small
\begin{tabular}{@{}p{0.27\textwidth}cp{0.25\textwidth}cc@{}}
\toprule
Recipe & bit/param & hottest shard: lag & hottest: gap & two hottest: lag \\
\midrule
survivors only (column mean, $m\leftarrow0$) & 0 & $+2.34\pm0.26$ (same seeds, separate run set, paired with row scale only $+4.85$, difference $-2.51$) & $+0.02\pm2.07$ & $+3.50\pm0.44$ \\
Row scale only ($m\leftarrow0$) & 0.027 & \textbf{$+4.75\pm0.34$} & $+1.84\pm2.06$ & $+5.64\pm0.36$ \\
+ top-10\% hot-row 4-bit momentum (\sys) & 0.441 & \textbf{$+1.80\pm0.20$} & $+2.53\pm1.40$ & $+2.71\pm0.33$ \\
+ all-row 4-bit momentum & 4.15 & $+1.64\pm0.19$ & $+0.65\pm1.53$ & $+2.23\pm0.27$ \\
+ true momentum (mechanism control) & --- & $+1.59\pm0.19$ & $+0.86\pm1.88$ & --- \\
8-bit copy ($m$, $v$ at 8 bit each) & 16.4 & $+0.43\pm0.19$ & $-0.69\pm1.31$ & $+0.60\pm0.23$ \\
\bottomrule
\end{tabular}
\end{table}

\textbf{The same holds across settings, models and geometry} (\cref{tab:app-mech-ladder-gen}).

\begin{table}[H]
\centering
\caption{The momentum effect across settings, models and geometry ($\stlag$ steps).}
\label{tab:app-mech-ladder-gen}
\small
\begin{tabular}{@{}p{0.17\textwidth}p{0.16\textwidth}p{0.21\textwidth}p{0.16\textwidth}p{0.16\textwidth}@{}}
\toprule
Cell & Scales, no momentum & + hot-row 4-bit momentum & + all rows / true momentum & Recipe $\cdot$ sharding $\cdot$ $n$ \\
\midrule
\Ptlarge{} step 300, lose the hottest shard & $+4.3$ & $+2.0$ & true $+1.0$ (recovers about 70\%) & per-matrix variants\ $\cdot$ per-matrix $\cdot$ 1 run (2 no-failure references) \\
OLMo~2 1B early pre-training, lose the hottest shard & $+5.2$ & $+2.2$ & all rows $+2.0$ & per-matrix variants\ $\cdot$ per-matrix $\cdot$ 4 runs (row-scale-only and momentum runs in different run sets) \\
Early pre-training at step 200, flat-buffer, lose embedding shard & $+5.07\pm0.14$\,SE (0.046\bitpp) & $+2.03\pm0.10$\,SE (\sys; paired difference \mbox{$+3.05\pm0.12$\,SE}) & all rows $+2.05$ (one set of runs, paired \sys{} $+2.16$) & \sys{} variants\ $\cdot$ flat-buffer $\cdot$ $n{=}6$ \\
\bottomrule
\end{tabular}
\end{table}

\begin{table}[H]
\caption{Short-term lag (steps) after losing the hottest or the coldest shard in early pre-training (step 200, per-matrix sharding), by how $v$ is rebuilt, how $m$ is treated and where the lost master weights come from. Mean, 95\% $t$ interval and number of runs $n$.}
\label{tab:app-mech-factorial}
\vspace{0.0pt}
\centering
\footnotesize
\setlength{\tabcolsep}{3.5pt}
\input{figures/factorial.tex}
\end{table}

\subsection{Per-row model}\label{app:mech-model}

The per-row model ties the three results above together and answers why 0.46\bitpp{} suffices.
Its approximations and the places where it disagrees with the data are written out here and in \cref{app:mech-fail}; we use it to explain and predict, and we do not claim it as a theorem.

\paragraph{The model.}
\begin{proposition}[Step multiplier]\label{prop:mech-psi}
If for a few tens of steps after recovery (i) lost coordinates receive the fault-free gradients and (ii) the fault-free $m,v$ stay nearly constant,
the $n$-th update is the fault-free one times $\psi(n)=[1-(1-\mu)\beta_1^{\,n}][1+(\rho-1)\beta_2^{\,n}]^{-1/2}$, $\rho=\hat v/v$, $\mu=\hat m/m$.
\end{proposition}
To second order, with $a_i=\eta\,\mathbb E[\nabla_iL\cdot u_i]$ (is row $i$ still learning directionally?), $b_i=\frac12\eta^2\,\mathbb E[u_i^\top H_iu_i]$, $u=m/\sqrt v$, and no cross-row terms,
\begin{equation}
  \Delta L=\textstyle\sum_ia_i\big[T_1(\psi_i)-\kappa_iT_2(\psi_i)\big],\quad\kappa_i=b_i/a_i,\label{eq:mech-dl}
\end{equation}
with $T_1=\sum_n(1-\psi_i(n))$ and $T_2=\sum_n(1-\psi_i(n)^2)$.
\begin{proposition}[Zeroed momentum]\label{prop:mech-mom}
With $\mu=0$, $\rho=1$ and a frozen learning rate, $T_1=9$, $T_2\approx13.7$, so $D_i\approx9a_i(1-1.53\kappa_i)$, positive iff $\kappa_i<\frac{1+\beta_1}{2+\beta_1}=0.655$ (for $a_i>0$).
\end{proposition}
Four whole-shard interventions fit $\alpha=\sum a/\text{slope}=0.654$, $\kappa=0.334$ (early pre-training at step 200, the embedding shard; $\chi^2=2.6$, 2 d.o.f.; frozen learning rate).
The model explains and predicts; it is not a theorem.

\paragraph{Two numbers per row.}
In \cref{prop:mech-psi}, zeroed $m$ is $\mu=0$, correct $m$ is $\mu=1$, and correct $v$ is $\rho=1$; the approximation enters only through assumptions (i) and (ii).
Row $i$ changes the expected readout loss per update by $-\psi a_i+\psi^2b_i$, with $a_i=\eta\,\mathbb E[\nabla_iL\cdot u_i]$ the per-step decrease along the row's own update direction
(first order: ``is this row still learning directionally'') and $b_i=\frac12\eta^2\,\mathbb E[u_i^\top H_iu_i]$ the noise and curvature cost (second order), $u=m/\sqrt v$.
Cross-row terms are ignored; the excess is summed over rows and accumulated over steps, giving \cref{eq:mech-dl}.
$\valgap$ is this sum; $\stlag$ is the median of the first 100 points of the same cumulated per-step sequence, computed numerically. Dividing by the fault-free per-step decrease gives the lag in steps.
$\kappa$ decides whether the step is above or below optimal: the multiplier that maximizes the row's net decrease is $1/(2\kappa)$.

\paragraph{Calibration.}
Four whole-shard interventions on early pre-training at step 200, the hottest shard (zeroed $m$ only; $v\times4$, $v\times16$, $v\div4$ with $m$ exact; 4 runs per intervention) fit two parameters:
$\alpha=\sum a/\text{slope}=0.654$, $\kappa=0.334$, $\chi^2=2.6$ (2 d.o.f.), leave-one-out prediction error at most 0.5 steps; on the coldest shard, $\alpha=0.102$, $\kappa=0.339$.
The fit takes $a,b$ at the fault and treats them as constant over the continued-training window, a \emph{frozen-learning-rate approximation}.
Early pre-training at step 200 lies in the 500-step linear warmup (the learning rate at step 200 is 40\% of peak and doubles by step 400);
inserting the per-step learning rate of the training schedule into the sums ($a\propto\eta$, $b\propto\eta^2$) and refitting the same four readings gives $\alpha=0.631$, $\kappa=0.318$.
With the the hottest shard parameters, the model gives a ratio of 2.28 between the increments of $v\times4$ and $v\times2$ on top of row scale only; the measured ratio is 2.28 (the absolute size is overestimated by about 27\%).

\emph{What the remainder is worth.}
On the 12-run per-matrix ladder under per-matrix sharding (a diagnostic contrast, not an isolated causal quantity), early pre-training at step 200, lose the hottest shard:
``row scale + true momentum'' lags 1.16 steps more than 8-bit copy; with two shards lost, row scale with all-row 4-bit momentum lags 1.63 steps more than 8-bit copy.
The corresponding \sys{} contrast under flat-buffer sharding is ``\sys{} + all-row 4-bit momentum'' lagging 1.77 steps more than 8-bit copy (one set of runs, $n{=}6$).
A 2$\times$2 intervention on the same flat-buffer cell (seeds 13 to 18, bf16 master weights in every arm; paired short-term lag, mean [95\% $t$]) separates the two causes. Replacing the factored $v$ with the exact $v$ removes \msci{1.62}{1.39}{1.84} steps with hot-row momentum and \msci{1.68}{1.39}{1.97} with all-row momentum, whereas extending momentum from the hottest 10\% to all rows removes \msci{0.10}{-0.14}{0.33} with the factored $v$ and \msci{0.16}{0.00}{0.31} with the exact $v$ (interaction \msci{-0.06}{-0.27}{0.14}). The arm means are 2.16 (\sys), 2.06 (all-row momentum), 0.54 (exact $v$, hot rows), 0.38 (exact $v$, all rows) and 0.29 (8-bit copy). Of the \msci{1.77}{1.44}{2.10}-step gap between all-row momentum and the 8-bit copy, the factored $v$ explains 95\%, and \msci{0.09}{-0.03}{0.21} remains once $v$ is exact; the validation gap does not separate these arms.
The tested full-moment copies, which store $v$ per element, shrink it further (4-bit copy, 8.4\bitpp; flat, lose the embedding shard: $+0.42$ steps).

\begin{table}[H]
\centering
\caption{Share of the the embedding shard embedding momentum energy $A$ held by rows selected by $R$.}
\label{tab:app-mech-share}
\small
\begin{tabular}{@{}p{0.22\textwidth}cccccc@{}}
\toprule
Rows selected by $R$ & top 1\% & top 3\% & top 10\% & top 30\% & random 10\% & coldest 10\% \\
\midrule
Early pre-training at step 200 & 0.399 & 0.623 & \textbf{0.864} & 0.982 & 0.105 & 0.0012 \\
\Ptlarge{} steps 300 to 4,600 (used by the frozen prediction) & 0.20 to 0.30 & 0.42 to 0.54 & 0.76 to 0.84 & 0.97 to 0.98 & 0.099 to 0.102 & $<0.0004$ \\
\bottomrule
\end{tabular}
\end{table}

\subsection{The bit account: why 0.46\bitpp{} suffices}\label{app:mech-bits}

\begin{table}[H]
\centering
\caption{Bit account of \sys{} (Qwen3-0.6B, 4 shards, per-matrix sharding).}
\label{tab:app-mech-bits}
\small
\begin{tabular}{@{}p{0.36\textwidth}rp{0.45\textwidth}@{}}
\toprule
Item & bit/param & Handles \\
\midrule
Row scale $R$ (one fp32 per row) & 0.0266 & row-level $v$ error (hot rows low, cold rows high) \\
Column scale $C$ (one fp32 per column) & 0.0154 & column shape of whole lost matrices under flat-buffer sharding \\
$v$ of 1-D parameters & 0.0035 & along the way \\
4-bit momentum of top-10\% rows and 1-D parameters & 0.4144 & momentum damage in early pre-training \\
\midrule
\textbf{Total} & \textbf{0.4600} & \\
\bottomrule
\end{tabular}
\end{table}

90\% of the 0.46\bitpp{} is hot-row momentum: $0.1\times4.125\approx0.41$, independent of model width; the two factors of $v$ take only 0.046 and shrink as 1/width as matrices widen.

\subsection{Where the model fails}\label{app:mech-fail}

\begin{enumerate}
\item \textbf{Magnitude is wrong when $v$ is underestimated many-fold.} For the \finetune{} column mean the quadratic term gives $+440$ to $+860\times10^{-3}$\,nat against $+3$ to $+15$ measured, an overestimate by 1 to 2 orders of magnitude;
where the damage concentrates (the embedding shard, embedding, top 10\% rows) is right. The quadratic expansion fails for $\psi\gg1$ and needs a saturation term.
\item \textbf{Time course.} The model is early in the first 10 steps and low over steps 21 to 70 (by up to 1.7 steps); after step 70 the measurement falls back by 20 to 25\% while the model does not, as it has no term for lagging rows catching up by themselves.
Zeroing $m$ alone costs $+2.44$ [0.29, 4.59] steps on $\valgap$ against $+3.14$ [2.54, 3.75] on $\stlag$ (the four runs of \cref{tab:app-mech-factorial}), so how much of the momentum damage persists after step 100 is not resolved.
\item \textbf{Hot-row recovery share.} \ptlarge{} step 300 predicts 84\% from its own checkpoint and measures about 70\%; \Ptearly{} gives 86.4\% from its own step-200 checkpoint and measures 92 to 93\%, 6 to 7 points apart.
The errors go both ways (\ptlarge{} over, \ptearly{} under); the model is within $\pm15$ points.
\item \textbf{$(a,\kappa)$ for fine-tuning is not determined independently.} On \finetune, the ratio of the increments of row scale $\times2$ and $\times4$ is incompatible with $a$ and $b$ both positive; the fine-tuning part of \cref{app:mech-flip} is only a hypothesis.
\item \textbf{The projection exceeds the measurement by 25 to 33\%}; for the other 2-D matrices, the projected sign of the momentum damage disagrees with the fit (the magnitude is only about 0.15 steps).
\item \textbf{Frozen learning rate.} The closed-form threshold and the two-parameter fit treat $a,b$ as constants. Early pre-training at step 200 is in warmup: with the schedule the threshold drops from 0.655 to 0.614 and $\kappa$ moves from 0.334 to 0.318.
The conclusion that early $\kappa$ is below the threshold does not change, but the specific threshold value cannot be taken as a stage-independent boundary.
\end{enumerate}

\subsection{The frozen prediction}\label{app:mech-prereg}

The prediction formula of the per-row model makes a falsifiable claim about how $\stlag$ changes as momentum is stored for different fractions of hot rows, and about how much the same bits recover when the rows are chosen at random or coldest first. We committed the prediction and the evaluation rule before running the experiment.

\paragraph{Freeze.}
\begin{itemize}
\item Prediction file frozen on 2026-11-28 at 01:49:40 (CST), sha256 \texttt{58d59f9a\ldots}, committed to git at 02:02:56 (\texttt{5c67c2d1}).
\item The evaluation rule was committed to git at 02:24:56 (\texttt{824681f8}), sha256 \texttt{fe393076\ldots}. It replaces the original file's sentence ``intervals intersect $=$ match'' (which would count imprecision as success); the original prediction file was not changed by a single byte.
\item The first recovery run of the fraction ablation started at 11:18:18, 8\,h\,53\,min after the evaluation rule was committed; all recovery runs of all 12 run sets started after both commits.
\end{itemize}

\paragraph{How the prediction was made.}
$H(f)=H(0)-[H(0)-H(100\%)]\cdot\mathrm{share}(f)$. $H(0)=4.75$, $H(10\%)=1.80$ and $H(100\%)=1.64$ are three anchors already measured on the same 12 runs (not predictions).
$\mathrm{share}(f)$ is given by two curves chosen in advance: the upper scenario uses the empirical share on the \ptlarge{} step 300 checkpoint (another run, another stage);
the lower scenario uses a log-normal curve passing through the 10\% anchor. Random and coldest 10\% use the random and coldest shares on six \ptlarge{} checkpoints.
These intervals are conditional scenario predictions without a coverage probability.

\paragraph{Evaluation rule.} If the 95\% t interval of a variant's 12-run mean does not intersect the predicted band, the variant is \emph{excluded};
if the 90\% t interval of the per-trajectory paired prediction error lies entirely within $\pm0.3$ steps (under either scenario), it is \emph{accurate}; otherwise it is \emph{not excluded}.
The three anchors are only checked for reproduction.

\subsection{A second frozen prediction at 1.7B}\label{app:mech-prereg17}

The test of \cref{app:mech-prereg} calibrates its bands with anchors measured on the same runs. At 1.7B we instead predicted two new variants, the hottest 3\% and a random 10\% of rows, from checkpoint energy shares alone, with the hottest 10\% (\sys) as a supplementary variant.

\paragraph{Freeze.}
\begin{itemize}
\item The evaluation rule was committed to git on 2026-11-29 at 16:52:23 (CST, \texttt{169d011c}), sha256 \texttt{6d79755e\ldots}.
\item The per-run prediction file was committed to git at 22:05:01 (\texttt{2fc3faa9}), sha256 \texttt{ffe171b7\ldots}.
\item The first recovery run started on 2026-11-30 at 04:36:10, 6\,h\,31\,min after the predictions were committed; all recovery runs started later.
\end{itemize}

\paragraph{How the prediction was made.}
For each run, $H(S)=H(\emptyset)-\mathrm{share}(S)\cdot[H(\emptyset)-H(\text{all})]$, where $\mathrm{share}(S)$ is the momentum energy $\sum_jm_{ij}^2/\sqrt{v_{ij}}$ of the selected lost rows divided by that of all lost rows, taken from the run's own checkpoint at step 200. Scenario E counts only embedding rows, as at 0.6B; scenario W counts the rows of every lost matrix, since at 1.7B the embedding shard also holds whole matrices of layers 0 to 2. No parameter is fitted and no lag of a predicted variant enters the prediction; the two endpoints $H(\emptyset)$ and $H(\text{all})$, measured in the same runs, only convert the shares into steps.

\paragraph{Evaluation rule.} The test requires the recoverable damage $H(\emptyset)-H(\text{all})$ to exceed 0.5 steps at the lower end of its 95\% interval. A variant is \emph{excluded} if, under both scenarios, the 95\% $t$ interval of its mean paired prediction error excludes zero on the same side, and \emph{accurate} if, under either scenario, the 90\% interval lies within $\pm0.5$ steps; otherwise it is \emph{not excluded}. The tolerance was set before the runs from the paired noise of earlier 1.7B runs.

\begin{table}[H]
\caption{Frozen prediction at 1.7B (early pre-training at step 200, flat-buffer sharding, losing the embedding shard, seeds 13 to 18). Predicted share is scenario E; measured ratio is the part of the momentum damage recovered, from the mean lags; error is the mean paired prediction error under scenario E in steps, with its 90\% $t$ interval.}
\label{tab:mech-frac17}
\centering
\footnotesize
\begin{tabular}{@{}lrrrl@{}}
\toprule
Momentum rows & Predicted share & Measured ratio & Error [90\%] & Verdict \\
\midrule
hottest 3\% & 0.474 & 0.47 & $+0.02$ [$-0.55$, 0.59] & not excluded \\
random 10\% & 0.104 & 0.10 & $+0.00$ [$-0.37$, 0.37] & accurate \\
hottest 10\% (supplementary) & 0.753 & 0.85 & $-0.32$ [$-0.80$, 0.15] & not excluded \\
\bottomrule
\end{tabular}
\end{table}

The recoverable damage is \msci{3.43}{3.10}{3.76} steps, and the no-momentum endpoint and \sys{} reproduce the earlier 1.7B runs (paired differences $-0.02$ and $+0.23$ steps). Under scenario W the random 10\% is also accurate, but W predicts too little recovery for hot rows (hottest 10\%: $-1.28$ [$-1.80$, $-0.77$]). Random rows lag \msci{2.55}{2.06}{3.05} steps more than the hottest 10\% at the same budget.

\subsection{What ``accurate recovery'' means across stages}\label{app:mech-flip}

\begin{table}[H]
\centering
\caption{The same kind of intervention has opposite signs in early pre-training and in fine-tuning ($\uparrow$: larger steps; $\downarrow$: smaller steps).}
\label{tab:app-mech-flip}
\small
\begin{tabular}{@{}p{0.27\textwidth}p{0.28\textwidth}p{0.36\textwidth}@{}}
\toprule
Intervention & Early pre-training & Fine-tuning \\
\midrule
$\uparrow$ $v\div4$, $m$ exact (state intervention, the embedding shard) & early pre-training at step 200: \textbf{$-1.29\pm0.04$\,SE} steps (4 runs) & --- \\
$\uparrow$ hot-row $v$ underestimated by the column mean, $m$ kept (state intervention) & early pre-training at step 200, the hottest shard: \textbf{$-4.5$} steps (4 runs) & \finetune, lose hot shard, column mean: $+0.6$ to $+7.5\times10^{-3}$\,nat ($m\leftarrow0$) \\
$\uparrow$ learning rate $\times1.0$ / $1.1$ / $1.2$ (state zeroed, no warmup; four-shard average) & early pre-training at step 200: $+4.3$ / $+1.6$ / \textbf{$-1.0$} $\times10^{-3}$\,nat (16 recovery runs) & \finetune{} step 53: $+0.9$ / $+4.2$ / \textbf{$+7.6$}; step 607: $+1.8$ / $+4.1$ / $+6.5$; step 1,163: $+0.9$ / $+2.5$ / $+3.9$ $\times10^{-3}$\,nat \\
$\downarrow$ row-scale-only $v\times1$ / $\times2$ / $\times4$ ($m\leftarrow0$, the hottest shard) & \ptearly{} step 200: $\times1$ $+4.92$ [4.35, 5.48], $\times4$ \textbf{$+8.01$} [7.65, 8.38] steps ($n{=}6$; paired $\times4-\times1$ $+3.09$ [2.63, 3.56]); $\times2$ $+7.03$ (one seed) & \finetune{} seed 1 step 1,417: $+0.09$ / $-2.67$ / \textbf{$-4.89$} $\times10^{-3}$\,nat (1 run) \\
$\downarrow$ state reset + global warmup & --- & \finetune{} seed 1 step 330: \textbf{$-34.7$}, step 885: $-21.2\times10^{-3}$\,nat, back to $+0.5$ at step 2,520 \\
\bottomrule
\end{tabular}
\end{table}

\subsection{Proofs}\label{app:mech-proofs}

\begin{proof}[Proof of \cref{prop:mech-psi}]
Write the raw moment recursions $m_n=\beta_1m_{n-1}+(1-\beta_1)g_n$ and $v_n=\beta_2v_{n-1}+(1-\beta_2)g_n^2$.
Both are linear in the state, so two runs fed the same gradients $g_n$ (assumption (i)) satisfy, exactly and for any gradient sequence,
$\hat m_n-m_n=\beta_1^{\,n}(\hat m_0-m_0)$ and $\hat v_n-v_n=\beta_2^{\,n}(\hat v_0-v_0)$.
With $\hat m_0=\mu m_0$ and $\hat v_0=\rho v_0$, assumption (ii) ($m_n\approx m_0$, $v_n\approx v_0$) gives
$\hat m_n\approx m_n[1-(1-\mu)\beta_1^{\,n}]$ and $\hat v_n\approx v_n[1+(\rho-1)\beta_2^{\,n}]$.
The step counter is not reset at the fault, so the bias-correction factors are the same in both runs and cancel in the ratio of updates.
Neglecting $\epsilon$, the ratio of the recovered to the fault-free update, $(\hat m_n/\sqrt{\hat v_n})/(m_n/\sqrt{v_n})$, is $\psi(n)$.
\end{proof}

\begin{proof}[Proof of \cref{prop:mech-mom}]
With $\mu=0$ and $\rho=1$, $\psi(n)=1-\beta_1^{\,n}$. Then $T_1=\sum_{n\ge1}\beta_1^{\,n}=\beta_1/(1-\beta_1)$, and since $1-\psi(n)^2=2\beta_1^{\,n}-\beta_1^{\,2n}$,
\[
T_2=\frac{2\beta_1}{1-\beta_1}-\frac{\beta_1^2}{1-\beta_1^2}=\frac{\beta_1}{1-\beta_1}\cdot\frac{2(1+\beta_1)-\beta_1}{1+\beta_1}=\frac{\beta_1}{1-\beta_1}\cdot\frac{2+\beta_1}{1+\beta_1}.
\]
For $\beta_1=0.9$, $T_1=9$ and $T_2=9\cdot2.9/1.9\approx13.7$, so $T_2/T_1=(2+\beta_1)/(1+\beta_1)\approx1.53$ and $D_i=a_i(T_1-\kappa_iT_2)\approx9a_i(1-1.53\kappa_i)$.
For $a_i>0$, $D_i>0$ iff $\kappa_i<T_1/T_2=(1+\beta_1)/(2+\beta_1)=0.655$; for $\kappa_i\ge0$, $D_i\le a_iT_1=9a_i$.
\end{proof}

\begin{proposition}[Bounded normalized update after a momentum reset]\label{prop:app-mech-bound}
Let the recovered raw moments start from $\hat m_0=0$ and any $\hat v_0\ge0$, and let $\beta_1^2<\beta_2$. For any gradient sequence, any $n\ge1$ and any coordinate,
\[
\frac{|\hat m_n|}{\sqrt{\hat v_n}}\le\frac{1-\beta_1}{\sqrt{(1-\beta_2)(1-\beta_1^2/\beta_2)}},
\]
which is 1.17 for $(\beta_1,\beta_2)=(0.9,0.95)$ and 7.27 for $(0.9,0.999)$.
\end{proposition}
\begin{proof}
$\hat m_n=(1-\beta_1)\sum_{j\le n}\beta_1^{\,n-j}g_j$ and $\hat v_n\ge(1-\beta_2)\sum_{j\le n}\beta_2^{\,n-j}g_j^2$. By Cauchy--Schwarz,
\[
\Big(\sum_{j\le n}\beta_1^{\,n-j}g_j\Big)^2=\Big(\sum_{j\le n}\big(\beta_1/\sqrt{\beta_2}\big)^{n-j}\,\beta_2^{(n-j)/2}g_j\Big)^2
\le\sum_{j\le n}\big(\beta_1^2/\beta_2\big)^{n-j}\sum_{j\le n}\beta_2^{\,n-j}g_j^2\le\frac{1}{1-\beta_1^2/\beta_2}\cdot\frac{\hat v_n}{1-\beta_2}.
\]
Multiplying by $(1-\beta_1)^2$ and taking square roots gives the bound.
The bound is stated for raw moments; with bias correction the ratio is multiplied by $\sqrt{1-\beta_2^{\,t}}/(1-\beta_1^{\,t})\le1/(1-\beta_1^{\,t})$, which is $\approx1$ at the fault steps considered here.
\end{proof}

\begin{lemma}[Top-$q$ share under a log-normal row scale]\label{lem:app-mech-lognormal}
Let $\ln R\sim\mathcal N(\mu_R,\sigma^2)$ across rows and $A=cR^{\,p}$ with $c,p>0$. The fraction of $\sum A$ held by the top-$q$ fraction of rows ranked by $R$ is $\Phi(p\sigma-z_{1-q})$, where $z_{1-q}$ is the standard normal $(1-q)$ quantile.
\end{lemma}
\begin{proof}
$\ln A\sim\mathcal N(\mu_A,s^2)$ with $s=p\sigma$, and since $A$ is increasing in $R$ the top-$q$ rows by $R$ are the top-$q$ rows by $A$, i.e.\ those with $\ln A>\mu_A+sz_{1-q}$.
Write $\ln A=\mu_A+sZ$ with $Z\sim\mathcal N(0,1)$. Then $\mathbb E[A\,\mathbf 1\{Z>z_{1-q}\}]/\mathbb E[A]=\mathbb E[e^{sZ}\mathbf 1\{Z>z_{1-q}\}]/e^{s^2/2}=\Pr[Z+s>z_{1-q}]=\Phi(s-z_{1-q})$,
using that tilting $\mathcal N(0,1)$ by $e^{sZ}$ gives $\mathcal N(s,1)$.
\end{proof}

%% file: figures/factorial.tex
\begin{tabular}{lllrrrr}
\toprule
 & & & \multicolumn{2}{c}{Hottest shard} & \multicolumn{2}{c}{Coldest shard} \\
\cmidrule(lr){4-5}\cmidrule(lr){6-7}
$v$ & $m$ & Master & Lag (steps) & $n$ & Lag (steps) & $n$ \\
\midrule
exact & kept & exact & 0 (reference) &  & 0 (reference) &  \\
exact & zeroed & exact & +3.14 [+2.54, +3.75] & 4 & +0.40 [+0.07, +0.72] & 12 \\
recomputed (16 batches) & kept & exact & +1.10 [+0.12, +2.09] & 4 & $-$0.33 [$-$1.06, +0.39] & 4 \\
recomputed (16 batches) & zeroed & exact & +3.82 [+3.02, +4.63] & 4 & +0.15 [$-$0.38, +0.69] & 4 \\
row scales $\times$ column shape & kept & bf16 & +1.59 [+1.40, +1.78] & 12 & -- &  \\
row scales $\times$ column shape & hot rows, 4 bits (\sys{}) & bf16 & +1.80 [+1.60, +2.00] & 12 & +0.95 [+0.07, +1.83] & 4 \\
row scales $\times$ column shape & zeroed & bf16 & +4.75 [+4.41, +5.08] & 12 & +0.95 [+0.28, +1.63] & 4 \\
column mean & kept & exact & $-$4.51 [$-$5.70, $-$3.32] & 4 & +5.10 [+4.76, +5.44] & 12 \\
column mean & zeroed & bf16 & +1.85 [+1.36, +2.34] & 4 & +5.79 [+5.30, +6.28] & 12 \\
\midrule
\multicolumn{7}{l}{\emph{Paired differences on the same trajectories}} \\
\multicolumn{3}{l}{$m$ zeroed $-$ $m$ kept ($v$ exact)} & +3.14 [+2.54, +3.75] & 4 & +0.40 [+0.07, +0.72] & 12 \\
\multicolumn{3}{l}{$m$ zeroed $-$ $m$ kept ($v$ recomputed)} & +2.72 [+1.58, +3.86] & 4 & +0.48 [+0.06, +0.91] & 4 \\
\multicolumn{3}{l}{$m$ zeroed $-$ $m$ kept, row scales} & +3.16 [+2.81, +3.51] & 12 & -- &  \\
\multicolumn{3}{l}{$m$ zeroed $-$ hot rows (\sys{}), row scales} & +2.94 [+2.74, +3.15] & 12 & +0.00 [$-$0.51, +0.52] & 4 \\
\bottomrule
\end{tabular}

%% file: sections/appendix_system.tex
\section{System and evaluation details}\label{app:system}

\subsection{\sys: encoding and decoding details}\label{app:encoding}

\paragraph{Encode} (after every optimizer update, on that step's state). Row scales $R_i$, column scales $C_j$ and the 1-D $v$ as in \cref{fig:keep}.
Hot-row set: for every 2-D matrix, rows are sorted by the current $R_i$ in descending order (ties by ascending row index) and the top $\lceil0.1\times\#\text{rows}\rceil$ are taken, re-selected every step.
These rows and the momentum of the 1-D parameters are quantized symmetrically to 4 bits in blocks of 256 elements; each block is scaled by its maximum absolute value with one fp32 scale (4.125 bits per element).
Nothing else is stored.

\paragraph{Decode} (shard $q$ lost). Lost matrix entries: $\hat v_{ij}=R_i\,C_j/\sum_{j'}C_{j'}$ ($R_i/\#\text{columns}$ when $\sum C\le0$); by construction this keeps every row's total and does not depend on whether the matrix still has surviving rows.
The 1-D $v$ takes the stored values. Momentum: hot rows and 1-D parameters take the values decoded from the 4-bit codes; everything else $\leftarrow0$.
Master $\leftarrow$ the bf16 working weights on a surviving GPU (in the default configuration every GPU has a full copy).
The decoder recomputes the hot-row set: $R$ of the lost rows is in the redundancy stream and the survivors hand over the $R$ of their rows saved at encode time,
so it is the same set as at the encoder and no bitmap is stored (Muon has no $v$ and needs a bitmap).

\paragraph{Bit account across scale.} At 8 shards the recipe costs 0.4608\bitpp; under flat-buffer sharding about 0.4598 (the momentum blocks are padded differently).
A full fp32 copy of master, $m$ and $v$ is 96 bits; 0.46 bits is 1/209 of it.
The row and column scales of a $d_\text{out}\times d_\text{in}$ matrix cost $32(1/d_\text{in}+1/d_\text{out})$ bits per parameter, so wider matrices are cheaper;
the momentum term $0.1\times4.125\approx0.41$ bits does not depend on width and is 90\% of the 0.46 bits. On Qwen3-1.7B and 4B, \sys{} costs 0.439 and 0.432\bitpp.

\subsection{Placement details}\label{app:placement}

\begin{itemize}
\item \emph{Default fault model: a whole host.} Local failures are 72 to 83\% of interruptions and are mostly handled by removing the whole host
(\cref{tab:setup-faults}). Shard $q$'s redundancy goes every step to its backup holder $K(q)$ on another host: all members are arranged on a ring and $K(q)$ is the ring segment just past the local host
(offset 8 with 8 GPUs per host; the 4 shards experiments are arranged as two hosts, offset 2). Backup holder assignments are fixed in advance; no negotiation at failure time.
\item \emph{The backup holder is lost too.} That shard's redundancy is gone, and the shard falls back to the survivors-only rule ($v\leftarrow$ column mean of the surviving rows, $m\leftarrow0$; under flat-buffer sharding $v\leftarrow0$ for a matrix lost whole); training continues without rollback.
Measured (early pre-training at step 200, seeds 13 to 18, $n{=}6$, per-matrix sharding, shard lost together with its backup holder the next shard, $\stlag$ in steps): fallback 3.92 [3.16, 4.67];
\sys{} with the backup holder alive 3.31 [2.88, 3.74]; both shards on the survivors-only rule 4.26 [3.26, 5.26]. Paired: fallback $-$ backup holder alive $+0.61$ [0.12, 1.10]; fallback $-$ survivors only $-0.35$ [$-0.63$, $-0.06$].
Quality degrades smoothly, by about 0.6 steps; $\valgap$ is descriptive here (0.22 / 5.28 / 2.04 steps, wide intervals).
With $H$ hosts on the ring, the probability that two simultaneously failed hosts are each other's backup holder is $2/(H-1)$.
\item \emph{Whole-job crashes} (software bugs, NCCL watchdog; 15 to 16\%) are covered by infrequent persisted checkpoints. Once local failures no longer need them, the optimal checkpoint interval grows by $1/\sqrt{1-c}$:
tolerating whole-host failures, $c=0.721$ (Meta FT-HSDP) / 0.752 (Llama~3), i.e.\ $1.89/2.01\times$ longer. $c$ excludes silent data corruption (copying corrupted state cannot fix it).
\end{itemize}

\subsection{Per-group memory accounting}\label{app:group}

With $R$ data-parallel replica groups, HSDP-style systems (torchft, FT-HSDP) keep a full optimizer copy in every group.
The cost comparison counts \sys{} with ZeRO-1-style sharding across all data-parallel GPUs, which keeps the optimizer state (fp32 master, $m$, $v$) once, sharded across all GPUs of all groups;
each group keeps only its bf16 working weights and gradients, which data parallelism needs anyway.
Gradients are reduced to the owner of each optimizer shard and the updated bf16 weights are sent back, so per-step inter-group traffic is no larger than HSDP's gradient all-reduce at equal precision
(bf16 gradients: 4 vs.\ 4 bytes per parameter; fp32 gradients: 6 vs.\ 8).
Each shard's \sys{} redundancy lives on a backup holder in another failure domain, on a ring fixed in advance.
When a GPU or host fails, its backup holder decodes the lost shard and updates it on behalf of all groups until the replacement returns, then hands it back exactly; only the failed group pauses.
By mechanism, per-GPU model-state memory (weights + gradients + master + $m$ + $v$) is then 37\% / 56\% / 66\% lower than torchft at $R=2/4/8$
(50\% / 75\% / 87\% for optimizer state only, including \sys's redundancy); at 8B, $R{=}4$ and 8 GPUs per group this is 7.0\,GB (+14\,MB of stored backup) against 16.0\,GB per GPU (estimate).
Goodput mode (ii) models this placement, and the 4-GPU testbed of \cref{app:takeover} (two groups of two GPUs, optimizer state stored once) implements the takeover path;
placement across racks and layer offsets between groups are not implemented.

\subsection{Per-step work and recovery, step by step}\label{app:recovery}

\paragraph{Every step} (after the optimizer update).
\begin{enumerate}
\item \emph{Statistics}: each GPU scans its $v$ and produces the row sums of its rows and FP64 partial column sums.
\item \emph{Exchange}: depends on the geometry.
\item \emph{Hot-row selection}: the top 10\% of each matrix by the full-matrix $R$.
\item \emph{Encode}: one redundancy stream = fp32 [row sums of the local 2-D parameters $|$ the locally owned $C$ segment $|$ local 1-D $v$ $|$ momentum-code scales] + uint8 [4-bit momentum codes].
\item \emph{Send to the backup holder.} The backup holder keeps two slots for the fp32 part of the stream, writing the in-flight copy to one while the last complete copy stays in the other, and one buffer of momentum codes tagged with its step.
\end{enumerate}
The real multi-GPU testbed uses per-matrix sharding; under flat-buffer sharding only the per-step statistics were micro-benchmarked on real GPUs, so recovery and quality of flat cells are simulated.

\paragraph{After a failure} (shard $q$ lost after the optimizer step at step $K$).
\begin{enumerate}
\item Detect, remove the failed GPU and rebuild the communicator (the runtime's job).
\item Obtain shard $q$'s redundancy stream: a replacement GPU fetches it from the backup holder; under in-place takeover the backup holder keeps it.
\item Agree on a consistent step and hand over its statistics. Each GPU sends its redundancy stream for step $K$ to its backup holder while step $K{+}1$ runs. The backup holder makes the fp32 part and the momentum codes current only after the runtime confirms that each arrived whole on a communicator that has not failed since; a failed communicator invalidates both, so a transfer cut short by a failure leaves the step $K{-}1$ scales in place. Because the decoder reselects hot rows from row sums, every GPU also keeps the row sums and the column-scale segment of its last two encoded steps, tagged with the step number, and checkpoints keep both versions. At recovery the GPUs agree on the newest step for which all survivors hold these statistics and the lost shards' backup holders hold a complete fp32 stream, and they decode only that step. If a holder's momentum codes are not from that step, for example because the source failed mid-transfer, that shard is restored from the agreed scales with $m=0$, one rung down; a lost shard whose backup holder has no such stream falls back to the survivors-only rule. A lost shard's $m$ and $v$ are thus at most one step older than the rest of the state, and its hot rows, scales and momentum codes always come from the same step. The test suite covers transfers torn at random points, a transfer cut during checkpoint reload, a backup holder that has itself just recovered, and a communicator abort, and passes 174 of 174 checks on 4 GPUs with NCCL. Keeping the two tagged copies costs about 1.3\,MB per GPU in the 8B configuration; this memory stays on the GPU itself and is not redundancy sent to another host, so the 0.46 bits per parameter are unchanged.
\item Write back the lost shard: $\hat v=R\cdot C/\sum C$, the 1-D $v$, the momentum (hot rows and 1-D parameters from the 4-bit codes, others 0), master $\leftarrow$ surviving bf16.
\item Re-encode once under the new backup holder assignment to restore protection.
\end{enumerate}
When a host loses several shards, each lost shard is decoded from its own backup holder's stream; the lost shards exchange their row sums before the hot rows are fixed.

\subsection{Per-step time and traffic}\label{app:overhead}

\begin{table}[H]
\caption{Per-step overhead in the group configuration (8B, $R{=}4$, 8 GPUs per group, H100; 250M parameters per GPU, step time 1.99\,s). Network = bytes / 50\,GB/s. Kernel launches and synchronization bubbles not included.}
\label{tab:overhead}
\vspace{-0.4pt}
\centering
\small
\begin{tabular}{@{}p{5.2cm}p{4.6cm}p{4.6cm}@{}}
\toprule
Tier & Critical path, per-matrix & Critical path, flat-buffer \\
\midrule
Original (\sys{} scans $v$ twice) & 0.036\% & 0.057\% \\
Single pass & 0.036\% & 0.037\% \\
Fused AdamW (serial communication) & 0.034 to 0.148\% + network 0.014\% & 0.037 to 0.162\% + network 0.015\% \\
\textbf{Fused + overlapped communication} & \textbf{0.034 to 0.148\%} & \textbf{0.037 to 0.162\%} \\
\bottomrule
\end{tabular}
\par\vspace{3pt}{\footnotesize\raggedright For the two fused tiers, ``critical path'' uses single-kernel measurements of the fused implementation: the extra time of the fused kernel over plain AdamW at the 8B shape
(on an RTX A5000; including statistics, hot-row selection and 4-bit momentum coding), normalized to 250M parameters per GPU and scaled between the H100/A5000 bandwidth ratio and no speedup. For the original and single-pass tiers, ``critical path'' is still statistics bytes + network only; their hot-row selection and momentum-coding kernels are measured in \cref{tab:kernels} and not scaled.\par}
\end{table}

Network traffic per GPU per step is 14\,MB under per-matrix and 15\,MB under flat-buffer sharding, or 0.014\% and 0.015\% of the step without overlap.
The per-step overhead is the last row: about 0.04 to 0.16\% under flat-buffer and about 0.03 to 0.15\% under per-matrix sharding.

\begin{table}[H]
\caption{Time \sys{} adds to one optimizer step under flat-buffer sharding (fused AdamW, transfers overlapped with computation; 4 RTX A5000 GPUs, read at the slowest GPU), against the unprotected optimizer step. Unlike \cref{tab:kernels}, which times kernels on one GPU, this covers the whole multi-GPU step.}
\label{tab:flatkernel}
\centering
\footnotesize
\begin{tabular}{@{}lrr@{}}
\toprule
Model & Added time (ms) & Optimizer step (ms) \\
\midrule
Qwen3-0.6B & 2.7 & 22.4 \\
Qwen3-1.7B & 5.7 & 34.0 \\
\bottomrule
\end{tabular}
\end{table}

\begin{table}[H]
\caption{Single-kernel timings, measured (one RTX A5000; ms). Left: one rank of the 0.6B 4 shards testbed (149M parameters); right: the per-GPU shape of the 8B group configuration (256M parameters), also run on the A5000.}
\label{tab:kernels}
\vspace{-0.4pt}
\centering
\small
\footnotesize
\begin{tabular}{@{}p{4.4cm}cccc@{}}
\toprule
& 0.6B, & 0.6B, & 8B shape, & 8B shape, \\
& per-matrix & flat-buffer & per-matrix & flat-buffer \\
\midrule
Plain AdamW & 6.37 & 6.38 & 10.86 & 10.86 \\
Fused AdamW (with statistics) & 6.32 & 6.37 & 10.77 & 10.83 \\
Statistics scan: original $\to$ single pass & $2.90\to1.52$ & $4.52\to1.60$ & $3.86\to2.76$ & $6.98\to3.00$ \\
Hot-row selection & 0.84 & 0.85 & 1.59 & 1.60 \\
Momentum code & 0.69 & 0.70 & 1.77 & 1.83 \\
Encode total: original / single pass / fused (extra over plain AdamW) & 5.85 / 2.61 / 1.07 & 7.33 / 2.76 / 1.14 & 11.00 / 5.82 / 3.02 & 14.18 / 6.25 / 3.30 \\
\bottomrule
\end{tabular}
\end{table}

\paragraph{Measured on the 4-GPU testbed.} The testbed trains Qwen3-0.6B with the fine-tuning recipe under per-matrix sharding (about 2.7\,s per step) and switches \sys{} on and off in alternating windows within one process, one run per arm. \Cref{tab:testbed} gives the median step-time overhead for each implementation tier, for the full 0.46-bit recipe and for the recipe without column scales that \sys{} uses under per-matrix sharding.

\begin{table}[H]
\caption{Measured per-step time overhead (median, \%) on the 4-GPU testbed, one run per arm; the interval is the 95\% within-run pair-bootstrap interval.}
\label{tab:testbed}
\centering
\footnotesize
\begin{tabular}{@{}lrr@{}}
\toprule
Tier & Full recipe & Without column scales \\
\midrule
Original & $+0.43$ & $+0.36$ \\
Single pass & $+0.27$ & $+0.21$ \\
Fused AdamW & $+0.22$ & $-0.03$ \\
\textbf{Fused + overlapped} & $\mathbf{+0.10}$ [0.03, 0.24] & $\mathbf{+0.05}$ [$-0.08$, 0.18] \\
\bottomrule
\end{tabular}
\end{table}

\subsection{In-place takeover: details}\label{app:takeover}

\paragraph{Verified} (CPU, gloo, 4 processes, tiny Qwen3, 22/22):
the optimizer state after takeover equals the ordinary recovery path bit for bit (two independent references, one of them the real recovery path of the training code);
training during the absence and after rejoining equals a reference with the same change in group count bit for bit;
two consecutive failures, a second failure in the same group during the absence, and a whole group failing at once all run through.

\paragraph{Measured on GPUs} (4 RTX A5000 GPUs, 2 groups of 2, fine-tuning recipe). Survivors keep training while the backup holder rebuilds the lost shard with the normal decoder, taking the master weights from the survivors' bf16 copies.
Per failure, rebuilding the state takes 0.20 to 0.26\,s, consistent with the 0.265\,s in the goodput model, and rebuilding the communicator takes 0.31 to 0.63\,s, inside the modeled reconfiguration budget.
When the replacement returns, the survivors pause for about 1.2\,s; this pause is not in the model, and adding it once per covered failure lowers goodput by 0.01 points at 16K GPUs and 0.04 points at 98K.
With one GPU absent, the surviving group runs about 9\% slower on this testbed; if that slowdown carried over to 8 groups, goodput would drop by a further 0.10 points (16K) and 0.55 points (98K), and the ranking against checkpointing, Gemini and torchft would not change.
The extra damage from the lossy rebuild is negligible in this run: takeover minus absence alone ends at $+0.0002$\,nat.

\subsection{Repeated failures: readout and per-quantile catch-up}\label{app:repeated}

\paragraph{Setup.}
The same trajectory (same seed, same data order) and the same failure schedule are used for every recipe; only the recovery rule changes, from step 0 to the recipe's last step.
The schedule is synthetic: about one failure per 1,000 steps (about $2\times$ the measured interruption rate of Llama~3 405B); the composition follows the local failures in Table~1 of Meta's FT-HSDP:
about 44\% single GPU (one shard lost) and 56\% whole host (two adjacent shards lost; backup holders alive).
\Ptearly{} trains 20,000 steps with 20 failures (9 + 11, the first at step 822); \Finetune{} trains 3 epochs (3,478 steps) with 4 failures (2 + 2, the last at step 1,821). All failures are injected after the optimizer step.
Four runs: two no-failure references (lossless recovery plus $\pm1$\,ulp per element on the lost shard's master; they differ only in the ulp seed, so their difference is noise),
ours (\sys, 0.441\bitpp, per-matrix sharding, simulated 4 shards) and survivors only. One trajectory per recipe; the results are descriptive.

\paragraph{Reset rules on the same schedule.} One run each, with the same variants as for single failures. In \ptearly{} their damage accumulates over the failures: the largest reliable lag is $+1{,}710$ steps for CheckFree-style shard reset and $+1{,}703$ for SPAM-style reset, both at step 13,600, against $+105$ for \sys{} and $+165$ for survivors only. Near the end the reference curve is too flat to invert, so we express the final validation gaps ($+0.0040$ and $+0.0145$ nat) at the local slope of the references, where they correspond to about 340 and 1,200 steps of training, or 0.21 and 0.76 of the 1,586 steps recomputed with a checkpoint every 200 steps. In \finetune{} both resets, run with their warm-up, end far below the references ($-0.0318$ and $-0.1006$ nat), the warm-up effect of \cref{tab:warmonly}, so we do not read their lead as recovery.

\begin{table}[H]
\caption{Steps to catch up (\sys, per-matrix sharding, simulated, one run per recipe; ``lag $\pm$ half-width'', the half-width being $\pm1\sigma$ of reference noise converted to steps).}
\label{tab:repeated}
\centering
\footnotesize
\setlength{\tabcolsep}{4pt}
\textbf{\Ptearly} (quantiles at steps 5,000 / 10,000 / 15,000 / 18,000 / 20,000)\\[2pt]
\begin{tabular}{@{}p{3.3cm}ccccccp{1.9cm}@{}}
\toprule
Arm & Worst lag & Largest lead & 25\% & 50\% & 75\% & 90\% & End \\
\midrule
reference 1 (vs reference 2) & +200 @11,100 & $-$109 @12,400 & $+21\pm34$ & $+12\pm58$ & $-20\pm65$ & $+20\pm81$ & plateau \\
reference 2 (vs reference 1) & +141 @12,500 & $-$154 @8,400 & $-14\pm34$ & $-6\pm53$ & $+29\pm69$ & plateau & out of range \\
\textbf{\sys} & \textbf{+105 @8,500} & $-$317 @16,000 & $-28\pm29$ & $-39\pm45$ & $-82\pm38$ & $-198\pm78$ & out of range (ahead) \\
survivors only & +165 @13,700 & $-$173 @16,500 & $+9\pm32$ & $-11\pm47$ & $-77\pm40$ & $-141\pm80$ & out of range (ahead) \\
Checkpoint $\tau{=}200/50$: cumulative rollback & -- & -- & 541 / 141 & 976 / 176 & 1,389 / 289 & 1,401 / 301 & \textbf{1,586 / 386} \\
\bottomrule
\end{tabular}
\\[6pt]
\textbf{\Finetune} (quantiles at steps 900 / 1,700 / 2,600 / 3,100 / 3,478)\\[2pt]
\begin{tabular}{@{}p{3.3cm}ccccccp{1.9cm}@{}}
\toprule
Arm & Worst lag & Largest lead & 25\% & 50\% & 75\% & 90\% & End \\
\midrule
reference 1 (vs reference 2) & +11 @900 & $-$105 @1,800 & $+11\pm31$ & plateau & out of range & plateau & plateau \\
reference 2 (vs reference 1) & +46 @2,300 & $-$16 @800 & $-6\pm25$ & plateau & out of range & plateau & plateau \\
\textbf{\sys} & \textbf{+10 @900} & $-$46 @1,800 & $+10\pm26$ & plateau & plateau & plateau & out of range (ahead) \\
survivors only & +111 @1,900 & $-$130 @1,800 & $-25\pm19$ & plateau & plateau & out of range & out of range (ahead) \\
Checkpoint $\tau{=}200/50$: cumulative rollback & -- & -- & 116 / 16 & 320 / 70 & 341 / 91 & 341 / 91 & \textbf{341 / 91} \\
\bottomrule
\end{tabular}
\par\vspace{3pt}{\footnotesize\raggedright Plateau = half-width above 100 steps, not reported; out of range = below the end of the no-failure reference curve, not invertible. The checkpoint row is the cumulative rollback for $\tau = 200 / 50$.\par}
\end{table}

\paragraph{One hundred failures.} \Cref{tab:stress} repeats the readout under 100 single-GPU failures in 20,000 steps of \ptearly. The reset rules end about 3,700 to 4,000 steps behind, while \sys{} and survivors only end ahead of the reference.

\begin{table}[H]
\caption{Steps to catch up under 100 single-GPU failures in 20,000 steps of \ptearly{} (the same schedule for every recipe, failed GPU drawn uniformly, per-matrix sharding, simulated, one run per recipe).}
\label{tab:stress}
\centering
\footnotesize
\raggedcells
\setlength{\tabcolsep}{2pt}
\textbf{\Ptearly} (quantiles at steps 5,000 / 10,000 / 15,000 / 18,000 / 20,000)\\[2pt]
\begin{tabular}{@{}p{2.35cm}cccccccc@{}}
\toprule
Arm & Worst lag & Largest lead & 25\% & 50\% & 75\% & 90\% & End & Gap (nat) \\
\midrule
\textbf{\sys} & +124 @8,500 & $-$407 @19,500 & $+46$ & $-119$ & $-125$ & $-283$ & ahead & $-0.0022$ \\
survivors only & +252 @16,400 & $-$348 @9,300 & $+76$ & $-85$ & $+71$ & $+145$ & ahead & $-0.0017$ \\
CheckFree-style shard reset & +3,728 @20,000 & -- & $+301$ & $+1{,}890$ & $+1{,}567$ & $+1{,}886$ & $+3{,}728$ & $+0.061$ \\
SPAM-style reset & +3,985 @20,000 & -- & $+336$ & $+1{,}850$ & $+1{,}667$ & $+2{,}141$ & $+3{,}985$ & $+0.067$ \\
Checkpoint $\tau{=}200/50$: cumulative rollback & -- & -- & 2,112 / 612 & 4,954 / 1,454 & 6,859 / 1,909 & 7,754 / 2,154 & \textbf{9,067 / 2,467} & -- \\
\bottomrule
\end{tabular}
\par\vspace{3pt}{\footnotesize\raggedright Ahead = below the end of the no-failure reference curve, not invertible. Gap = validation loss at step 20,000 minus the reference.\par}
\end{table}

\paragraph{Recoveries do not make gradient spikes more likely.} We reread the existing repeated-failure logs with an operator-style detector that flags a step when the gradient norm exceeds 2$\times$ (or 3$\times$) the median of the preceding 200 steps, and we compare the spike rate in the 100 steps after each recovery with the rate elsewhere in the same run and with the no-failure references, whose recoveries are exact. \Cref{tab:spikes} gives the ratios for \sys{} with the 2$\times$ detector and exact Poisson intervals. Every interval contains 1, the 3$\times$ detector gives the same answer, and the survivors-only rung and the reset rules show no recovery-associated increase either.

\begin{table}[H]
\caption{Spike-rate ratio for \sys{} in the 100 steps after each recovery (gradient norm above twice the trailing 200-step median), against the rest of the same run and against the pooled no-failure references, with exact Poisson 95\% intervals.}
\label{tab:spikes}
\centering
\footnotesize
\setlength{\tabcolsep}{4pt}
\begin{tabular}{@{}lrr@{}}
\toprule
Failure schedule & Against the rest of the run & Against the references \\
\midrule
20 failures in 20,000 steps & 1.05 [0.66, 1.59] & 0.94 [0.56, 1.55] \\
20 failures on one shard & 0.80 [0.38, 1.51] & 0.91 [0.38, 2.00] \\
100 failures in 20,000 steps & 1.13 [0.86, 1.47] & 1.05 [0.81, 1.34] \\
\bottomrule
\end{tabular}
\end{table}

\paragraph{Other stress schedules} (same rollback algorithm, $\tau = 200 / 50$): \Finetune{} uniform 30 failures 3,022 / 722 steps;
hot-shard burst of 20 failures 1,500 / 0 steps (the burst falls entirely on multiples of 50).

\subsection{Megatron layout}\label{app:megatron}

\begin{table}[H]
\caption{Short-term lag (steps) under Megatron's distributed-optimizer layout over 4 GPUs (early pre-training at step 200, mean and 95\% $t$ interval over 6 seeds, four references in the same process). The last row is the validation gap 200 steps after the whole-host loss, in steps.}
\label{tab:megatron}
\centering
\footnotesize
\setlength{\tabcolsep}{4pt}
\begin{tabular}{@{}lrrr@{}}
\toprule
Failure & Survivors only & \sys & 4-bit copy \\
\midrule
One GPU, average over four positions & 3.47 [3.01, 3.93] & 0.92 [0.67, 1.16] & 0.30 [0.08, 0.52] \\
One GPU, embedding-heavy position & n/a & 2.09 [1.68, 2.49] & n/a \\
Same position, default layout, same process & n/a & 2.50 [1.94, 3.06] & n/a \\
Whole host (two of four shards) & 3.89 [2.92, 4.87] & 3.61 [2.82, 4.40] & 0.99 \\
Whole host, validation gap & $-2.19$ [$-5.34$, 0.96] & $+3.32$ [1.12, 5.53] & n/a \\
\bottomrule
\end{tabular}
\par\vspace{3pt}{\footnotesize\raggedright n/a means the cell was not reported for that comparison. The recovery records confirm that \sys{} recovered with its full 0.46 bits in the whole-host case. In fine-tuning (seed 1, step 1,417) under whole-host loss, \sys{} ($-0.0009$ nat short-term lag, $+0.0003$ validation gap) and the 4-bit copy stay within $1\times10^{-3}$\,nat of the reference, while survivors only lags $+0.129$ and $+0.044$\,nat.\par}
\end{table}

In one further seed, restoring the embedding exactly (master weights, $m$ and $v$) lowers \sys's whole-host short-term lag from 4.12 to 2.40 steps, about 40\%. With the embedding exact, \sys{} and its survivors-only rung are about equal (2.40 against 2.58 steps), and the rest comes from the attention and MLP matrices lost whole ($n=1$).

\subsection{Goodput model and numbers at two scales}\label{app:goodput}

We project goodput with a model and did not measure it at scale; the paper claims only that goodput does not drop.
Model: failures are assigned to six domains by component counts from public failure tables; each method decides by its own rules which domains take its fast path, and the rest go to infrequent fallback checkpoints;
first-order formula plus simulation (points with $\varepsilon>0.05$ use the simulation).
Defaults: $2\times10^{-5}$ failures per GPU per hour; common term $R_c=300$\,s, of which 30\% is stop-all; step time 5\,s;
coverage computed from Table~1 of Meta FT-HSDP excluding silent data corruption (ours 72.1\%); every caught failure costs 2 steps;
our per-step overhead at the two ends 0.04\% / 0.16\% (the corrected single-kernel-derived values), one run each, the same value used for stop-all and for in-place takeover.
Sensitivity: 0/2/2.7 steps per failure move goodput by only $\pm0.1$\,pp; a 0.1 change in coverage moves it by about 0.1\,pp.
Row (ii) rests on three assumptions (stop-all only for detection + communicator rebuild without the failed GPU; the failed group is absent until the replacement returns; rejoin),
which the 4-GPU takeover measurements address; the state-rebuild time is more than three orders of magnitude smaller than $R_c=300$\,s. The large-scale values remain model projections; the demonstration verifies the mechanism and the rebuild-time budget, not reconfiguration at 16K GPUs.
(ii) uses the accounting of \cref{app:group}.

\begin{figure}[H]
\centering
\includegraphics[width=\textwidth]{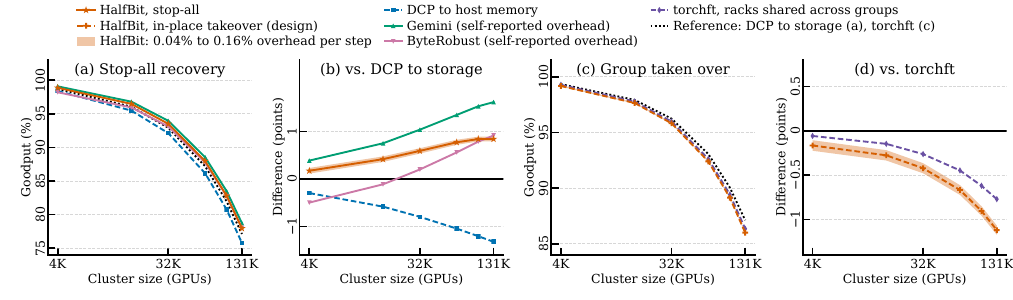}
\vspace{-23.0pt}
\caption{Simulated goodput against cluster size ($2\times10^{-5}$ failures per GPU-hour, 300\,s recovery, 6 runs per point). (a, b) Stop-all recovery and its difference from DCP to storage. (c, d) Failed group taken over and its difference from torchft. \sys{} band: 0.04\% to 0.16\% per-step overhead.}
\label{fig:goodput}
\end{figure}

\begin{table}[H]
\caption{Goodput (model; simulation $\pm$ 2\,SE). The two recovery modes are reported separately; each of our cells is ``per-step overhead 0.04\% / 0.16\%''.}
\label{tab:goodput}
\vspace{-1.7pt}
\centering
\small
\begin{tabular}{@{}p{8.6cm}cc@{}}
\toprule
Method & 16,384 GPUs & 98,304 GPUs \\
\midrule
Common-term ceiling (only $R_c$, first-order) & 97.27\% & 83.62\% \\
\multicolumn{3}{@{}l}{\emph{(i) Stop-all recovery after a failure (current implementation)}} \\
Ours, +0.04\% / +0.16\% per step & \textbf{96.53\% / 96.41\%} $\pm0.06$ & \textbf{82.86\% / 82.76\%} $\pm0.12$ \\
Asynchronous checkpoint to storage (DCP) & 96.06\% $\pm0.06$ & 81.97\% $\pm0.11$ \\
DCP to host memory + infrequent persistence & 95.47\% $\pm0.07$ & 80.77\% $\pm0.12$ \\
Gemini (self-reported zero overhead) & 96.80\% $\pm0.06$ & 83.50\% $\pm0.11$ \\
Per-step in-memory checkpoint (ByteRobust~\citep{wan2025byterobust}, self-reported 0.9\%) & 95.94\% $\pm0.06$ & 82.75\% $\pm0.11$ \\
\multicolumn{3}{@{}l}{\emph{(ii) Failed group taken over by its backup holders, other groups keep training (demonstrated on 4 GPUs)}} \\
Ours, in-place takeover ($R{=}8$ replica groups share the absence), +0.04\% / +0.16\% & \textbf{97.70\% / 97.58\%} $\pm0.05$ & \textbf{89.20\% / 89.09\%} $\pm0.09$ \\
torchft ($R{=}8$, racks shared across groups) & 97.77\% $\pm0.05$ & 89.43\% $\pm0.09$ \\
torchft ($R{=}8$, exclusive fault domain per group) & 97.92\% $\pm0.04$ & 90.05\% $\pm0.07$ \\
\bottomrule
\end{tabular}
\end{table}

\subsection{Other optimizers: details}\label{app:optx}

The method is written for AdamW; under another optimizer, terms absent from its state are not stored and those present are stored by the same principles.
Two frozen predictions (one per optimizer, with numerical bands, falsifiable statements, directional predictions and structural identities) were committed before the runs.
All geometry is flat, 4 shards: the embedding shard = embedding shard (entirely managed by AdamW), a middle-layer shard = whole in-layer matrices of layers 9 to 18.

\begin{table}[H]
\caption{One failure under Muon and Adafactor (flat-buffer sharding, 4 shards). Muon's ``\sys'' is 0.426\bitpp; Adafactor's full state is 0.0456\bitpp.}
\label{tab:muon}
\vspace{-0.0pt}
\centering
\small
\footnotesize
\setlength{\tabcolsep}{4pt}
\begin{tabular}{@{}p{5.2cm}p{2.3cm}p{2.3cm}p{1.6cm}p{2.3cm}@{}}
\toprule
Cell & survivors only & \sys{} (0.426 bits) & 4-/8-bit copies & AdamW, survivors only \\
\midrule
Early pre-training, embedding shard (6 runs, lag in steps) & 2.49 [2.17, 2.80] & 0.86 & 0.23 / 0.23 & 6.36 \\
Early pre-training, middle-layer shard (6 runs, lag in steps) & 0.0 to 0.2 & 0.0 to 0.1 & 0.1 / 0.1 & 0.11 \\
Fine-tuning, early/middle/late, embedding shard (gap, $10^{-3}$\,nat) & $+4.13/+6.78/+3.03$ & $+0.06/+0.17/+0.52$ & at the reference & $+4.2/+6.1/+2.7$ \\
Fine-tuning, early/middle/late, middle-layer shard (gap, $10^{-3}$\,nat) & $-0.17/-0.21/+0.45$ & $-0.36/-0.21/+0.12$ & within $\pm0.4$ & $+28.6/+23.1/+0.30$ \\
\midrule
\multicolumn{5}{@{}l}{\emph{Adafactor} (survivors only / full factored state)} \\
Early pre-training, embedding shard (6 runs, lag in steps) & 11.64 [10.33, 12.94] & 0.64 [0.60, 0.67] & -- & 6.36 \\
Early pre-training, middle-layer shard (6 runs, lag in steps) & $-0.37$ & $-0.21$ & -- & 0.11 \\
Fine-tuning, early/middle/late, embedding shard (gap, $10^{-3}$\,nat) & $-0.90/-0.08/+0.03$ & $+0.06/-0.01/-0.35$ & -- & $+4.2/+6.1/+2.7$ \\
Fine-tuning, early/middle/late, middle-layer shard (gap, $10^{-3}$\,nat) & $+0.06/-0.10/+0.26$ & $-0.22/-0.24/-0.11$ & -- & $+28.6/+23.1/+0.30$ \\
\bottomrule
\end{tabular}
\end{table}

%% file: main.bbl
\begin{thebibliography}{59}
\providecommand{\natexlab}[1]{#1}
\providecommand{\url}[1]{\texttt{#1}}
\expandafter\ifx\csname urlstyle\endcsname\relax
  \providecommand{\doi}[1]{doi: #1}\else
  \providecommand{\doi}{doi: \begingroup \urlstyle{rm}\Url}\fi

\bibitem[Almazrouei et~al.(2023)Almazrouei, Alobeidli, Alshamsi, Cappelli,
  Cojocaru, Debbah, Goffinet, Hesslow, Launay, Malartic, Mazzotta, Noune,
  Pannier, and Penedo]{almazrouei2023falcon}
Almazrouei, E., Alobeidli, H., Alshamsi, A., Cappelli, A., Cojocaru, R.,
  Debbah, M., Goffinet, {\'E}., Hesslow, D., Launay, J., Malartic, Q.,
  Mazzotta, D., Noune, B., Pannier, B., and Penedo, G.
\newblock The {Falcon} series of open language models.
\newblock arXiv:2311.16867, 2023.

\bibitem[{BigScience Workshop}(2022)]{bigscience2022bloom}
{BigScience Workshop}.
\newblock {BLOOM}: A 176b-parameter open-access multilingual language model.
\newblock arXiv:2211.05100, 2022.

\bibitem[Blagoev et~al.(2025)Blagoev, Ersoy, and Chen]{blagoev2025checkfree}
Blagoev, N., Ersoy, O., and Chen, L.~Y.
\newblock All is not lost: {LLM} recovery without checkpoints.
\newblock arXiv:2506.15461, 2025.

\bibitem[Brown et~al.(2020)Brown, Mann, Ryder, Subbiah, Kaplan, Dhariwal,
  et~al.]{gpt3}
Brown, T.~B., Mann, B., Ryder, N., Subbiah, M., Kaplan, J., Dhariwal, P.,
  et~al.
\newblock Language models are few-shot learners.
\newblock In \emph{Advances in Neural Information Processing Systems
  (NeurIPS)}, 2020.

\bibitem[Cai et~al.(2025)Cai, Qin, and Huang]{moc2025}
Cai, W., Qin, L., and Huang, J.
\newblock {MoC-System}: Efficient fault tolerance for sparse mixture-of-experts
  model training.
\newblock In \emph{ACM International Conference on Architectural Support for
  Programming Languages and Operating Systems (ASPLOS)}, 2025.

\bibitem[{DeepSeek-AI}(2024)]{deepseekai2024v3}
{DeepSeek-AI}.
\newblock {DeepSeek-V3} technical report.
\newblock arXiv:2412.19437, 2024.

\bibitem[Deng et~al.(2025)Deng, Shi, Jiang, Zhang, Zhang, Zhang,
  et~al.]{minder2025}
Deng, Y., Shi, X., Jiang, Z., Zhang, X., Zhang, L., Zhang, Z., et~al.
\newblock {Minder}: Faulty machine detection for large-scale distributed model
  training.
\newblock In \emph{USENIX Symposium on Networked Systems Design and
  Implementation (NSDI)}, 2025.

\bibitem[Dettmers et~al.(2022)Dettmers, Lewis, Shleifer, and
  Zettlemoyer]{dettmers2022blockwise}
Dettmers, T., Lewis, M., Shleifer, S., and Zettlemoyer, L.
\newblock 8-bit optimizers via block-wise quantization.
\newblock In \emph{International Conference on Learning Representations
  (ICLR)}, 2022.

\bibitem[Dong et~al.(2025)Dong, Luo, Zhang, Zhang, Feng, Zhu, et~al.]{c42025}
Dong, J., Luo, B., Zhang, J., Zhang, P., Feng, F., Zhu, Y., et~al.
\newblock Enhancing large-scale {AI} training efficiency: The {C4} solution for
  real-time anomaly detection and communication optimization.
\newblock In \emph{IEEE International Symposium on High-Performance Computer
  Architecture (HPCA)}, 2025.

\bibitem[Eisenman et~al.(2022)Eisenman, Matam, Ingram, Mudigere,
  Krishnamoorthi, Nair, et~al.]{checknrun2022}
Eisenman, A., Matam, K.~K., Ingram, S., Mudigere, D., Krishnamoorthi, R., Nair,
  K., et~al.
\newblock {Check-N-Run}: A checkpointing system for training deep learning
  recommendation models.
\newblock In \emph{USENIX Symposium on Networked Systems Design and
  Implementation (NSDI)}, 2022.

\bibitem[Gandhi et~al.(2024)Gandhi, Zhao, Skiadopoulos, and
  Kozyrakis]{recycle2024}
Gandhi, S., Zhao, M., Skiadopoulos, A., and Kozyrakis, C.
\newblock {ReCycle}: Resilient training of large {DNNs} using pipeline
  adaptation.
\newblock In \emph{ACM Symposium on Operating Systems Principles (SOSP)}, 2024.

\bibitem[Gokaslan \& Cohen(2019)Gokaslan and Cohen]{openwebtext}
Gokaslan, A. and Cohen, V.
\newblock {OpenWebText} corpus.
\newblock \url{http://Skylion007.github.io/OpenWebTextCorpus}, 2019.

\bibitem[Grattafiori et~al.(2024)]{grattafiori2024llama3}
Grattafiori, A. et~al.
\newblock The {Llama} 3 herd of models.
\newblock arXiv:2407.21783, 2024.

\bibitem[Hu et~al.(2025)Hu, He, Yan, Sun, Yuan, and Yuan]{mecefo2025}
Hu, R., He, Y., Yan, R., Sun, M., Yuan, B., and Yuan, K.
\newblock {MeCeFO}: Enhancing {LLM} training robustness via fault-tolerant
  optimization.
\newblock In \emph{Advances in Neural Information Processing Systems
  (NeurIPS)}, 2025.

\bibitem[Huang et~al.(2025)Huang, Zhu, Jin, Liu, Wang, and Liu]{huang2025spam}
Huang, T., Zhu, Z., Jin, G., Liu, L., Wang, Z., and Liu, S.
\newblock {SPAM}: Spike-aware {Adam} with momentum reset for stable {LLM}
  training.
\newblock In \emph{International Conference on Learning Representations
  (ICLR)}, 2025.

\bibitem[Ibrahim et~al.(2024)Ibrahim, Th{\'e}rien, Gupta, Richter, Anthony,
  Lesort, Belilovsky, and Rish]{ibrahim2024continual}
Ibrahim, A., Th{\'e}rien, B., Gupta, K., Richter, M.~L., Anthony, Q., Lesort,
  T., Belilovsky, E., and Rish, I.
\newblock Simple and scalable strategies to continually pre-train large
  language models.
\newblock \emph{Transactions on Machine Learning Research}, 2024.

\bibitem[Jang et~al.(2023)Jang, Yang, Zhang, Jin, and Chowdhury]{oobleck2023}
Jang, I., Yang, Z., Zhang, Z., Jin, X., and Chowdhury, M.
\newblock {Oobleck}: Resilient distributed training of large models using
  pipeline templates.
\newblock In \emph{ACM Symposium on Operating Systems Principles (SOSP)}, 2023.

\bibitem[Jordan et~al.(2024)Jordan, Jin, Boza, You, Cesista, Newhouse, and
  Bernstein]{jordan2024muon}
Jordan, K., Jin, Y., Boza, V., You, J., Cesista, F., Newhouse, L., and
  Bernstein, J.
\newblock Muon: An optimizer for hidden layers in neural networks.
\newblock \url{https://kellerjordan.github.io/posts/muon/}, 2024.

\bibitem[Kalra et~al.(2025)Kalra, Kirchenbauer, Barkeshli, and
  Goldstein]{slimadam2025}
Kalra, D.~S., Kirchenbauer, J., Barkeshli, M., and Goldstein, T.
\newblock When can you get away with low memory {Adam}?
\newblock arXiv:2503.01843, 2025.

\bibitem[Kim et~al.(2026)Kim, Kim, and Kim]{kim2026leto}
Kim, G.-W., Kim, J.~H., and Kim, D.
\newblock {Leto}: Fast in-place recovery for {LLM} training on surviving
  hardware.
\newblock arXiv:2610.00687, 2026.

\bibitem[{Kimi Team}(2025)]{kimiteam2025k2}
{Kimi Team}.
\newblock {Kimi K2}: Open agentic intelligence.
\newblock arXiv:2507.20534, 2025.

\bibitem[Li et~al.(2023)Li, Chen, and Zhu]{li2023memory}
Li, B., Chen, J., and Zhu, J.
\newblock Memory efficient optimizers with 4-bit states.
\newblock In \emph{Advances in Neural Information Processing Systems
  (NeurIPS)}, 2023.

\bibitem[Li et~al.(2024)Li, Chen, Shu, Tang, and Wang]{li2024excp}
Li, W., Chen, X., Shu, H., Tang, Y., and Wang, Y.
\newblock {ExCP}: Extreme {LLM} checkpoint compression via weight-momentum
  joint shrinking.
\newblock In \emph{Proceedings of the 41st International Conference on Machine
  Learning (ICML)}, 2024.

\bibitem[Loshchilov \& Hutter(2019)Loshchilov and
  Hutter]{loshchilov2019decoupled}
Loshchilov, I. and Hutter, F.
\newblock Decoupled weight decay regularization.
\newblock In \emph{International Conference on Learning Representations
  (ICLR)}, 2019.

\bibitem[Maeng et~al.(2021)Maeng, Bharuka, Gao, Jeffrey, Saraph, Su,
  et~al.]{cpr2021}
Maeng, K., Bharuka, S., Gao, I., Jeffrey, M.~C., Saraph, V., Su, B.-Y., et~al.
\newblock {CPR}: Understanding and improving failure tolerant training for deep
  learning recommendation with partial recovery.
\newblock In \emph{Conference on Machine Learning and Systems (MLSys)}, 2021.

\bibitem[Malik(2026)]{skewadam2026}
Malik, N.
\newblock Where should optimizer state live? {T}iered state allocation for
  memory-efficient mixture-of-experts training.
\newblock arXiv:2607.19058, 2026.

\bibitem[Maurya et~al.(2024)Maurya, Underwood, Rafique, Cappello, and
  Nicolae]{datastates2024}
Maurya, A., Underwood, R., Rafique, M.~M., Cappello, F., and Nicolae, B.
\newblock {DataStates-LLM}: Lazy asynchronous checkpointing for large language
  models.
\newblock In \emph{ACM International Symposium on High-Performance Parallel and
  Distributed Computing (HPDC)}, 2024.

\bibitem[Mitra(2026)]{resume2026bench}
Mitra, S.
\newblock When is availability-aware training worth it? {A} benchmark and
  empirical study of interruption-resilient optimization under predictable
  compute schedules.
\newblock arXiv:2609.22087, 2026.

\bibitem[Mohan et~al.(2021)Mohan, Phanishayee, and Chidambaram]{checkfreq2021}
Mohan, J., Phanishayee, A., and Chidambaram, V.
\newblock {CheckFreq}: Frequent, fine-grained {DNN} checkpointing.
\newblock In \emph{USENIX Conference on File and Storage Technologies (FAST)},
  2021.

\bibitem[{NVIDIA}(2026)]{megatron_distopt}
{NVIDIA}.
\newblock Distributed optimizer ({Megatron-LM} documentation).
\newblock
  \url{https://github.com/NVIDIA/Megatron-LM/blob/main/docs/user-guide/features/dist_optimizer.md},
  2026.
\newblock Accessed 2026-11-29.

\bibitem[{NVIDIA} et~al.(2024){NVIDIA}, Adler, Agarwal,
  et~al.]{nvidia2024nemotron4}
{NVIDIA}, Adler, B., Agarwal, N., et~al.
\newblock {Nemotron-4} {340B} technical report.
\newblock arXiv:2406.11704, 2024.

\bibitem[Penedo et~al.(2024)Penedo, Kydl{\'\i}{\v{c}}ek, Ben~Allal, Lozhkov,
  Mitchell, Raffel, et~al.]{finewebedu}
Penedo, G., Kydl{\'\i}{\v{c}}ek, H., Ben~Allal, L., Lozhkov, A., Mitchell, M.,
  Raffel, C., et~al.
\newblock The {FineWeb} datasets: Decanting the web for the finest text data at
  scale.
\newblock arXiv:2406.17557, 2024.

\bibitem[Peng et~al.(2025)Peng, Li, Wu, Li, Dai, Yan, and
  Wang]{peng2025bitsnap}
Peng, Y., Li, Q., Wu, B., Li, S., Dai, G., Yan, S., and Wang, Y.
\newblock {BitSnap}: Checkpoint sparsification and quantization in {LLM}
  training.
\newblock arXiv:2511.12376, 2025.

\bibitem[{PyTorch Team}(2024)]{pytorch2024dcp}
{PyTorch Team}.
\newblock {PyTorch} distributed checkpoint ({DCP}) and asynchronous
  checkpointing.
\newblock \url{https://pytorch.org/blog/reducing-checkpointing-times/}, 2024.
\newblock Also \url{https://pytorch.org/blog/6x-faster-async-checkpointing/}
  (2025).

\bibitem[{PyTorch Team}(2025)]{pytorch2025torchft}
{PyTorch Team}.
\newblock torchft: Fault-tolerant training for {PyTorch}.
\newblock \url{https://github.com/meta-pytorch/torchft}, 2025.
\newblock Open-source library; blog post ``Fault Tolerant Llama: training with
  2000 synthetic failures every ~15 seconds and no checkpoints on Crusoe
  L40S'', 2025-06-20.

\bibitem[Qi et~al.(2025)Qi, Li, Wu, Peng, and Zheng]{qi2025eccheck}
Qi, G., Li, Z., Wu, C., Peng, Z., and Zheng, Y.
\newblock {ECCheck}: Enhancing in-memory checkpoint with erasure coding in
  distributed {DNN} training.
\newblock In \emph{IEEE International Conference on Distributed Computing
  Systems (ICDCS)}, 2025.

\bibitem[Qian et~al.(2024)Qian, Xi, Cao, Gao, Xu, Guan, et~al.]{hpn2024}
Qian, K., Xi, Y., Cao, J., Gao, J., Xu, Y., Guan, Y., et~al.
\newblock {Alibaba HPN}: A data center network for large language model
  training.
\newblock In \emph{ACM SIGCOMM}, 2024.

\bibitem[Qiao et~al.(2019)Qiao, Aragam, Zhang, and Xing]{qiao2019scar}
Qiao, A., Aragam, B., Zhang, B., and Xing, E.~P.
\newblock Fault tolerance in iterative-convergent machine learning.
\newblock In \emph{International Conference on Machine Learning (ICML)}, 2019.

\bibitem[Rajbhandari et~al.(2020)Rajbhandari, Rasley, Ruwase, and
  He]{rajbhandari2020zero}
Rajbhandari, S., Rasley, J., Ruwase, O., and He, Y.
\newblock {ZeRO}: Memory optimizations toward training trillion parameter
  models.
\newblock In \emph{Proceedings of the International Conference for High
  Performance Computing, Networking, Storage and Analysis (SC)}, 2020.

\bibitem[Salpekar et~al.(2026)Salpekar, Varma, Yu, Ivanov, Wang, Sharif, Si,
  Xu, Tian, Zheng, Rice, Garg, Peng, Siravara, Fu, de~Castro, Gangidi,
  Obraztsov, Narang, Edunov, Naumov, Tang, and Oldham]{salpekar2026fthsdp}
Salpekar, O., Varma, R., Yu, K., Ivanov, V., Wang, Y., Sharif, A., Si, M., Xu,
  S., Tian, F., Zheng, S., Rice, T., Garg, A., Peng, S., Siravara, S., Fu, W.,
  de~Castro, R., Gangidi, A., Obraztsov, A., Narang, S., Edunov, S., Naumov,
  M., Tang, C., and Oldham, M.
\newblock Training {LLMs} with fault tolerant {HSDP} on 100,000 {GPUs}.
\newblock arXiv:2602.00277, 2026.

\bibitem[Shazeer \& Stern(2018)Shazeer and Stern]{shazeer2018adafactor}
Shazeer, N. and Stern, M.
\newblock Adafactor: Adaptive learning rates with sublinear memory cost.
\newblock In \emph{Proceedings of the 35th International Conference on Machine
  Learning (ICML)}, volume~80 of \emph{Proceedings of Machine Learning
  Research}, pp.\  4596--4604, 2018.

\bibitem[Sun et~al.(2026)Sun, Huang, Guo, Tallent, Sato, and
  Dai]{sun2026layercheck}
Sun, M., Huang, X., Guo, L., Tallent, N.~R., Sato, K., and Dai, D.
\newblock {LayerCheck}: Adaptive layer-wise checkpointing for large language
  model post-training.
\newblock In \emph{IEEE International Conference on Cluster Computing
  (CLUSTER)}, 2026.

\bibitem[Taori et~al.(2023)Taori, Gulrajani, Zhang, Dubois, Li, Guestrin,
  Liang, and Hashimoto]{alpaca}
Taori, R., Gulrajani, I., Zhang, T., Dubois, Y., Li, X., Guestrin, C., Liang,
  P., and Hashimoto, T.~B.
\newblock {Stanford Alpaca}: An instruction-following {LLaMA} model.
\newblock \url{https://github.com/tatsu-lab/stanford_alpaca}, 2023.

\bibitem[Thorpe et~al.(2023)Thorpe, Zhao, Eyolfson, Qiao, Jia, Zhang,
  Netravali, and Xu]{bamboo2023}
Thorpe, J., Zhao, P., Eyolfson, J., Qiao, Y., Jia, Z., Zhang, M., Netravali,
  R., and Xu, G.~H.
\newblock {Bamboo}: Making preemptible instances resilient for affordable
  training of large {DNNs}.
\newblock In \emph{USENIX Symposium on Networked Systems Design and
  Implementation (NSDI)}, 2023.

\bibitem[Tillet et~al.(2019)Tillet, Kung, and Cox]{tillet2019triton}
Tillet, P., Kung, H.~T., and Cox, D.
\newblock Triton: An intermediate language and compiler for tiled neural
  network computations.
\newblock In \emph{Proceedings of the 3rd ACM SIGPLAN International Workshop on
  Machine Learning and Programming Languages (MAPL)}, 2019.

\bibitem[Topollai \& Choromanska(2026)Topollai and
  Choromanska]{topollai2026reset}
Topollai, K. and Choromanska, A.
\newblock Understanding quantization of optimizer states in {LLM} pre-training:
  Dynamics of state staleness and effectiveness of state resets.
\newblock arXiv:2603.16731, 2026.

\bibitem[Wan et~al.(2025{\natexlab{a}})Wan, Han, Sheng, Peng, Lin, Zhang,
  et~al.]{bytecheckpoint2025}
Wan, B., Han, M., Sheng, Y., Peng, Y., Lin, H., Zhang, M., et~al.
\newblock {ByteCheckpoint}: A unified checkpointing system for large foundation
  model development.
\newblock In \emph{USENIX Symposium on Networked Systems Design and
  Implementation (NSDI)}, 2025{\natexlab{a}}.

\bibitem[Wan et~al.(2025{\natexlab{b}})Wan, Liu, Song, Wang, Zhang, Sheng,
  Wang, Wei, Wang, Lou, Yang, Zhang, Jiang, Ren, Zhi, Yu, Nan, Zheng, Zhong,
  Wang, Yu, Chi, Zhang, Li, Du, Zhao, Zhang, Tang, Liu, Wu, Peng, Lin, Xiao,
  Liu, and Xiang]{wan2025byterobust}
Wan, B., Liu, G., Song, Z., Wang, J., Zhang, Y., Sheng, G., Wang, S., Wei, H.,
  Wang, C., Lou, W., Yang, X., Zhang, M., Jiang, K., Ren, C., Zhi, X., Yu, M.,
  Nan, Z., Zheng, Z., Zhong, B., Wang, Q., Yu, H., Chi, J., Zhang, W., Li, Y.,
  Du, Z., Zhao, S., Zhang, Y., Tang, J., Liu, Z., Wu, C., Peng, Y., Lin, H.,
  Xiao, W., Liu, X., and Xiang, L.
\newblock Robust {LLM} training infrastructure at {ByteDance}.
\newblock arXiv:2509.16293, 2025{\natexlab{b}}.

\bibitem[Wang et~al.(2023{\natexlab{a}})Wang, Kang, Shi, He, Tang, Pan, Zheng,
  Wu, Zhou, He, and Chu]{wang2023reft}
Wang, Y., Kang, X., Shi, S., He, X., Tang, Z., Pan, X., Zheng, Y., Wu, X.,
  Zhou, A.~C., He, B., and Chu, X.
\newblock Fault-tolerant hybrid-parallel training at scale with reliable and
  efficient in-memory checkpointing.
\newblock arXiv:2310.12670, 2023{\natexlab{a}}.
\newblock REFT; title of v4.

\bibitem[Wang et~al.(2023{\natexlab{b}})Wang, Jia, Zheng, Zhang, Fu, Ng, and
  Wang]{wang2023gemini}
Wang, Z., Jia, Z., Zheng, S., Zhang, Z., Fu, X., Ng, T. S.~E., and Wang, Y.
\newblock {GEMINI}: Fast failure recovery in distributed training with
  in-memory checkpoints.
\newblock In \emph{Proceedings of the 29th Symposium on Operating Systems
  Principles (SOSP)}, 2023{\natexlab{b}}.

\bibitem[Wu et~al.(2027)Wu, Zeng, Hu, Zhou, Shen, Yang, Shu, and
  Zhang]{wu2027gem}
Wu, R., Zeng, H., Hu, X., Zhou, S., Shen, Z., Yang, K., Shu, J., and Zhang, Y.
\newblock {GEM}: {GPU} erasure-coded memory for fast training recovery.
\newblock In \emph{FAST}, 2027.
\newblock Pre-publication version.

\bibitem[Xie et~al.(2026)Xie, Chen, Zheng, Yang, and Zhang]{xie2026phoenix}
Xie, H., Chen, J., Zheng, M., Yang, L., and Zhang, Z.
\newblock {PHOENIX}: Resilient {LLM} training with hot-swapping via
  zero-overhead checkpoint.
\newblock arXiv:2607.01646, 2026.
\newblock v1 titled DeadPool.

\bibitem[Yang et~al.(2025)Yang, Li, Yang, et~al.]{qwen3}
Yang, A., Li, A., Yang, B., et~al.
\newblock {Qwen3} technical report.
\newblock arXiv:2505.09388, 2025.

\bibitem[Zhang et~al.(2026)Zhang, Song, Yao, Zhang, and
  {Tianmiao}]{guarded2026}
Zhang, A., Song, S., Yao, W., Zhang, L., and {Tianmiao}.
\newblock Guarded compression of {Adam} optimizer state with shared-gradient
  bounds.
\newblock arXiv:2611.00589, 2026.

\bibitem[Zhang et~al.(2025{\natexlab{a}})Zhang, Wang, Yu, Zhang, Ji, Mao,
  et~al.]{flashrecovery2025}
Zhang, H., Wang, J., Yu, Z., Zhang, Y., Ji, X., Mao, K., et~al.
\newblock {FlashRecovery}: Fast and low-cost recovery from failures for
  large-scale training of {LLMs}.
\newblock arXiv:2509.03047, 2025{\natexlab{a}}.

\bibitem[Zhang et~al.(2022)Zhang, Roller, Goyal, et~al.]{zhang2022opt}
Zhang, S., Roller, S., Goyal, N., et~al.
\newblock {OPT}: Open pre-trained transformer language models.
\newblock arXiv:2205.01068, 2022.

\bibitem[Zhang et~al.(2024)Zhang, Chen, Li, Ding, Wu, Kingma,
  et~al.]{adammini2024}
Zhang, Y., Chen, C., Li, Z., Ding, T., Wu, C., Kingma, D.~P., et~al.
\newblock {Adam-mini}: Use fewer learning rates to gain more.
\newblock arXiv:2406.16793, 2024.

\bibitem[Zhang et~al.(2025{\natexlab{b}})Zhang, Liu, and Fang]{zhang2025adapm}
Zhang, Y., Liu, Y., and Fang, C.
\newblock {AdaPM}: a partial momentum algorithm for {LLM} training.
\newblock arXiv:2510.09103, 2025{\natexlab{b}}.

\bibitem[Zhao et~al.(2023)Zhao, Gu, Varma, Luo, Huang, Xu, et~al.]{fsdp}
Zhao, Y., Gu, A., Varma, R., Luo, L., Huang, C.-C., Xu, M., et~al.
\newblock {PyTorch} {FSDP}: Experiences on scaling fully sharded data parallel.
\newblock \emph{Proceedings of the VLDB Endowment}, 16\penalty0 (12):\penalty0
  3848--3860, 2023.

\end{thebibliography}
